\documentclass[11pt]{article}

\usepackage[utf8]{inputenc}
\usepackage[T1]{fontenc}
\usepackage{lmodern}
\usepackage{amsmath,amssymb,amsthm}
\usepackage{graphicx}
\usepackage{caption}
\usepackage{subcaption}
\usepackage{booktabs}
\usepackage{multirow}
\usepackage{array}
\usepackage{float}
\usepackage{placeins}

\usepackage{xcolor}
\usepackage{url}
\usepackage[letterpaper,left=1.3in,right=1.3in,top=1.15in,bottom=1.15in]{geometry}
\usepackage{microtype}
\usepackage[hidelinks]{hyperref}
\usepackage{cite}

\usepackage{tikz}
\usetikzlibrary{arrows.meta,positioning,patterns,decorations.pathreplacing}

\graphicspath{{figures/}{./}}

\theoremstyle{plain}
\newtheorem{theorem}{Theorem}
\newtheorem{proposition}[theorem]{Proposition}
\newtheorem{corollary}[theorem]{Corollary}
\theoremstyle{definition}
\newtheorem{definition}[theorem]{Definition}
\newtheorem{conjecture}[theorem]{Conjecture}
\newtheorem{lemma}[theorem]{Lemma}
\newtheorem{openproblem}{Open Problem}
\newtheorem{algo}{Algorithm}
\theoremstyle{remark}

\newcommand{\SuperP}{\textbf{Super-P}}
\newcommand{\class}[1]{\textbf{#1}}
\newcommand{\Scrit}{S_{\mathrm{crit}}}
\newcommand{\Tcrit}{T_{\mathrm{crit}}}
\newcommand{\Pcrit}{P_{\mathrm{crit}}}
\newcommand{\dist}{\mathcal{D}}

\title{\bfseries Super-P is the algorithmic complexity class of
large language model training}

\author{%
  Henry Han\thanks{Department of Computer Science, Baylor University, Waco,
    Texas 76798, USA. Correspondence: \texttt{henry\_han@baylor.edu}}%
  \and
  Xiaodong Wang\thanks{School of Computer Science and Technology, Xidian
    University, Xi'an 710126, China}%
  \and
  Xiyang Liu\footnotemark[2]%
  \and
  Lirong Ai\thanks{School of Computer Science, Northwestern Polytechnical
    University, Xi'an 710072, China}%
}

\date{}

\begin{document}
\maketitle

\begin{abstract}
\noindent
Complexity theory measures how the cost of a fixed program grows with the length
of its input. Training a large language model inverts that. The task stays
fixed and the program grows: parameters rise from $10^{8}$ to $10^{12}$, each
updated trillions of times. No class states this, because no machine model
treats program size as a resource. We add it. A scale-indexed Turing machine has
a uniform generator emitting a machine of declared size $P$ and a fixed local
rule that updates it $T$ times; classical machines are the slice where $P$ is
constant. Within it we define \SuperP, a class of processes. A process belongs
when its objective is NP-hard, its step is polynomial, and it has a critical
scale below which it fails and above which it succeeds.

We prove four things. Exact-fit training of a one-block transformer is
NP-complete. Learning parity needs $P\cdot T=\Omega(2^{n})$ against rules
reading minibatch averages, with the batch size cancelling. That hypothesis
cannot be traded for bounded precision: for every $b\ge2$ a rule reading
$b$-bit gradients learns parity at $P\cdot T=O(n^{3})$. And \SuperP{} is a union of levels with no
top. So no task in it is hardest and it has no complete problem, unlike
\class{NP} with \textsc{Sat}. Fixing the input dimension restores one.

The third condition is one an experiment can refuse. Six transformers, $66$ million to $3.8$
billion parameters, were swept over three orders of magnitude of budget. Each
has a critical scale. In all six the spread across seeds collapses above it,
which the definition does not ask for. Pre-training is a
\SuperP{} process too, shown by pre-training one from noise. A member outside language modeling is built from a
routing rule published in 2019 and a lattice folding problem shown NP-complete
in 1998. Changing only its read-out costs it membership. Scale is a complexity-theoretic resource, not an engineering
detail.
\end{abstract}

\vspace{0.4em}
\noindent\textbf{Keywords:} Super-P; NP-hard; LLM; protein folding;
machine learning; pretraining

\section{Introduction}
\label{sec:intro}

Is training a large language model a problem in \class{P}, or in \class{NP}?

The question sounds well posed, and it is not. Why it is not is the subject of
this paper.

The objective certainly looks like an NP problem. Fitting a network to data
exactly is NP-complete. Blum and Rivest proved it in 1992 for a network with
three nodes\cite{blum1992training}, and later work carried the hardness across
architectures and loss
functions\cite{sima2002learning,livni2014computational,daniely2016complexity}.
A training run searches a surface with no known polynomial-time exact solver.

Yet the run succeeds. Not by finding the global minimizer, which nobody claims
to find, but by reaching a solution close enough to the target to deploy. It
does so from different random starts, arriving each time at nearly the same
competence.

\begin{figure}[htbp]
\centering
\includegraphics[width=\textwidth]{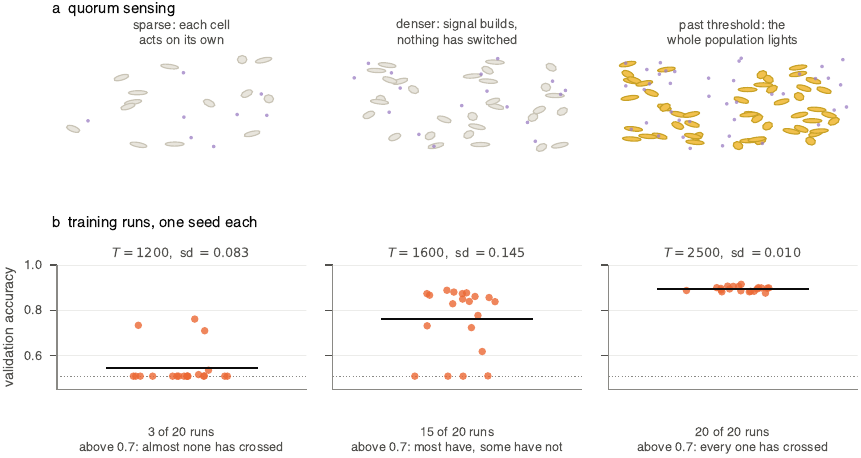}
\caption{\textbf{The same shape, and where it stops being the same.}
(\textbf{a})~Signal concentration against population density in \emph{Vibrio
fischeri}, and the genes that switch on together past a threshold.
(\textbf{b})~Twenty training runs of DeBERTa-v3 at each of three budgets, one
point per random seed, from the sweep reported below. The bacteria have no
counterpart to the middle panel. Runs at the low budget agree because none has found anything. Runs at the high
one agree because the outcome no longer depends on where each started. Between them the same rule sends some seeds
across and leaves others behind. That peak, and not the collapse on its own, is
what this paper measures.}
\label{fig:quorum}
\end{figure}

That last part is the strange one, and it is what this paper measures. The
shape it takes is not new to science. A population of \emph{Vibrio fischeri}
releases a signaling molecule as it grows. Below a density the cells act
independently. Above it the concentration crosses a receptor threshold and the
whole population switches on the same genes at once\cite{nealson1970cellular}.
What marks the transition is not that the average cell changes a little. It is
that the cells stop differing from one another. Training runs do the same across
random seeds (Fig.~\ref{fig:quorum}).

Neither answer to the opening question is available, and the reason lies under
both classes. It is a question of what is held still. In classical analysis the
program is the static object. Turing fixed that question in
1936\cite{turing1936computable}, and \class{P}, \class{NP} and \class{PSPACE}
are answers to
it\cite{cook1971complexity,karp1972reducibility,arora2009computational}. The
transition table is the same size whether $n=10$ or $n=10^{9}$, and it is the
same table at the last step as at the first. Only the input moves.

Training reverses that. The task description does not move at all. Predict the
next token. Classify this sentence. The program is what moves. It is built to a
declared size and then rewrites itself, step after step. Parameters rise from
$10^{8}$ to $10^{12}$, each updated $10^{6}$ to $10^{12}$ times, at a cost of
tens of millions of dollars for one
run\cite{brown2020language,kaplan2020scaling,hoffmann2022training}.

So the classical setting has no place to record two things. A program that is a
different size on Tuesday. And one that edits itself a trillion times while the
question stays put.

So the fact to be explained is easy to state and impossible to formalize:

\begin{quote}
\emph{Running the \textbf{same} polynomial-time update rule $10^{12}$ times on a
$10^{11}$-parameter network turns an NP-hard objective into a reliably tractable
one.}
\end{quote}

\noindent
Both $10^{12}$ and $10^{11}$ are constants with respect to the input, so
asymptotic analysis discards them. The theory is not wrong. It is silent,
because it is indexed by the wrong resource.

Measurement has pointed at that resource for years. Kaplan et al.\ showed that
loss falls with model size in a predictable way over many orders of
magnitude\cite{kaplan2020scaling}. The scaling-law work since has mapped the mean
carefully\cite{hoffmann2022training}, and catalogs of emergent abilities record
where benchmarks jump. What none of it has is a class.
Nothing states \emph{this process, run by this rule, past this scale, solves this
hard problem}, in the way \class{P} and \class{NP} state things about
problems.

We supply that statement, and we do it by fixing the machine model rather than
stacking a class on top of the old one. A scale-indexed Turing machine treats the
size of the program as a declared resource, on the same footing as input length.
The classical machine is the slice where that resource is held fixed. Inside this
model we define \SuperP.

The class lies outside \class{P} and outside non-uniform computation, and it
carries a reduction under which hardness travels.

That reduction has a consequence. The class has no hardest
problem, and the reason is the feature that defines it. Scale is declared
independently of the input, so at a fixed input size the work a member can demand
is unbounded. The class is therefore a union of levels, and a union of levels has
no top.

Fix a level by hand and the top comes back: at every input dimension the
hardest task is training a transformer to fit its data. That complement is easy
to prove, and we say so where we prove it. The absence of a top is the result
that costs something, and it is what separates this class from \class{NP}.

\begin{figure}[!htb]
\centering
\begin{tikzpicture}[scale=0.95,
  cls/.style={draw=black!55,thick},
  lbl/.style={font=\small},
  sml/.style={font=\scriptsize}]

\draw[rounded corners=6pt,black!45] (-0.35,-0.35) rectangle (10.5,6.9);
\node[sml,anchor=north west,black!55] at (-0.2,6.8) {All problems};
\draw[rounded corners=5pt,black!45] (0.05,0.05) rectangle (10.1,6.4);
\node[sml,anchor=north west,black!55] at (0.2,6.3) {Computable};

\draw[cls,fill=orange!8]  (4.6,3.55) ellipse (4.35cm and 2.55cm);
\node[lbl,anchor=north east] at (8.7,5.8) {\class{EXP}};
\draw[cls,fill=orange!14] (4.3,3.5)  ellipse (3.55cm and 2.05cm);
\node[lbl,anchor=north east] at (7.6,5.1) {\class{PSPACE}};
\draw[cls,fill=orange!26] (3.7,3.55) ellipse (2.45cm and 1.45cm);
\node[lbl] at (2.6,4.6) {\class{NP}};
\draw[cls,fill=cyan!22]   (3.15,3.5) ellipse (1.05cm and 0.82cm);
\node[lbl] at (3.15,3.5) {\class{P}};
\draw[cls,fill=violet!22] (5.15,3.35) ellipse (0.72cm and 0.5cm);
\node[sml] at (5.15,3.35) {NP-c};

\draw[draw=green!45!black,very thick,dashed,fill=green!35,fill opacity=0.42,
      rotate around={-14:(5.9,1.75)}]
      (5.9,1.75) ellipse (2.85cm and 0.92cm);
\node[lbl,green!30!black] at (6.75,1.35) {\SuperP};

\node[sml,anchor=north west,align=left,black!60] at (0.15,1.25)
   {indexed by program size,\\[-1pt] not by input length};
\draw[-{Stealth[length=2mm]},black!60,shorten >=2pt]
   (3.45,0.62) .. controls (4.1,0.48) and (4.6,0.6) .. (5.05,1.0);
\end{tikzpicture}
\caption{\textbf{Where \SuperP{} sits.} Classical classes sort problems by how a
fixed program's cost grows with input length, and they nest. \SuperP{} is
indexed by the size of the program instead, so it crosses those boundaries
rather than nesting inside them. It is incomparable with \class{P}
(Theorem~\ref{thm:p}). Part of it falls inside \class{NP}, since a \SuperP{}
core may be NP-complete. Whether any falls outside rests on
Conjecture~\ref{conj:spnotnp}, so that part of the drawing is provisional, as
the dashed outline marks.}
\label{fig:landscape}
\end{figure}
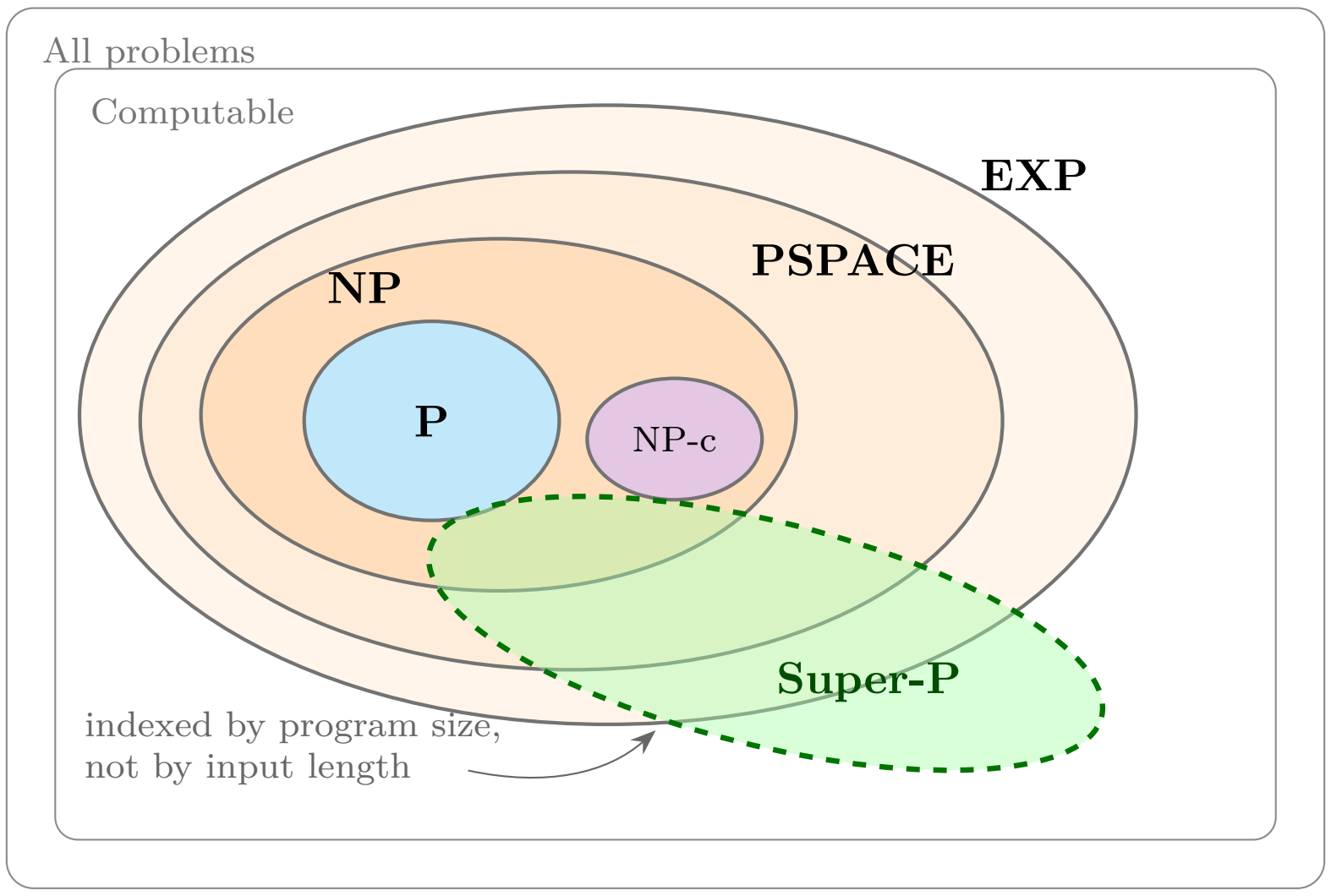

Figure~\ref{fig:landscape} shows where the class lands, and the picture answers
the opening question. \SuperP{} sits inside neither \class{P} nor \class{NP}. Not
because it is larger than either, but because it is indexed by a different
resource. A class sorted by program size cuts across classes sorted by input
length instead of nesting in them. Part of it does fall inside \class{NP}, since
the core of a \SuperP{} process can itself be NP-complete. Whether any part falls
outside is the one thing we leave open.

A class is worth having when it holds things nobody built for it. This one does.
Alongside the six transformers we measure, we take a rule published in 2019 for
vehicle routing. We put it on a folding problem whose hardness was settled in
1998. Nobody had put those two together. There was no reason to, because nothing
said they were the same kind of object.

The class says it, and the section that reports the pair finds that it has a
critical scale. Neither component
was written with a complexity class in view, and that is what makes the result
evidence about the class rather than about our own construction. It is the
relation \class{NP} has to \textsc{Sat}.

We then measure where six transformers sit inside the class.

\subsection{What this paper contributes}
Six things, in the order they are established.

\emph{One. A machine model in which program size is a resource.} A
scale-indexed Turing machine has a uniform generator that emits a machine of
declared size $P$ and a fixed local rule that updates it $T$ times
(Definition~\ref{def:sitm}). The classical machine is the slice where $P$ is
held constant. Complexity theory has never had this dial, and every result below
follows from adding it.

\emph{Two. A class defined over processes rather than problems.} A process $(\Pi,A,S)$ belongs to \SuperP{} when three things hold at once. The
objective is NP-hard. The update rule is cheap. And there is a scale below which
the process fails and above which it succeeds (Definition~\ref{def:superp}). The failure clause is why the algorithm cannot be
quantified away: one cannot say of a \emph{problem} that it fails below a
threshold.

\emph{Three. The class has no hardest problem, and the reason is structural.}
Because scale is declared independently of the input, the work a member can
demand at fixed input size is unbounded. So the class is a union of levels with
no top (Theorem~\ref{thm:hier}, Corollary~\ref{cor:nocomplete}). Both are
proved for $W^{*}_{\mathrm{stat}}$, the cost measure of
Definition~\ref{def:eff}, which is the one the lower bound below controls. This is what
separates \SuperP{} from \class{NP}, where the witness is bounded by the
instance and \textsc{Sat} reaches the ceiling. Fix the input dimension and the
top returns at once, as exact-fit training of a transformer
(Theorem~\ref{thm:complete}).

\emph{Four. One lower bound that rests on nothing unproved.} Learning parity
needs $P\cdot T=\Omega(2^{n})$, and the batch size cancels exactly
(Theorem~\ref{thm:sqbound}). The measure $P\cdot T$ was chosen because it is what
a training run costs. The bound arrives from Parseval and Hoeffding, which know
nothing of that choice, and it lands on the same product. 

The one hypothesis it rests on is named rather than glossed, and
Proposition~\ref{prop:noprecision} shows it cannot be dropped. For every
precision $b$, a rule reading $b$-bit gradients learns parity at
$P\cdot T=O(n^{3})$. What buys the bound is a limit on the state a rule carries, not on the precision
it computes to. Section~\ref{sec:astat} puts the threshold at $Pb$ against
$n^{2}$. What remains
open there is Open Problem~\ref{op:stat}.

\emph{Five. The defining condition, measured, and pre-training shown to be a
\SuperP{} process by pre-training one.} Six transformers, $66$ million to $3.8$
billion parameters, three architecture families. Each swept across three orders
of magnitude of budget, with a seed ensemble at every point. All six have a
critical scale. In all six the spread across seeds collapses above it, which
the definition does not ask for. Where the crossing sits moves with program
size as $P^{-0.43}$, and moves again by $7.6\times$ when only the task changes.

Six sweeps are not enough to earn the title of this paper, and a seventh is.
Fine-tuning adapts a model someone else already trained, so on its own it leaves
a qualifier on the word \emph{training}. So we pre-trained one: an encoder of
$25$ million parameters, from noise, whose critical scale is
$\Tcrit=2.7\times10^{5}$ (Section~\ref{sec:scratch}). Pre-training satisfies all
three conditions. Its spread does not collapse, which is where the auxiliary
observation stops travelling.

\emph{Six. The first \SuperP{} member exhibited outside language modeling, and
neither half of it is ours.} A routing rule published in 2019, unchanged, on a
folding problem whose NP-completeness was settled in 1998. It is not a language
model. Its task is not classification. Its training is not supervised: the rule
is policy gradient, so the data it learns from is produced by the policy being
trained. And its objective is not a proxy, since the exact optimum is computable
and the distance is measured against it.

Algorithm~\ref{alg:hp} states the method in full, and all three conditions hold:
condition~(i) by citation, condition~(ii) by inspection.
Condition~(iii) is measured: the process fails below $10^{7}$ instances and
succeeds above it, on three seeds at each of twelve budgets spanning four
decades. Its crossing is
far smoother than any language model's, $\chi=3.0$ against $11$ to $182$, so
membership and sharpness are separate properties.

That a rule written for delivery vans drives a protein-folding model is not
something any similarity between the two suggests. It is what
Definition~\ref{def:superp} suggests, and it is the test \class{NP} passed when
\textsc{Sat} turned out to stand for problems nobody had connected.

\subsection{Why it matters beyond this paper}
The measurement is cheap and the vocabulary is portable. Susceptibility costs
one seed ensemble and needs no agreement about what counts as success
(Definition~\ref{def:chi}), so anyone who has swept a budget can compute it and
compare. The quantities the class asks for are the ones a practitioner already wants.
Whether a run has a boundary at all. Where it is. Whether a large spread across
seeds means the experiment is unreliable, or the budget is near the edge.

Above the critical scale the outcome stops depending on the seed, which makes a
single training run an engineering step and not a draw from a lottery. It is also why a run costing
tens of millions of dollars can be budgeted in advance.

The same three conditions hold outside language. Ant colony optimization, portfolio selection under a cardinality constraint,
retrosynthesis planning and de novo molecular design all have NP-hard cores and
cheap local rules. All are attacked the way routing and folding are attacked. None has been swept, so
none is claimed here. What the class supplies is what to measure and what a
measurement would settle, which is the shape a field takes when it is worth
entering.

\subsection{How the paper is arranged}
Sections~\ref{sec:machine} to~\ref{sec:llm} build the object.
Section~\ref{sec:machine} gives the machine and Section~\ref{sec:class} the
class, including what kind of object the class holds and what organizes it
without a hardest problem (Section~\ref{sec:object}). Section~\ref{sec:core}
proves that the core of transformer training is NP-complete, and
Section~\ref{sec:llm} gives the term-by-term correspondence between the two.

Sections~\ref{sec:measure} to~\ref{sec:practical} are the theory.
Section~\ref{sec:measure} defines critical compute, critical work and
susceptibility, and proves the lower bound that everything downstream consumes.
Section~\ref{sec:reduction} gives the reduction and, with it, the absence of a
hardest problem. Section~\ref{sec:separation} places the class against
\class{P}, \class{NP}, \class{P/poly} and its three nearest relatives.
Section~\ref{sec:practical} says what membership buys and what it does not.

Sections~\ref{sec:variance} to~\ref{sec:foundation} are the measurements.
Section~\ref{sec:variance} reports the six sweeps and the variance peak. It also
reports three things beyond them: a lattice folding process whose transition is
not sharp, a language model pre-trained from noise, and a second task under one
rule. Section~\ref{sec:foundation} reads published
emergence data for the one thing small sweeps cannot show.

Sections~\ref{sec:cheapsteps} to~\ref{sec:members} are what follows for
practice. Section~\ref{sec:cheapsteps} asks why many cheap steps tame a hard
objective at all. Section~\ref{sec:design} turns the results into five
constraints on how a training method should be designed.
Section~\ref{sec:members} shows that the class already holds methods nobody
wrote for it, and works one design out in full.

Section~\ref{sec:discussion} states what is open. Section~\ref{sec:methods} is
the protocol, in enough detail to be checked. The proof of
Theorem~\ref{thm:npc} is in the Supplementary Information.

\section{A machine model in which program size is a resource}
\label{sec:machine}

The model has three parts: one builds a machine of a chosen size, one updates
it, and one reads the answer off at the end.

\begin{definition}[Scale-indexed Turing machine]
\label{def:sitm}
A \emph{scale-indexed Turing machine} is a triple $\mathcal{M}=(G,A,R)$ where
\begin{itemize}\itemsep2pt
\item[(a)] $G$ is a deterministic polynomial-time \emph{generator}. On input
$1^{P}$ it outputs a machine description, equivalently a parameter state $w_{0}$,
of size $\Theta(P)$.
\item[(b)] $A$ is a fixed \emph{local update rule}, given once and applied at
every size rather than chosen per size. It maps a state $w$ and a batch of $B$
data instances to a new state $w'$ in time
$C_{\mathrm{step}}=\operatorname{poly}(P,B)$.
\item[(c)] $R$ is a read-out mapping a final state to an output distribution
$\hat{p}$.
\end{itemize}
The computation at \emph{scale} $S=(P,T)$ is the $N_{\mathrm{steps}}$-fold
composition of $A$ started from $w_{0}=G(1^{P})$, followed by $R$. Here
$T=N_{\mathrm{steps}}\cdot B$ counts instance-level updates, and the total cost is
$(T/B)\cdot C_{\mathrm{step}}$. For the rules this paper concerns, a gradient step
touches each parameter once per example and $C_{\mathrm{step}}=O(PB)$, so the
total is $C(S)=O(P\,T)$. That linear case is assumed wherever $O(PT)$ appears
below; the definition itself asks only for a polynomial.
\end{definition}

\begin{figure}[htbp]
\centering
\includegraphics[width=\textwidth]{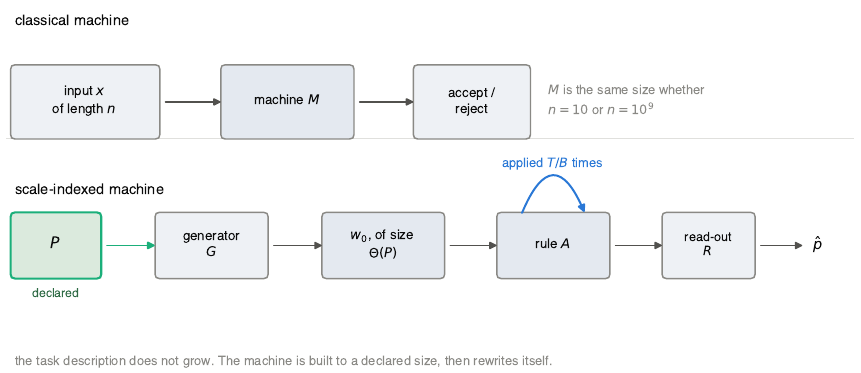}
\caption{\textbf{What changes in the machine.} Above, the classical arrangement:
an input of length $n$ is fed to a machine that was fixed in advance, and the
question is how long it runs. That machine is the same size whether $n=10$ or
$n=10^{9}$, and the model has no place to say otherwise. Below, the scale-indexed
machine of Definition~\ref{def:sitm}. The size $P$ is declared. A single polynomial-time generator builds a state of
that size, one fixed rule rewrites it $T/B$ times, and a read-out is applied to
whatever it has become. Nothing is
chosen per input length, so the model stays uniform. What has been added is a
dial, not an adviser.}
\label{fig:machine}
\end{figure}

Figure~\ref{fig:machine} sets this beside the classical arrangement. The
difference is one axis: a machine fixed in advance becomes a machine built to a
declared size.

Three features of Definition~\ref{def:sitm} matter.

The model is uniform. $G$ is one polynomial-time algorithm and $A$ is one fixed
rule. No outside designer supplies a different program for each size.

Scale is an input to the model, not a function of the instance. Classical theory
lacks that degree of freedom.

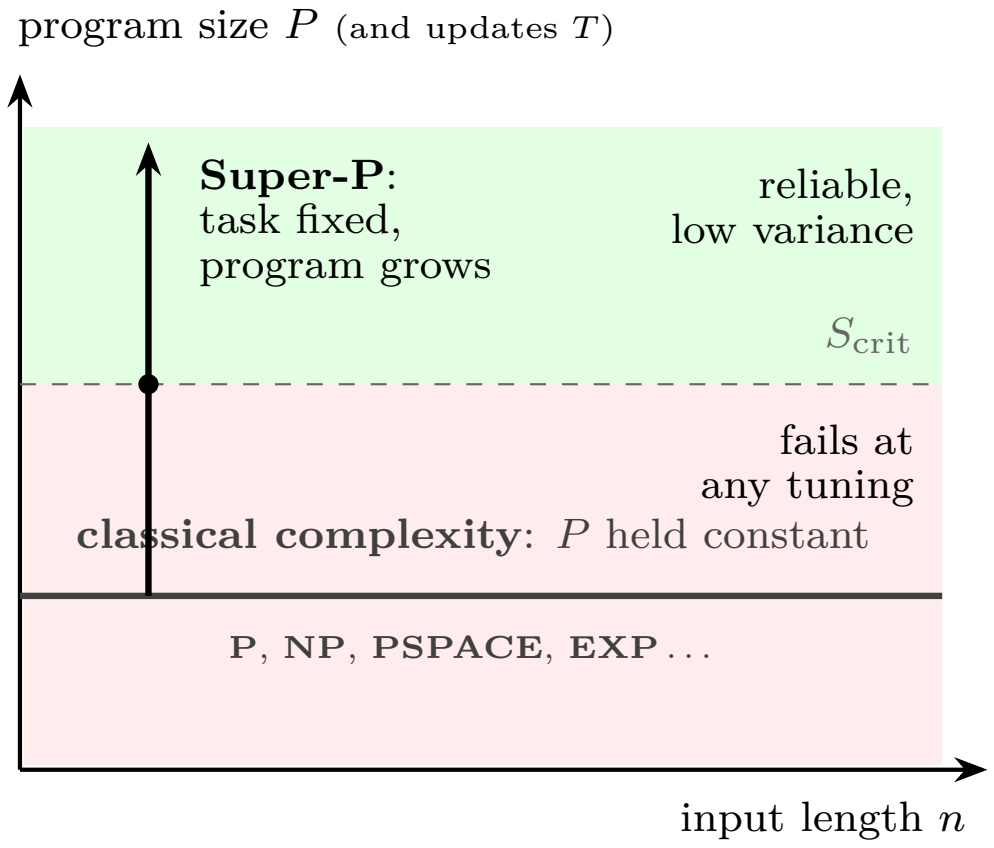
\begin{figure}[t]
\centering
\begin{subfigure}[b]{0.62\textwidth}
\centering
\begin{tikzpicture}[scale=1.0,
  ax/.style={-{Stealth[length=2.2mm]},thick},
  lbl/.style={font=\scriptsize},
  tny/.style={font=\tiny}]

\fill[green!11] (0.03,2.55) rectangle (6.1,4.25);
\fill[red!7]    (0.03,0.03) rectangle (6.1,2.55);

\draw[ax] (0,0) -- (6.4,0) node[below=2pt,lbl,anchor=north east]{input length $n$};
\draw[ax] (0,0) -- (0,4.6);
\node[lbl,anchor=south west,align=left] at (-0.15,4.65)
   {program size $P$ {\tiny(and updates $T$)}};

\draw[line width=1.2pt,black!75] (0,1.15) -- (6.1,1.15);
\node[lbl,black!75,anchor=south] at (3.0,1.28)
   {\textbf{classical complexity}: $P$ held constant};
\node[tny,black!75,anchor=north] at (3.0,1.02)
   {\class{P}, \class{NP}, \class{PSPACE}, \class{EXP}\,\dots};

\draw[ax,line width=1.2pt,black] (0.85,1.15) -- (0.85,4.15);
\node[lbl,anchor=west,align=left] at (1.05,3.62)
   {\textbf{Super-P}:\\[-2pt] task fixed,\\[-2pt] program grows};

\draw[dashed,black!60] (0,2.55) -- (6.1,2.55);
\filldraw[black] (0.85,2.55) circle (1.7pt);
\node[lbl,anchor=south east,black!60] at (6.05,2.62) {$S_{\mathrm{crit}}$};

\node[lbl,anchor=south east,align=right] at (6.05,3.35)
   {reliable,\\[-2pt] low variance};
\node[lbl,anchor=north east,align=right] at (6.05,2.42)
   {fails at\\[-2pt] any tuning};
\end{tikzpicture}
\end{subfigure}

\caption{\textbf{Complexity theory has been developed along one axis.}
Since 1936 the machine has been held fixed and cost measured against
input length $n$ (horizontal line). Large-model training moves in the orthogonal
direction. The task description does not grow, but the program does, and
behavior changes sharply at a critical scale $\Scrit$ (dashed line). Classical
classes live on the $P=\mathrm{const}$ slice and cannot reach the shaded regimes.
}
\label{fig:concept}
\end{figure}

The classical Turing machine is the special case where $P$ is constant and $T$
counts steps. The new model does not replace the old one. It adds an axis to it.
Complexity theory as practiced since 1971 is the $P=\text{const}$ slice of a
two-dimensional resource space (Fig.~\ref{fig:concept}).

Once program size is a resource, a new phenomenon becomes expressible. The
behavior of a process can change qualitatively as it moves along the $P$ or $T$
axis, with the task held fixed. \SuperP{} is the class of processes for which it
does.

\section{The class Super-P}
\label{sec:class}

Let a \emph{scaled learning task} be a triple $(\Pi,A,S)$ in which
\begin{equation}
  \Pi \;=\; \min_{w}\,L(w)
  \qquad\text{is the global objective},
  \label{eq:core}
\end{equation}
\begin{equation}
  A:\quad C_{\mathrm{step}} \;=\; \operatorname{poly}(P,B)
  \qquad\text{is the local update rule of an SITM},
  \label{eq:update}
\end{equation}
\begin{equation}
  S \;=\; (P,\,T),\qquad T \;=\; N_{\mathrm{steps}}\times B
  \qquad\text{is the scale}.
  \label{eq:scale}
\end{equation}
Nothing below depends on which measure of distance is used. Write
$\hat{p}_{S}$ for the output distribution at scale $S$, and $\dist(\hat
p_{S},p_{\mathrm{target}})$ for its distance from the target. Any bounded
divergence serves: one minus accuracy, or excess cross-entropy.

Scales are ordered componentwise throughout. $S'\ge S$ means $P'\ge P$ and
$T'\ge T$. This is stated outside the definition on purpose. It fixes how a
symbol is read; it changes nothing the definition says.

The definition asks for three things at once. The problem is hard. Every step
is cheap. And there is a scale below which the process fails and above which
it works.

\begin{definition}[\SuperP]
\label{def:superp}
$(\Pi,A,S)\in\SuperP$ if and only if there are a threshold $\varepsilon>0$
and a scale $\Scrit=(\Pcrit,\Tcrit)$ such that
\begin{equation}
(\Pi,A,S)\in\SuperP
\;\Longleftrightarrow\;
\begin{cases}
\text{(i)} & \Pi \text{ is NP-hard;}\\[4pt]
\text{(ii)} & C_{\mathrm{step}} \text{ is polynomial in } (P,B);\\[4pt]
\text{(iii)} & \displaystyle
   \forall S\ge\Scrit:\;
   \mathbb{E}\bigl[\dist(\hat p_{S},p_{\mathrm{target}})\bigr]\le\varepsilon,
   \\[4pt]
   & \displaystyle
   \phantom{\forall S\ge\Scrit:\;}
   \exists S<\Scrit:\;
   \mathbb{E}\bigl[\dist(\hat p_{S},p_{\mathrm{target}})\bigr]>\varepsilon .
\end{cases}
\label{eq:superp}
\end{equation}
The expectation runs over the internal randomness of the algorithm:
initialization, data order, and hardware non-determinism.
\end{definition}

\begin{figure}[htbp]
\centering
\includegraphics[width=\textwidth]{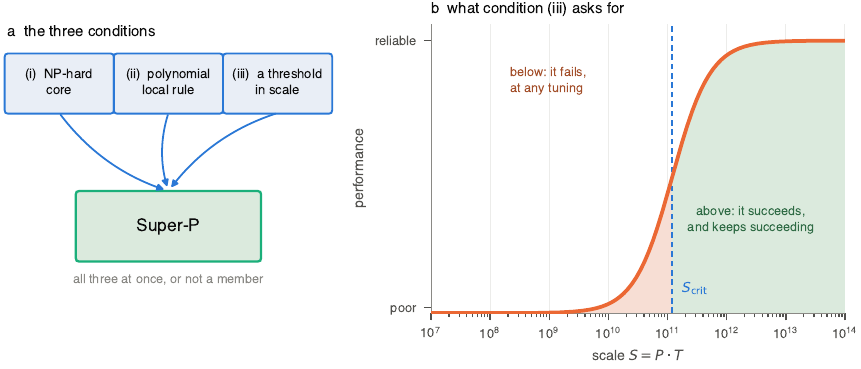}
\caption{\textbf{The definition, and the curve its third condition is about.}
(\textbf{a})~All three conditions must hold together. Dropping any one admits something the class is meant to exclude. Without~(i), an
easy problem. Without~(ii), a procedure that does the hard work in one expensive
step. Without~(iii), a process that improves smoothly and never crosses
anything.
(\textbf{b})~What condition~(iii) asks for. Below $\Scrit$ the process fails, and
no amount of tuning at that scale repairs it. Above $\Scrit$ it succeeds, and
keeps succeeding at every larger scale. The horizontal axis is the product
$P\cdot T$, which is the quantity Theorem~\ref{thm:sqbound} bounds from below.}
\label{fig:criteria}
\end{figure}

All three conditions must hold together, and Figure~\ref{fig:criteria}a shows
what each one keeps out. Dropping (i) admits an easy problem, dropping (ii) a
procedure that does the hard work in a single expensive step, and dropping (iii)
a process that merely improves smoothly. Figure~\ref{fig:criteria}b is the
curve condition~(iii) is about.

\subsection{The three conditions}
\label{sec:three}

Condition~(i) says the problem is genuinely hard. No polynomial-time algorithm
solves it exactly unless \class{P}$=$\class{NP}. Condition~(ii) says the process
never does anything expensive. Every elementary act is a cheap local move.
Condition~(iii) carries the content. Above $\Scrit$ the process succeeds, and
keeps succeeding. Below it there are scales at which it fails.

The failure clause is deliberately weak: \emph{some} scale below fails, not
every one. The componentwise order is why. Two scales below $\Scrit$ need not be comparable at
all, and a process can be past threshold in parameters while still short of it
in data. Demanding failure everywhere below would claim more than the phenomenon
supports.

Nothing in the definition mentions variance. The omission is deliberate, and it
matters, because the paper's strongest measurement is a variance one.

A threshold in a mean is not much on its own. Scaling laws already describe
one\cite{kaplan2020scaling,hoffmann2022training}. A harsh metric can manufacture
one from a smooth curve\cite{schaeffer2023mirage}. What separates a phase from a
trend is the \emph{distribution}: across reruns it collapses onto a point above
the boundary, and near the boundary it does not.

Writing that into condition~(iii) would have made measuring it close to
circular. The class would demand reliability; the experiment would then confirm
that members are reliable. Left out, it is something the definition does not
ask for. Section~\ref{sec:variance} reports a peak in the spread and a collapse
beyond it, and that is why the observation counts.

\subsection{What kind of object the class is}
\label{sec:object}

Membership is a mathematical statement, not a verdict about an experiment. At
each scale $S$ the quantity $\mathbb{E}[\dist(\hat p_{S},p_{\mathrm{target}})]$
is an average over the randomness the definition already declares, so it is a
real number. The two quantifiers in condition~(iii) range over a countable set
of scales. So $(\Pi,A,S)\in\SuperP$ is true or false in the way
$L\in\class{P}$ is true or false.

It is not decidable, and no complexity class has decidable membership. Given a
machine $M$, no procedure decides whether $L(M)\in\class{P}$. Lying in
\class{P} is a non-trivial property of the language recognized, and Rice's
theorem rules those out. Undecidable membership is the normal condition of a
complexity class, not a defect of this one.

What is new is the object classified, not the logical status of the statement.
\SuperP{} holds triples rather than languages, because condition~(iii) describes
a process and a process is not a set of strings. Classifying something other
than a language is not new either. Average-case complexity classifies pairs of a
problem and a distribution\cite{levin1986average}, for the same reason: the
question stops making sense when either half is dropped.

The experiments certify part of the definition and not all of it. A sweep visits
finitely many scales. It can exhibit a failure below and successes above, and it
can never check the $\forall$ half. What a sweep returns is a lower bound on
$\Scrit$, which is what Proposition~\ref{prop:firstcross} says. That is a limit
of the measurement, not a looseness in the definition.

Membership is cheap, and the class is organized by its levels rather than by a
hardest problem. Condition~(iii) asks for one threshold, and one is easy to
exhibit. \class{NP} is the same: writing down a verifier is easy, and the work
is in the lower bounds. Here too the work is in showing that a member needs a
lot, which Corollary~\ref{cor:hardmember} does for one.

A class with no complete problem is not thereby without structure.
\class{ELEMENTARY}, the union of $k$-\class{EXP} over all $k$, has none. A
complete problem would sit in some $k$-\class{EXP}; that level is closed under
polynomial-time reductions, so the whole union would fall inside it, which the
time hierarchy forbids. Corollary~\ref{cor:nocomplete} has that shape exactly,
with $W^{*}_{\mathrm{stat}}$ in place of running time. For \class{TFNP} and
$\class{NP}\cap\class{coNP}$ no complete problem is known and the question is
open. Here it is settled, for the measure the corollary uses, and
Theorem~\ref{thm:hier} supplies the levels that take the place of a top.

The definition also excludes things, and one exclusion is proved rather than
measured. Proposition~\ref{prop:npnotsp} exhibits a process that
satisfies~(i) and~(ii) and fails~(iii) for every $\varepsilon$. Exhaustive
search on \textsc{Sat} at fixed input size is correct at every scale, so no
scale below a candidate threshold ever fails. Section~\ref{sec:members} adds a
measured exclusion, where changing only the read-out of a member costs it
condition~(iii).

Table~\ref{tab:symbols} collects every symbol the paper uses, with the place
each one is defined.

\begin{table}[htbp]
\centering
\makebox[\textwidth][c]{\begin{minipage}{1.12\textwidth}\centering
\caption{\textbf{Every symbol the paper uses, and what it is for.} The first
block is the machine, the second the class, the third the measure. A reader who
loses the thread of a later section should be able to recover it here without
going back.}
\label{tab:symbols}
\footnotesize
\setlength{\tabcolsep}{5pt}
\begin{tabular}{@{}llll@{}}
\toprule
Symbol & Name & Defined & In words \\
\midrule
\multicolumn{4}{@{}l}{\emph{the machine}}\\
$n$        & instance size            & ---            & length of the task description, which does not grow \\
$P$        & program size             & Def.~\ref{def:sitm} & number of trainable parameters \\
$T$        & updates                  & Def.~\ref{def:sitm} & how many times an example has been used, cumulative \\
$B$        & batch size               & Def.~\ref{def:sitm} & examples per step; $T=N_{\mathrm{steps}}\times B$ \\
$S=(P,T)$  & scale                    & Def.~\ref{def:sitm} & the two resources together, ordered coordinatewise \\
$G,A,R$    & generator, rule, read-out & Def.~\ref{def:sitm} & builds the machine, updates it, reads the answer off \\
$w_{0},w$  & parameter state          & Def.~\ref{def:sitm} & what $G$ emits, and what $A$ rewrites \\
\addlinespace
\multicolumn{4}{@{}l}{\emph{the class}}\\
$\Pi$      & objective                & Eq.~\eqref{eq:core} & the hard problem being minimized \\
$\hat p_{S}$ & output                 & Eq.~\eqref{eq:scale} & what the process produces at scale $S$ \\
$\dist$    & distance                 & Eq.~\eqref{eq:scale} & how far the output is from the target \\
$\varepsilon$ & threshold             & Def.~\ref{def:superp} & how close counts as success; a choice, not derived \\
$\Scrit$   & critical scale           & Def.~\ref{def:superp} & below it the process fails, above it it succeeds \\
$C_{\mathrm{step}}$ & step cost       & Def.~\ref{def:sitm} & cost of one application of $A$ \\
$\mathcal{A}$ & admissible rules      & Thm.~\ref{thm:optexists} & minibatch gradients, $O(P)$ state, applied uniformly \\
$\mathcal{A}_{\mathrm{stat}}$ & statistical rules & Thm.~\ref{thm:sqbound} & the subfamily the lower bound is proved against \\
$\le_{\mathrm{SP}}$ & reduction       & Def.~\ref{def:red} & carries critical work from one task to another \\
$\alpha,\beta,\gamma$ & its three maps & Def.~\ref{def:red} & on instances, on scales, on read-outs \\
$\SuperP[f]$ & level by work          & p.~\pageref{thm:hier} & members whose critical compute is at most $f$ \\
$\SuperP\langle d\rangle$ & level by dimension & Thm.~\ref{thm:complete} & members whose data lies in $[-1,1]^{d}$ \\
\addlinespace
\multicolumn{4}{@{}l}{\emph{the measure}}\\
$C(A,\Pi)$ & critical compute         & Def.~\ref{def:cost} & least $P\cdot T$ from which the process succeeds \\
$C^{*}(\Pi)$ & intrinsic              & Thm.~\ref{thm:optexists} & the same, minimized over every admissible rule \\
$\kappa$   & step degree              & Def.~\ref{def:work} & the power of $P$ in the cost of one step \\
$e$        & batch exponent           & Def.~\ref{def:work} & the power of $B$ in the same \\
$W(A,\Pi)$ & critical work            & Def.~\ref{def:work} & $C$ again, but charging for an expensive step \\
$W^{*}(\Pi)$ & intrinsic              & Def.~\ref{def:eff} & the least critical work any admissible rule needs \\
$W^{*}_{\mathrm{stat}}$ & intrinsic, statistical & Def.~\ref{def:eff} & the same, over $\mathcal{A}_{\mathrm{stat}}$ only; every lower bound uses this \\
$\rho(A,\Pi)$ & efficiency ratio      & Def.~\ref{def:eff} & $W/W^{*}$; how much a rule wastes. Never measured \\
$\sigma$   & spread                   & Def.~\ref{def:chi} & standard deviation of the result across seeds \\
$\chi$     & susceptibility           & Def.~\ref{def:chi} & how sharp the crossing is; needs no $\varepsilon$ \\$\mathrm{par}_{U}$ & parity function & Thm.~\ref{thm:sqbound} & the hard task of the lower bound; $U\subseteq\{1,\dots,n\}$ \\
$\ell(w;x)$ & loss & Eq.~\eqref{eq:induced} & the objective at one instance; $L$ with a subscript is a language \\

\bottomrule
\end{tabular}
\end{minipage}}
\end{table}

\section{The NP-hard core is real, not assumed}
\label{sec:core}

Condition~(i) holds for the transformer itself. Hardness of deep networks is
often asserted informally. We prove it for the architecture in
use\cite{vaswani2017attention}, with attention frozen so that the hardness cannot
be blamed on attention doing unbounded work.

The question below is whether a fixed transformer block can be made to
classify a dataset without a single mistake. It is NP-complete.

\begin{theorem}[Training a transformer to fit its data exactly is NP-complete]
\label{thm:npc}
Let \textsc{X-Former-Cons} be the following problem. Fix a one-block, one-head
transformer encoder of model dimension $d$ and feed-forward width $h$. All
attention matrices are frozen to constants in $\{-1,0,1\}$. Only the two
feed-forward matrices
$\widetilde W^{(1)}\in\mathbb{Z}^{h\times d}$ and
$\widetilde W^{(2)}\in\mathbb{Z}^{1\times h}$ are trainable. Given a labeled
multiset $\mathcal{D}\subseteq[-1,1]^{d}\times\{0,1\}$ and a bound $B$ in unary,
decide whether integer weights in $[-B,B]$ exist that achieve zero $0/1$ error
on $\mathcal{D}$. Then \textsc{X-Former-Cons} is NP-complete.
\end{theorem}

\begin{figure}[t]
\centering
\includegraphics[width=\textwidth]{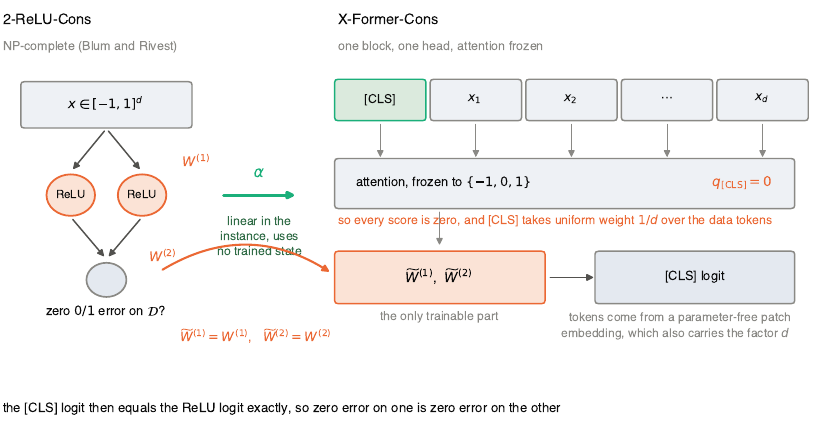}
\caption{\textbf{The reduction behind Theorem~\ref{thm:npc}.} On the left, the
NP-complete question: can two ReLU units and an output layer classify a labeled
set without a single mistake? On the right, the transformer block it is mapped
to. Every attention matrix is frozen to a constant in $\{-1,0,1\}$, and the
$[\textsc{cls}]$ query is set to zero. Every attention score therefore vanishes
whatever the data is, and the token takes uniform weight $1/d$ over the others.
The map $\alpha$ is linear in the instance and touches no trained state, which
is what keeps the reduction from doing the learning itself. Hardness therefore sits in the feed-forward fit
and cannot be blamed on attention.}
\label{fig:xformer}
\end{figure}

The proof is in Supplementary Section~S2, and it reduces \textsc{ReLU-Cons} to
\textsc{X-Former-Cons} in $O(hd)$ arithmetic operations. \textsc{ReLU-Cons} is
NP-complete by Blum and Rivest\cite{blum1992training} and
\v{S}\'ima\cite{sima2002learning}. Each example enters as a length-$(d{+}1)$
token sequence under a parameter-free patch embedding. The $[\textsc{cls}]$ query is the zero vector, so every
attention score is zero regardless of the data and the token takes uniform
weight $1/d$ over data tokens, and none over itself. Tying $\widetilde W^{(1)}=W^{(1)}$ and
$\widetilde W^{(2)}=W^{(2)}$ then makes the $[\textsc{cls}]$ logit equal the ReLU
logit exactly. Membership in NP follows from the $O(dh\log B)$-bit witness.
Training a transformer to fit its data is therefore NP-hard, and condition~(i)
holds for the architecture people actually use. Figure~\ref{fig:xformer} draws the reduction. The two-ReLU question is on the left and
the transformer block it maps to is on the right. The attention is frozen, so
nothing in the hardness can be attributed to it.

\section{Super-P is the class of large language model training}
\label{sec:llm}

\SuperP{} is not an abstract class that large language model training happens to
join. It
was built to hold that one procedure, and that procedure is its defining member.
The correspondence is exact, term by term.

\begin{table}[h]
\centering
\small
\begin{tabular}{lll}
\toprule
\SuperP{} & Large-model training & Established by \\
\midrule
NP-hard core $\Pi$        & non-convex cross-entropy over weights & Theorem~\ref{thm:npc} \\
local rule $A$            & one AdamW step on a minibatch         & $C_{\mathrm{step}}=O(PB)$ \\
scale $P$                 & trainable parameter count            & declared \\
scale $T$                 & cumulative instance-level updates     & declared \\
distance $\dist$          & $1-$accuracy, or excess cross-entropy & measured \\
critical scale $\Scrit$   & the compute at which competence appears & Fig.~\ref{fig:sweeps} \\
\bottomrule
\end{tabular}
\end{table}

Reading the table downward is a membership certificate. Condition~(i) holds by
Theorem~\ref{thm:npc}, proved for the transformer itself rather than for a proxy.
Condition~(ii) holds by inspection. A gradient step touches every parameter once
per example in the batch, so it costs $O(PB)$, and the rule never changes during
the run. Condition~(iii) is the empirical claim, and the sweeps below measure it.

Given a large language model, there always exists a \SuperP{} solution. That is
what the theorem below says, it holds by the definition rather than by analogy,
and it is what the sweeps go on to test.

\begin{theorem}[Given a large language model, there always exists a \SuperP{} solution]
\label{thm:member}
Let $\Pi$ be exact-fit training of the transformer of Theorem~\ref{thm:npc},
let $A$ be a first-order rule with $C_{\mathrm{step}}=O(PB)$, and fix a
threshold $\varepsilon$ smaller than the distance achieved by the constant
predictor. Suppose
\begin{enumerate}\itemsep2pt
\item[(H1)] \emph{attainability}: there is a finite scale
      $S_{0}=(P_{0},T_{0})$, with $P_{0},T_{0}>1$, at which
      $\mathbb{E}[\dist(\hat p_{S_{0}},p_{\mathrm{target}})]\le\varepsilon$;
\item[(H2)] \emph{monotonicity above $S_{0}$}: every $S\ge S_{0}$ satisfies the
      same bound.
\end{enumerate}
Then $(\Pi,A,S)\in\SuperP$.
\end{theorem}

\begin{proof}
Condition~(i) is Theorem~\ref{thm:npc}. Condition~(ii) holds by inspection,
since a gradient step touches each parameter once per example in the batch.
For condition~(iii) take $\Scrit=S_{0}$: the success half is (H1) together with
(H2), and for the failure half take the scale $(1,1)$, which is below $S_{0}$
componentwise. A single parameter updated once cannot separate a dataset
carrying both labels, so its distance is at least that of the constant
predictor and exceeds $\varepsilon$ by the choice of threshold.
\end{proof}

\begin{figure}[htbp]
\centering
\includegraphics[width=0.68\textwidth]{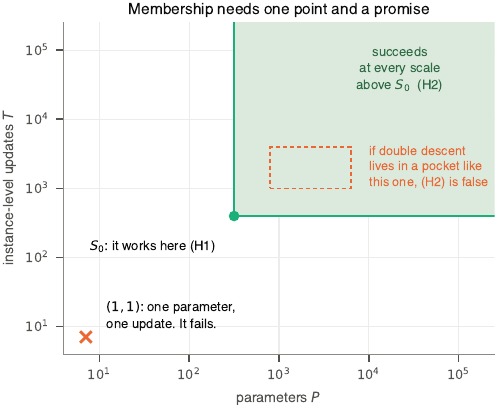}
\caption{\textbf{What Theorem~\ref{thm:member} asks for.} Parameters across,
updates up, both logarithmic. (H1) supplies one scale $S_{0}$ at which the
process works. (H2) supplies the shaded quadrant above it, and that is the part
that is assumed rather than proved. The failing scale the definition also
requires is $(1,1)$: a single parameter updated once cannot separate a dataset
carrying both labels. The dashed box marks the shape of a counterexample. If double descent\cite{belkin2019reconciling,nakkiran2020deep} or over-training
puts a pocket of failure anywhere inside the quadrant, the success region is not upward closed and the theorem does not
apply.}
\label{fig:membership}
\end{figure}

Figure~\ref{fig:membership} places the two hypotheses in the $(P,T)$ plane.
(H1) supplies one scale at which the process works; (H2) supplies the whole
quadrant above it, and that is the part assumed, not proved. Double
descent is a known counterexample to monotonicity, which is why the hypothesis is stated
and not absorbed.

The theorem is worth stating for what it makes explicit rather than for its
proof, which is short. Conditions~(i) and~(ii) are settled facts about
transformers and gradient rules. Everything contingent is in (H1) and (H2), and
of the two only (H2) is interesting.

(H1) says the model eventually works. For language modeling that is the
observation the field is built on. (H2) says that once it works, more scale does
not break it, which is neither obvious nor always true. Double descent is a documented failure
of it in $P$\cite{belkin2019reconciling,nakkiran2020deep}: test error rises
before it falls again.
Overtraining is the same failure in $T$. Where either regime is crossed, the
success region is not upward closed and the theorem does not apply.

So the honest form of ``a \SuperP{} solution always exists'' is narrower. It
exists whenever training is monotone above the point where it starts working.
That is a claim about the loss landscape, not about complexity. It can be
checked, and it is what a counterexample would have to break.

Both ways of dropping it fail. Without (H2) the claim is false. With $\Scrit$
left unbounded it is close to vacuous, since enough parameters memorize any
finite domain. The content lives between those two failures.

\subsection{Why this requires a class of algorithms}
\class{P} and \class{NP} are classes of \emph{problems}. A language belongs to
\class{NP} because of a property of the problem, and the algorithm is quantified
away. \SuperP{} is a class of processes $(\Pi,A,S)$, and membership is not a
property of $\Pi$ alone.

Change the optimizer and the objective does not change, but the training run
does. One rule may reach competence at a finite scale while another never does.
Two rules that both belong may have critical scales orders of magnitude apart. A
class that discards the algorithm can state neither fact.

Classifying algorithms is also what lets the class carry a failure clause. One
cannot say of a \emph{problem} that it fails below a threshold. Failure is a
property of a procedure. That is why \SuperP{} cannot be recovered by
intersecting or relativizing existing classes. Each of them quantifies the
algorithm away at the outset, and the failure clause is the substance of
condition~(iii).

\section{Measuring complexity inside the class}
\label{sec:measure}

Membership alone says too little. Reporting that a language lies in \class{P}
does not distinguish $n\log n$ from $n^{100}$, and the same gap opens inside
\SuperP. Many update rules train the same model, and many of them satisfy all
three conditions. They are not equally good. The class needs a measure that says
so.

\begin{definition}[Critical compute]
\label{def:cost}
Let $(\Pi,A)$ have a polynomial-cost local update rule and admit a critical
scale at tolerance $\varepsilon$; that is, let it satisfy
conditions~(ii) and~(iii) of Definition~\ref{def:superp}, whether or not its
core is NP-hard. Write
\begin{equation}
  \mathcal{S}(A,\Pi)\;=\;\bigl\{(P,T):\;\forall S\ge(P,T),\;
  \mathbb{E}[\dist]\le\varepsilon \bigr\}
  \label{eq:successregion}
\end{equation}
for the set of scales from which the process succeeds onward. Its
\emph{critical compute} is the least compute anywhere in that set,
\begin{equation}
  C(A,\Pi)\;=\;\min_{(P,T)\in\mathcal{S}(A,\Pi)} P\cdot T
  \;\in\;\mathbb{N}\cup\{\infty\},
  \label{eq:cost}
\end{equation}
with $C=\infty$ when $\mathcal{S}(A,\Pi)$ is empty. Taking a minimum over the whole set is what makes the quantity well defined.
Evaluating $\Pcrit\cdot\Tcrit$ at ``the'' critical scale would not: the
componentwise order leaves $\mathcal{S}$ with an antichain of minimal elements
rather than a single least one, and different members of that antichain carry
different products. The
minimum exists because the products form a non-empty set of natural numbers. Write $A_{1}\preceq A_{2}$ when
$C(A_{1},\Pi)=O\bigl(C(A_{2},\Pi)\bigr)$.
\end{definition}

\begin{figure}[htbp]
\centering
\includegraphics[width=0.70\textwidth]{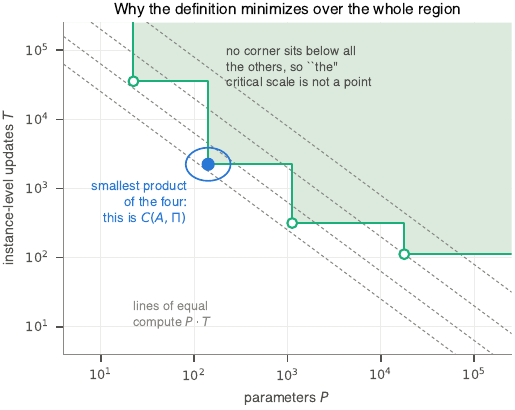}
\caption{\textbf{Why Definition~\ref{def:cost} minimizes over a region.} The
scales from which a process succeeds onward form an upward-closed set whose
lower boundary is a staircase. Its corners are minimal: none of them sits below
another, so there is no single least scale to evaluate. The dashed lines join
scales of equal compute, which are straight with slope $-1$ in these
coordinates. Different corners meet different ones, so they cost different amounts, and the
corner touching the lowest such line is the critical compute.}
\label{fig:critical}
\end{figure}

Figure~\ref{fig:critical} shows why the minimum runs over the whole region. The
success set has a staircase boundary whose corners are mutually incomparable, so
there is no single least scale at which to evaluate the product.

One consequence of that definition stands on its own, because it
governs how every critical scale in this paper was located. The budget at which
a process first meets the threshold need not be the budget from which it meets
it onward.

\begin{proposition}[The first crossing is only a lower bound on the critical scale]
\label{prop:firstcross}
Fix a program size $P$ and write
$\sigma(T)=\mathbb{E}[\dist(\hat p_{(P,T)},p_{\mathrm{target}})]$. Let
\begin{equation}
  T_{1}=\min\{T:\sigma(T)\le\varepsilon\},
  \qquad
  T_{\mathrm{c}}=\min\{T:(P,T)\in\mathcal{S}(A,\Pi)\},
  \label{eq:firstcross}
\end{equation}
the first budget at which the process meets the threshold, and the least budget
from which it meets it onward. Then
\begin{enumerate}\itemsep2pt
\item[(a)] $T_{1}\le T_{\mathrm{c}}$, and both are finite exactly when
      condition~(iii) holds at $P$;
\item[(b)] $T_{1}=T_{\mathrm{c}}$ if and only if $\sigma(T)\le\varepsilon$ for
      every $T\ge T_{1}$;
\item[(c)] a grid whose largest budget is $T_{\max}$ certifies the condition
      in~(b) only for $T\le T_{\max}$, and nothing in
      Definition~\ref{def:superp} bounds the ratio $T_{\mathrm{c}}/T_{1}$.
\end{enumerate}
\end{proposition}

\begin{proof}
(a) Every $(P,T)\in\mathcal{S}(A,\Pi)$ satisfies $\sigma(T)\le\varepsilon$ by
Eq.~\eqref{eq:successregion}, taking $S=(P,T)$ itself. So the set defining
$T_{\mathrm{c}}$ is contained in the set defining $T_{1}$, and a minimum over a
subset is at least as large.

(b) is Eq.~\eqref{eq:successregion} read at $T_{1}$. The pair $(P,T_{1})$ lies
in $\mathcal{S}(A,\Pi)$ exactly when the bound holds from $T_{1}$ onward.

(c) A sweep evaluates $\sigma$ at its sampled budgets and nowhere else, and
Definition~\ref{def:superp} constrains $\sigma$ neither between them nor above
the largest. So no finite grid distinguishes the two cases in~(b) beyond its own
range.
\end{proof}

Part~(c) is not a technicality here. The lattice member of the section below crosses at $8\times10^{3}$ and fails
again from $7\times10^{5}$. Its $T_{\mathrm{c}}/T_{1}$ is about
$1.3\times10^{3}$, so reading the first crossing as the critical scale would
have been wrong by three orders of magnitude. The
language-model sweeps show no such excursion, in any of the eight reported here,
the pre-training sweep included.
But the failing band on the lattice begins $1.94$ decades past its first
crossing, and no language-model grid in this paper extends further than $1.6$
decades past its own. What we have is seven crossings that hold as far as we
looked, and a measured case of one that did not, at a distance we never reached.

Equation~\eqref{eq:cost} is the counterpart of running time. Classical analysis
counts steps as the input grows; this counts compute at the point where
competence appears. Both are what the practitioner pays for. It does not require condition~(i). So the same measure ranks every training
procedure that has a transition, and NP-hardness stays a condition for
membership rather than a precondition for measuring.

Batch size does not appear in Eq.~\eqref{eq:cost}. That is deliberate, and it
is not an argument by itself. Whether the $T$ at which a process crosses
threshold is unchanged by $B$ is a question about the process. Larger batches
do carry less gradient noise. Theorem~\ref{thm:sqbound} settles it for the lower bound, where $B$ cancels
exactly. The bound lands on the same product, which is evidence that the choice of
$P\cdot T$ tracks something real and is not merely convenient.

The family of admissible rules is countable, and that alone settles whether a
best one exists. Write $\mathcal{A}$ for the rules that read only minibatch
gradients, carry $O(P)$ state, and are applied uniformly at every step. Each has
a finite description, so there are countably many.

Given a large language model, there always exists a best \SuperP{} algorithm
for training it. Among all the rules that could train the model, one is
cheapest, and the theorem says that rule is reached rather than merely
approached. It does not say how to find it: the argument is the well-ordering
principle and is not constructive.

\begin{theorem}[Given a large language model, there always exists a best
\SuperP{} training algorithm]
\label{thm:optexists}
Fix $\Pi$, $\mathcal{A}$, and a tolerance $\varepsilon>0$, and write
\begin{equation}
  \mathcal{S}^{*}(\Pi)\;=\;\bigcup_{A\in\mathcal{A}}\mathcal{S}(A,\Pi)
  \;\subseteq\;\mathbb{N}^{2}
  \label{eq:sstar}
\end{equation}
for the scales from which \emph{some} admissible rule succeeds onward. Suppose
$\mathcal{S}^{*}(\Pi)$ is non-empty. Then
\begin{enumerate}\itemsep2pt
\item[(a)] the intrinsic critical compute
      $C^{*}(\Pi)=\min_{A\in\mathcal{A}}C(A,\Pi)$ is attained by some
      $A^{*}\in\mathcal{A}$, so it is a minimum and not merely an infimum;
\item[(b)] the Pareto-minimal elements of $\mathcal{S}^{*}(\Pi)$ are non-empty
      in number and \emph{finite} in number.
\end{enumerate}
There is no third claim to be had here. A componentwise order on $\mathbb{N}^{2}$ has no least element in general. So
``the'' optimal critical scale is not a point, and part~(b) is the correct form
of the statement. A minimum exists only once the two coordinates are combined
into their product, which is part~(a).
\end{theorem}

\begin{proof}
(a) $\{C(A,\Pi):A\in\mathcal{A},\,C(A,\Pi)<\infty\}$ is a non-empty subset of
$\mathbb{N}$, so it has a least element by the well-ordering principle. Any rule
attaining it is optimal.

(b) $\mathcal{S}^{*}(\Pi)$ is a non-empty subset of $\mathbb{N}^{2}$. The
componentwise order on $\mathbb{N}^{k}$ is a well-quasi-order, so it is
well-founded, giving at least one minimal element, and Dickson's lemma bounds
the minimal elements of any subset to finitely many.
\end{proof}

\begin{figure}[htbp]
\centering
\includegraphics[width=\textwidth]{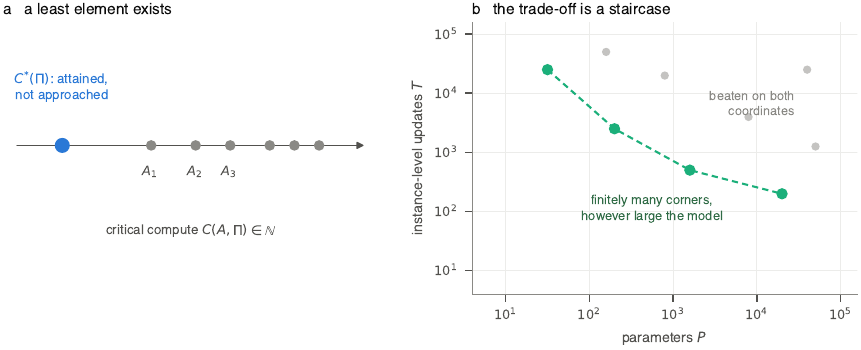}
\caption{\textbf{The two finiteness facts behind Theorem~\ref{thm:optexists}.}
(\textbf{a})~Every rule has a critical compute, and those values are natural
numbers. A non-empty set of natural numbers has a least element. So the cheapest rule is reached, not
approached, and $C^{*}(\Pi)$ is a minimum and not an infimum. (\textbf{b})~Ranked by the scale itself rather than by the product, the
non-dominated rules form a staircase. Dickson's lemma bounds its corners to
finitely many, however large the model. Neither part says how to find the rule
that attains either.}
\label{fig:optimal}
\end{figure}

Figure~\ref{fig:optimal} separates the two finiteness facts the proof uses. One
makes $C^{*}(\Pi)$ a minimum rather than an infimum, so the cheapest rule is
reached and not merely approached. The other bounds the minimal scales to
finitely many.

The proof is two lines and we claim no more for it than it earns. It licenses treating $C^{*}$ as a minimum. The cheapest training algorithm for
a model is then a well-defined object, not a limit never reached. Part~(b)
adds that the trade-off between parameters and updates has finitely many
corners, however large the model. Neither part gives a way to find $A^{*}$.

The substantive question is how large that minimum can be. It can be
exponential.

\begin{theorem}[Some tasks need exponential compute before any rule succeeds]
\label{thm:sqbound}
Let $\Pi_{n}$ be the task of learning an unknown parity
$\mathrm{par}_{U}(x)=(-1)^{\langle U,x\rangle}$ on $\{0,1\}^{n}$ under the uniform
distribution, the unknown being a subset $U\subseteq\{1,\dots,n\}$. The index is
written $U$ and not $S$ because $S$ denotes a scale everywhere else in this
paper. Let $\mathcal{A}_{\mathrm{stat}}\subseteq\mathcal{A}$ consist of
the rules that access the data distribution only as a statistical-query learner
does\cite{kearns1998sq}, that is, whose only access at each step is a
minibatch estimate of $P$ statistics with per-coordinate range bounded by~$1$.
Then there is an absolute constant $c>0$ such that every
$A\in\mathcal{A}_{\mathrm{stat}}$ satisfies
\begin{equation}
  C(A,\Pi_{n})\;\ge\;c\,\bigl(2^{n}-1\bigr),
  \label{eq:sqbound}
\end{equation}
and therefore $C^{*}(\Pi_{n})=\Omega(2^{n})$, independently of batch size.
\end{theorem}

\begin{proof}
\emph{Step 1: one step is a batch of statistical queries.}
A step forms
\begin{equation}
  \widehat{\nabla}_{j}\;=\;\frac1B\sum_{i\in\mathrm{batch}}
  \partial_{w_{j}}\ell(w;x_{i},y_{i}),
  \qquad j=1,\dots,P .
  \label{eq:mbgrad}
\end{equation}
Each $\widehat{\nabla}_{j}$ is an empirical mean of a function with range in
$[-1,1]$ over $B$ independent draws. So by Hoeffding's
inequality\cite{hoeffding1963probability},
$|\widehat{\nabla}_{j}-\mathbb{E}\,\partial_{w_{j}}\ell|\le\tau$ holds with
probability at least $1-\eta$ once $\tau\ge\sqrt{\ln(2/\eta)/(2B)}$. Each coordinate is
therefore an answer of tolerance $\tau=\Theta(B^{-1/2})$, up to logarithmic
factors.

That these answers may be treated as statistical queries is the hypothesis
defining $\mathcal{A}_{\mathrm{stat}}$, not something established here. A
minibatch mean is a particular random value, whereas a statistical query oracle
may return any value within tolerance. The two coincide only for rules whose
sole access to the distribution is through such estimates. Restricting to that
family is what the theorem assumes; it is not a proof that gradient descent in
general lies inside the statistical query model.

A run at scale $(P,T)$ makes $T/B$ steps of $P$ queries each, hence
\begin{equation}
  q\;=\;\frac{P\,T}{B}\quad\text{queries at tolerance}\quad
  \tau^{2}\;=\;c_{0}/B,\qquad c_{0}=\Theta(1).
  \label{eq:qcount}
\end{equation}

\emph{Step 2: parity resists statistical queries.}
That parity is hard for statistical queries is
classical\cite{blum1994weakly,kearns1998sq}. We rederive it here rather than
cite a constant. The bound has to be carried through
Eq.~\eqref{eq:qcount} with the tolerance and the query count both written in
terms of $B$. That is what makes the batch size cancel in Step~3.
Write a query as $\varphi(x,y)$ with $|\varphi|\le1$, and split it by the label,
$\varphi(x,y)=\varphi_{+}(x)\mathbf 1[y{=}1]+\varphi_{-}(x)\mathbf 1[y{=}{-}1]$.
Since $y=\mathrm{par}_{U}(x)$,
\[
  \mathbb{E}[\varphi]
  =\underbrace{\mathbb{E}_{x}\Bigl[\tfrac{\varphi_{+}+\varphi_{-}}{2}\Bigr]}
   _{\text{independent of }U}
  +\bigl\langle \psi,\mathrm{par}_{U}\bigr\rangle,
  \qquad
  \psi=\tfrac{\varphi_{+}-\varphi_{-}}{2},\quad|\psi|\le1 .
\]
The parities are orthonormal in $L^{2}$ of the uniform distribution. Parseval
therefore gives
\[
  \sum_{U}\langle\psi,\mathrm{par}_{U}\rangle^{2}=\|\psi\|^{2}\le1,
  \qquad\text{hence}\qquad
  \bigl|\{U:|\langle\psi,\mathrm{par}_{U}\rangle|>\tau\}\bigr|<1/\tau^{2}.
\]

An adversary answers every query with its $U$-independent part. That answer is within $\tau$ of the truth for all but fewer than $1/\tau^{2}$ of
the $2^{n}$ candidate targets. So $q$ queries leave more than
$2^{n}-q/\tau^{2}$ candidates consistent with every answer received. If $q/\tau^{2}<2^{n}-1$, at least two
targets remain consistent with everything the learner has seen. The two are
orthogonal, so any single output is uncorrelated with at least one of them, and
the learner fails on that target. Crossing the accuracy threshold therefore
requires
\begin{equation}
  q\;\ge\;\tau^{2}\bigl(2^{n}-1\bigr).
  \label{eq:sqneed}
\end{equation}

\emph{Step 3: combine.}
Substituting Eq.~\eqref{eq:qcount} into Eq.~\eqref{eq:sqneed},
\[
  \frac{P\,T}{B}\;\ge\;\frac{c_{0}\,(2^{n}-1)}{B},
  \qquad\text{so}\qquad
  P\,T\;\ge\;c_{0}\,(2^{n}-1).
\]
The batch size cancels, with $c=c_{0}$ the constant of
Eq.~\eqref{eq:qcount}. Evaluating at the critical scale gives
Eq.~\eqref{eq:sqbound}, and taking the minimum over
$\mathcal{A}_{\mathrm{stat}}$ gives the claim.
\end{proof}

The batch size cancels, and that is the part of Theorem~\ref{thm:sqbound} worth
pausing on. Two dependencies on $B$ enter the argument from unrelated
directions. A run at scale $(P,T)$ issues $q=PT/B$ queries, so larger batches mean fewer
of them. Hoeffding puts the tolerance of each query at $\tau^{2}=c_{0}/B$, so
larger batches make each one sharper. The two effects are exactly opposed. The statistical
query bound $q\ge\tau^{2}(2^{n}-1)$ multiplies these together and the two
factors of $B$ divide out exactly, leaving a constraint on $P\cdot T$ alone.

Nothing arranged that. Definition~\ref{def:cost} took the product $P\cdot T$ as
the measure for a practical reason, because it is the compute a training run
actually costs. The lower bound arrives from Parseval orthogonality and a
concentration inequality, which know nothing about that choice, and lands on the
same product. Had the invariant been $P$, or $T$, or $P\sqrt{T}$, the cancellation would not
have happened. The measure would then have stood exposed as a convenient way
of turning two resources into one. It is evidence that
$P\cdot T$ is the quantity the problem itself is indexed by, obtained from a
direction that was not looking for it.

The practical reading is that no schedule evades the bound. Larger batches, batch
ramps and warm-up all trade steps against precision per step, and the bound is
blind to the trade.

The bound is also unconditional, resting on Parseval and Hoeffding rather than
on \class{P}$\neq$\class{NP} or any cryptographic assumption. A measure without a lower bound is bookkeeping, and this is the one result here
that no experiment can disturb.

Two limits bound it, and both are named, not glossed. The hypothesis $\mathcal{A}_{\mathrm{stat}}$ is doing real work.
Full-precision gradient descent on a fixed finite sample is not strictly a
statistical query algorithm, because it can memorize individual examples. And
parity itself is solvable in polynomial time by Gaussian elimination. The theorem says what \emph{local
gradient rules} can do, which is exactly the family $C^{*}$ quantifies over, and
that restriction is the point rather than a weakness. Separately, $\Pi_{n}$ is not itself a \SuperP{} member. The argument does not
need it to be: Definition~\ref{def:cost} was deliberately separated from
condition~(i). But a task that is both NP-hard at its core and provably
exponential in critical scale would let the theorem be read directly as a
statement about the class. We do not have
one.

\subsection{The one hypothesis the lower bound rests on}
\label{sec:astat}

The hypothesis cannot be removed by bounding the precision. That was the natural repair, and it does not
hold. Every implementation computes gradients to a fixed
number of bits, so the question was whether $P\cdot T=\Omega(2^{n})$ survives
for rules whose access at each step is a $b$-bit minibatch gradient. It does
not, for any $b$.

\begin{proposition}[Bounded precision does not restore the bound]
\label{prop:noprecision}
Fix any $b\ge2$. There is a rule $A\in\mathcal{A}$, with $B=1$ and $P=n^{2}$,
whose only access to the data at each step is the minibatch gradient rounded to
$b$ bits on a fixed uniform grid over $[-1,1]$, and which reaches accuracy $1$
on $\Pi_{n}$ at
\begin{equation}
  P\cdot T \;=\; O(n^{3}).
  \label{eq:noprec}
\end{equation}
\end{proposition}

\begin{proof}
Take the model linear, $\ell(w;x,y)=\tfrac12(\langle w,x\rangle-y)^{2}$, with
the instance placed in the first $n$ of the $P$ coordinates. Let the generator
emit $w=0$ and let the rule leave $w$ where it is. The $B=1$ gradient is then
\begin{equation}
  \widehat\nabla \;=\; (\langle w,x\rangle-y)\,x \;=\; -\,y\,x ,
  \label{eq:leak}
\end{equation}
whose entries lie in $\{0,+1,-1\}$. A fixed uniform grid of $b\ge2$ bits on
$[-1,1]$ represents those three values exactly, so rounding is the identity on
$\widehat\nabla$ and the number of bits never enters. One step therefore returns
the support of $x$, which is $x$, and the common sign of the surviving
coordinates, which is $-y$.

The rule adds the row $(x,y)$ to a basis in row-echelon form over
$\mathrm{GF}(2)$, kept in the parameter block. That basis is $n^{2}$ bits, which
is $O(P)$. After $n+O(1)$ steps it has rank $n$ and determines $U$. The read-out
$R$ evaluates $\mathrm{par}_{\widehat U}$ from it, which is what
Section~\ref{sec:members} insists a read-out is entitled to do. The rule is
first order, costs $O(PB)$ per step, holds $O(P)$ state and is applied
uniformly, so $A\in\mathcal{A}$. With $T=n+O(1)$ and $P=n^{2}$,
Eq.~\eqref{eq:noprec} follows.
\end{proof}

We ran it. Ten seeds at each of $n=12$ to $36$ and each of
$b=2,3,4,8,16,32$, so $420$ runs, and every one recovers $U$ exactly. The
median $P\cdot T$ tracks $n^{3}$ to within four per cent, and at $n=36$ it is
$4.7\times10^{4}$ against a claimed $6.9\times10^{10}$. The step count does not
move with $b$ at all, which is what Eq.~\eqref{eq:leak} predicts and is the
point of the construction.

What does remove the hypothesis is a bound on memory. An SITM rule holds $P$
numbers of $b$ bits, so $Pb$ bits of state. Learning parity from a stream is
known to require either $\Omega(n^{2})$ bits of memory or $2^{\Omega(n)}$
samples\cite{raz2019parity}. A rule that sees only gradients sees no more than
one that sees the examples, so the same bound binds it. For $Pb=o(n^{2})$ this
gives $P\cdot T=2^{\Omega(n)}$ with no statistical-query hypothesis at all, and
Proposition~\ref{prop:noprecision} shows the threshold sits where it should:
at $Pb=\Theta(n^{2})$ the bound is already false.

At the scales this paper measures, that memory condition does not hold. A model
with $10^{9}$ parameters at $16$ bits carries $1.6\times10^{10}$ bits, against
$n^{2}$ under a thousand for any $n$ whose $2^{n}$ is worth discussing. So on
the rules people actually run, no unconditional bound of this shape can hold. A
hypothesis restricting how the data is read is not a convenience there. It is
forced. That is the case for $\mathcal{A}_{\mathrm{stat}}$, and it is stronger than the
one we could make before. It says why no weaker assumption of the counting kind
will do.

\begin{openproblem}[What replaces the memory bound at large $P$]
\label{op:stat}
For $Pb=o(n^{2})$ the lower bound holds unconditionally. For
$Pb=\Theta(n^{2})$ it is false. Is there a restriction on the rule, weaker than
$\mathcal{A}_{\mathrm{stat}}$ and satisfied by rules people run, under which
$P\cdot T=\Omega(2^{n})$ survives at $Pb\gg n^{2}$?
\end{openproblem}

\begin{figure}[htbp]
\centering
\includegraphics[width=\textwidth]{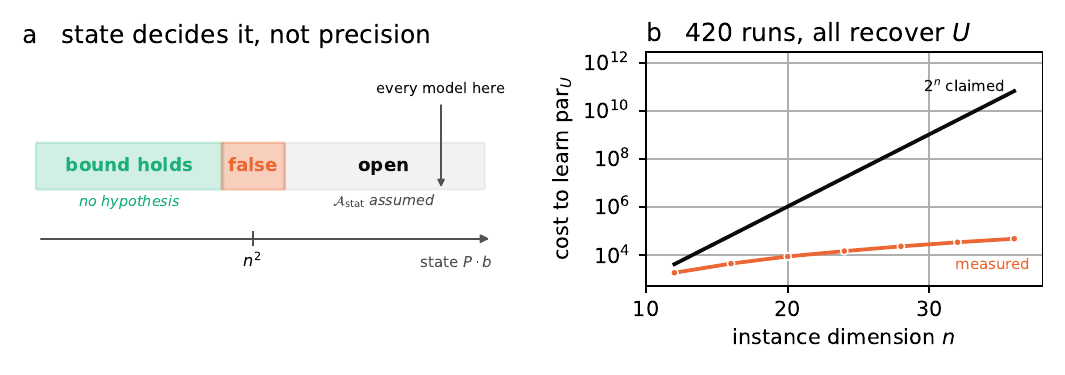}
\caption{\textbf{Where the one unconditional bound reaches, and where it stops.}
(\textbf{a})~What decides is the state a rule carries, $P\cdot b$ bits, read
against $n^{2}$. Below that the bound holds with no hypothesis at
all\cite{raz2019parity}. At $\Theta(n^{2})$ it is false, and
Proposition~\ref{prop:noprecision} is the rule that breaks it. Above it the
question is open, and $\mathcal{A}_{\mathrm{stat}}$ is what
Theorem~\ref{thm:sqbound} assumes there. Every model in this paper sits far to
the right.
(\textbf{b})~That rule, measured. Ten seeds at each of seven dimensions and six
precisions, so $420$ runs, and every one recovers $U$. The measured $P\cdot T$
tracks $n^{3}$ while the bound it breaks is $2^{n}$. The precision never enters,
because rounding is the identity on a gradient whose entries are
$0$ and $\pm1$.}
\label{fig:astat}
\end{figure}

Counting bits will not answer it. The transcript of a run carries $PTb/B$ bits
while the samples it saw carry $Tn$, so a counting argument can forbid
memorization only for $B\gtrsim Pb/n$, which no real batch satisfies. The
surviving route is to control how much of the sampling fluctuation a rule can
convert into information about $U$. Proposition~\ref{prop:noprecision} is
exactly a rule that converts all of it, so any such restriction must exclude
that rule by name or by property. Figure~\ref{fig:astat} draws the two regimes
and the threshold between them.

The next definition says what it means for a rule to waste nothing.

\begin{definition}[Efficiency of a training algorithm]
\label{def:eff}
For $A\in\mathcal{A}$ with $W(A,\Pi)<\infty$, its \emph{efficiency ratio} is
$\rho(A,\Pi)=W(A,\Pi)/W^{*}(\Pi)\ge1$, where
$W^{*}(\Pi)=\min_{A\in\mathcal{A}}W(A,\Pi)$. At equal step degree this is
$C(A,\Pi)/C^{*}(\Pi)$. Write
$W^{*}_{\mathrm{stat}}(\Pi)=\min_{A\in\mathcal{A}_{\mathrm{stat}}}W(A,\Pi)$
for the same quantity restricted to the statistical rules of
Theorem~\ref{thm:sqbound}.
\end{definition}

The two are not interchangeable, and the paper keeps them apart.
$\mathcal{A}_{\mathrm{stat}}$ is a proper subfamily, so
$W^{*}\le W^{*}_{\mathrm{stat}}$, and a lower bound proved over the smaller
family is not a lower bound over the larger one. Every lower bound here is proved
over $\mathcal{A}_{\mathrm{stat}}$, because Theorem~\ref{thm:sqbound} is, so
every statement that consumes one carries the subscript. Statements about a
particular rule, such as $\rho$, use $W^{*}$ without it.

Two rules can need the same scale and still cost different amounts, because a
step is not always the same price. The next definition prices it.

\begin{definition}[Step degree and critical work]
\label{def:work}
Let a rule have step cost $C_{\mathrm{step}}=\Theta(P^{\kappa}B^{e})$, and call $\kappa$
its \emph{step degree}. Its \emph{critical work} is the total operation count at
the transition,
\begin{equation}
  W(A,\Pi)\;=\;\min_{(P,T)\in\mathcal{S}(A,\Pi)}\frac{T}{B}\,C_{\mathrm{step}}
  \;=\;\min_{(P,T)\in\mathcal{S}(A,\Pi)} P^{\kappa}\,T\,B^{\,e-1}.
  \label{eq:work}
\end{equation}
\end{definition}

Two things follow immediately. When the step cost is linear in the batch, which
is the ordinary case, $e=1$ and the batch size drops out, leaving $W=\min P^{\kappa}T$. And when the step is also linear in the parameters, $\kappa=1$ and
$W$ is the critical compute $C$ of Definition~\ref{def:cost}. Critical compute
is the first-degree case of critical work, and nothing said about it so far
needs restating.

The degree matters because condition~(ii) does not see it. Asking only that $C_{\mathrm{step}}$ be polynomial puts a rule costing $O(PB)$
per step in the same class as one costing $O(P^{3}B)$. Membership in \class{P}
does the same to $n\log n$ and $n^{100}$. Classical analysis answers by
reporting the exponent, and this is the same move: report $\kappa$ alongside $C$.

Comparing two rules by $C$ alone is therefore valid only at equal degree. A rule can reach threshold at a smaller scale and still be the more expensive
of the two, because it pays a higher power of $P$ at every step. $W$ settles
it. In the sweeps reported here every rule is a first-order gradient method with
$\kappa=e=1$. So $C$ and $W$ coincide and the distinction does no work. It becomes
live as soon as a second-order or preconditioned rule enters the comparison,
where $\kappa=2$ or $3$ is normal.

The lower bound survives the generalization. Theorem~\ref{thm:sqbound} bounds $P\cdot T$ from below, and $W=P^{\kappa}T\ge P\cdot T$ for every $\kappa\ge1$. So the exponential bound applies to critical work
too. A higher degree loosens it and never evades it.

The next definition measures how sharp a transition is. It needs no agreement
about what counts as success.

\begin{definition}[Susceptibility, and the flat regime]
\label{def:chi}
For a process with spread $\sigma(S)$ measured over the internal randomness,
let
\begin{equation}
  \chi(A,\Pi)\;=\;
  \frac{\displaystyle\max_{T}\Bigl|\frac{\partial\sigma}{\partial\log_{10}T}\Bigr|}
       {\sigma_{\text{plateau}}}
  \label{eq:chi}
\end{equation}
be its \emph{susceptibility}: the steepest change in spread per decade of
budget, in units of the spread it settles to. A process is \emph{critical} when
$\chi$ is large and \emph{flat} when $\chi=O(1)$.

Training is \emph{costly and flat} when $C(A,\Pi)$ is large and $\chi(A,\Pi)$ is
small.
\end{definition}

Equation~\eqref{eq:chi} is free of $\varepsilon$, and that is the point of it.
Condition~(iii) needs a success threshold before it can be checked, and any
threshold is a choice. The sweeps here use $0.85$ for every model but one and
$0.63$ for that one, because its evaluation differs. A reader is entitled to ask
what the conclusion would have been at other values. Susceptibility asks
nothing of the kind. It is computed from the spread alone and needs no target performance. It is
also unmoved by the monotone rescalings of the metric that the first moment is
vulnerable to.

The two ways a process can fail to be critical are worth keeping apart, since
they call for opposite responses.

A process that never learns has $C=\infty$: its plateau sits at the
majority-class rate and its spread is whatever a constant predictor produces.
Nothing is emerging and no scale will help.

A process that learns smoothly has finite $C$ and $\chi=O(1)$: accuracy climbs,
spread declines gently, and no scale is distinguished. This is the regime a
scaling law describes\cite{kaplan2020scaling}, and it is a success in every
practical sense. It is simply not a \SuperP{} transition, and reporting a
critical scale for it would be reporting the point at which an arbitrary
threshold was crossed.

Costly and flat is a diagnosis, not a failure of the model. The run is
expensive and there is no transition to locate. The compute buys smooth
improvement, and the class has nothing to add to that. Cheap and critical is the
opposite corner, and it is where \SuperP{} says something.

The statistic is not ours. Reading a peak in spread as the mark of a boundary is
what this measure was built for elsewhere\cite{stanley1971introduction}. What is
new here is the use: $\chi$ turns class membership into something a
sweep can decide without first agreeing on what counts as success.

Borrowing the statistic does not borrow the claim, and the difference is worth
stating because the word invites the stronger reading. When physicists call
something a transition they mean a limit: the change becomes exactly sharp only
as the system grows without bound, and at any finite size the curve is smooth.
Sharpness on its own does not separate a real boundary from a change that is
merely steep. Definition~\ref{def:superp} asks for neither. It asks for a finite
scale with failure below it and success above it. That is a claim about two
regions rather than about a point, and every result here is of that weaker kind.

If the boundary is real, the crossing should get narrower as the model gets
larger. That is the test, and our measurements do not settle it. Take the
width to be the budget ratio over which the fraction of successful runs goes
from zero to one. The five comparable models give $3.3$, $2.1$, $2.4$, $4.0$ and
$4.0$ across a $47\times$ range in $P$, which is no narrowing at all. But the
crossing spans only three or four grid points in every one of them. So what we
have measured is the spacing of the grid, not the width of anything.

Settling it needs a grid placed inside the crossing rather than around it, eight
to ten budgets within a single factor of four, at three or more program sizes.
That experiment is affordable and we have not run it. Until it is, the honest
statement is the one the definition makes: there is a scale below which these
processes fail and above which they succeed, located to a factor of a few.
Whether the boundary sharpens without limit is Open~Problem~\ref{op:crossover}.

\begin{openproblem}[Does the crossing narrow as the model grows?]
\label{op:crossover}
Does the width of the crossing contract with program size? A negative answer
leaves every result in this paper standing and makes the boundary a steep change
rather than a sharp one. A positive answer would be a considerably stronger
claim than we make anywhere here.
\end{openproblem}

Rules can be ranked two ways: by what they cost, and by how repeatable they
are. Both rankings exist. They need not agree.

\begin{theorem}[Cheapest and steadiest are not always the same rule]
\label{thm:twocrit}
For a rule $A$ with $C(A,\Pi)<\infty$, let
\begin{equation}
  \sigma(A,\Pi)\;=\;\sup_{S\in\mathcal{S}(A,\Pi)}
  \operatorname{sd}\bigl[\dist(\hat p_{S},p_{\mathrm{target}})\bigr]
  \label{eq:sigma}
\end{equation}
be its spread above threshold, the standard deviation taken over the internal
randomness. Order rules by
$A_{1}\preceq A_{2}$ when $C(A_{1},\Pi)\le C(A_{2},\Pi)$ \emph{and}
$\sigma(A_{1},\Pi)\le\sigma(A_{2},\Pi)$. Then
\begin{enumerate}\itemsep2pt
\item[(a)] $\preceq$ is a partial order, and rules can be incomparable;
\item[(b)] its minimal elements are non-empty and finite in number;
\item[(c)] a rule minimal in both coordinates at once need not exist. When one
      does it is the optimum in every sense, and it coincides with the $A^{*}$
      of Theorem~\ref{thm:optexists} exactly when the two orders agree at the
      bottom.
\end{enumerate}
\end{theorem}

\begin{proof}
(a) is immediate from the componentwise definition; incomparability is
exhibited by any pair with $C(A_{1})<C(A_{2})$ and
$\sigma(A_{1})>\sigma(A_{2})$.

(b) Critical compute takes values in $\mathbb{N}$. Spread is measured on a
held-out set of $n$ examples, so it is a standard deviation over accuracies that
are themselves multiples of $1/n$. For a fixed number of seeds it therefore takes
finitely many values in any bounded range. The pairs $(C,\sigma)$ then lie in a
discrete well-founded set. Dickson's lemma then gives at least one and at most finitely
many minimal elements.

(c) A minimum in a product order exists only when the coordinate minima are
attained together, which the order does not force.
\end{proof}

Part~(c) is the useful half, and it turns a question that sounds rhetorical into
one with an answer that can be looked up. Asking which of two training rules is
better presumes the two criteria agree. They need not. A rule may cross threshold earlier and land on a noisier plateau. It is then
cheaper to train and less predictable once trained. Nothing in the definition
rules that out.

A learning-rate sweep is the smallest experiment that decides whether the two
orders agree. Each learning rate is a distinct rule, so each has its own $C$ and its own
$\sigma$. Suppose the rule with the smallest critical compute also has the
smallest spread, at every rate tried. Then the two orders coincide here and
$A^{*}$ is unambiguous. If they cross, the Pareto
frontier of part~(b) is real rather than formal, and reporting a single best
optimizer is reporting a choice of criterion.

We report both quantities for that reason. A single number would hide which of
the two it came from.

The next definition sorts rules by how far they sit from the best one there
is.

\begin{definition}[Three efficiency tiers]
\label{def:tiers}
Let $\{\Pi_{n}\}$ be a family of tasks indexed by a size parameter $n$, and let
$A$ be a rule with $W(A,\Pi_{n})<\infty$ for all $n$. Classify $A$ by the growth
of its efficiency ratio $\rho(A,\Pi_{n})=W(A,\Pi_{n})/W^{*}(\Pi_{n})$:
\begin{itemize}\itemsep2pt
\item \textbf{Efficient \SuperP}: $\rho(A,\Pi_{n})=O(1)$. The rule wastes at
      most a constant factor over the best admissible rule, at every size.
\item \textbf{Semi-efficient \SuperP}: $\rho(A,\Pi_{n})=n^{O(1)}$ but not
      $O(1)$. The waste grows, but only polynomially.
\item \textbf{Low-efficiency \SuperP}: $\rho(A,\Pi_{n})$ is superpolynomial in
      $n$. The rule falls arbitrarily far behind the best one as the family
      grows.
\end{itemize}
\end{definition}

The tiers grade the \emph{rule}, not the task, and the distinction matters
because the two can point in opposite directions. Theorem~\ref{thm:sqbound}
gives $W^{*}_{\mathrm{stat}}(\Pi_{n})=\Omega(2^{n})$ for parity, so on
that family every admissible rule is exponentially expensive in absolute terms,
including the optimal one. So a rule can waste nothing and still be unusable. $\rho=1$ says the rule is
as good as the family allows. $W^{*}$ says what the family allows. Reporting one
without the other describes half the situation.

Approximation algorithms are graded the same way, by ratio to the optimum
rather than by absolute cost. The classification inherits the same caveat. A
ratio is only as meaningful as its denominator. $W^{*}$ is a minimum over all admissible rules, and it is not computable. A
measured ratio therefore uses the best rule tried in place of the best there
is. Measured $\rho$ is
therefore a lower bound, and a rule placed in the efficient tier by measurement
may belong to a lower one.

Nothing in this paper populates the tiers. Placing a rule in a tier requires a family of tasks and an asymptotic
statement. The sweeps here vary the budget on one task. That yields $\rho$ at
a single value of $n$, and no growth rate. The
learning-rate comparison reported below gives the first measured ratios, and one
point of a family determines no tier. The definition is offered as the shape the answer will take. Which tier
ordinary gradient training occupies, on a natural family of tasks, is the
sharpest form of Open Problem~\ref{op:opt}.

A program of beating the best known rule cannot run forever.

\begin{lemma}[No rule is better than the best, and improving on a rule cannot go on
forever]
\label{lem:rho}
Fix $\Pi$ and $\mathcal{A}$, and suppose at least one rule has finite critical
compute. Then
\begin{enumerate}\itemsep2pt
\item[(a)] $\rho(A,\Pi)$ is defined for every $A$ with $C(A,\Pi)<\infty$, and
      $\rho(A,\Pi)\ge1$ with equality for some rule;
\item[(b)] there is no infinite sequence $A_{1},A_{2},\dots$ in $\mathcal{A}$
      with $C(A_{1},\Pi)>C(A_{2},\Pi)>\cdots$. Every strictly improving chain of
      update rules terminates, and terminates at $C^{*}(\Pi)$.
\end{enumerate}
\end{lemma}

\begin{proof}
Both parts follow because critical compute takes values in $\mathbb{N}$.
Scales are pairs of positive integers, so $P\cdot T\ge1$ and
$C^{*}(\Pi)\ge1$ is non-zero; Theorem~\ref{thm:optexists}(a) makes $C^{*}$ a
minimum, attained by some $A^{*}$, which gives (a) with $\rho(A^{*},\Pi)=1$. A
strictly decreasing sequence in $\mathbb{N}$ is finite, which gives (b), and its
last term is a lower bound for the chain and an achievable value, hence
$C^{*}$.
\end{proof}

Part~(a) is immediate and we claim nothing for it. Part~(b) is the half with
content, and it is a statement classical theory has no way to make. Optimizer
research proceeds by producing rules that train the same model for less, and in
these terms each advance lowers $\rho$. The lemma says that process cannot run forever. There is no infinite sequence
of optimizers each strictly better than the last, because the quantity being
improved is a positive integer. Improvement
in critical compute must terminate, and it terminates at the optimum rather than
approaching it.

The claim is about the true $C$, not about what a sweep measures. Experiments bound $C^{*}$ from above by the best rule tried. So a measured
$\rho$ is a lower bound on the true one, and a measured chain of improvements
can appear to continue after the true one has stopped. The lemma is falsifiable all the same:
an infinite strictly improving family, exhibited rather than estimated, would
mean that whatever is being improved is not critical compute.

Definition~\ref{def:eff} is what the measure is for. Optimizer research reports
its results as faster convergence. In these terms it is reducing $\rho$, and the
distance from $\rho=1$ is the compute the field is still leaving on the table.
Neither $C^{*}$ nor $\rho$ is known for any model of practical interest, and
Theorem~\ref{thm:sqbound} shows only that $C^{*}$ is not always small.

\section{A reduction, and the hierarchy it forces}
\label{sec:reduction}

A measure lets tasks be ranked one at a time. What organizes a class is a way of
carrying hardness from one task to another, and classical complexity is built on
exactly that. The analogue here has to move critical work rather than
decidability.

\begin{definition}[Super-P reduction]
\label{def:red}
$\Pi_{1}\le_{\mathrm{SP}}\Pi_{2}$ if there are three maps
\begin{itemize}\itemsep2pt
\item[] $\alpha$, from instances of $\Pi_{1}$ to instances of $\Pi_{2}$,
        computable in time polynomial in the instance description;
\item[] $\beta$, from scales to scales, with
        $\beta(P,T)=\bigl(\operatorname{poly}(P),\operatorname{poly}(T)\bigr)$;
\item[] $\gamma$, from $\Pi_{2}$ read-outs to $\Pi_{1}$ read-outs, computable in
        time $\operatorname{poly}(P)$;
\end{itemize}
such that for every admissible rule $A$ and every scale
$S\in\mathcal{S}(A,\Pi_{2})$, the composite $\gamma\circ A\circ\alpha$ succeeds
on $\Pi_{1}$ at scale $\beta(S)$.

The maps must not depend on any trained state. $\alpha$ and $\gamma$ are fixed
before training and are polynomial in the instance, not in the scale.
\end{definition}

The restriction on $\alpha$ and $\gamma$ is what keeps the definition from
collapsing. A translation allowed to depend on the weights could do the learning itself.
So could one allowed to run for time polynomial in $T$. Then every task would
reduce to every other. A Karp reduction is restricted in the same way, and for the same reason.

With a reduction in hand, hardest means what it means in \class{NP}.

\begin{definition}[\SuperP-hard and \SuperP-complete]
\label{def:complete}
A task $\Pi^{*}$ is \emph{\SuperP-hard} if $\Pi\le_{\mathrm{SP}}\Pi^{*}$ for
every $(\Pi,A,S)\in\SuperP$. It is \emph{\SuperP-complete} if it is
\SuperP-hard and is itself the objective of a member. Replacing \SuperP{} by a
level $\SuperP\langle d\rangle$ throughout gives
$\SuperP\langle d\rangle$-hard and $\SuperP\langle d\rangle$-complete. This
is the definition \textsc{Sat} satisfies for \class{NP}, with
$\le_{\mathrm{SP}}$ in place of the Karp reduction.
\end{definition}

If one task reduces to another, the second costs at least as much.

\begin{theorem}[If one task reduces to another, the second is at least as hard]
\label{thm:transfer}
If $\Pi_{1}\le_{\mathrm{SP}}\Pi_{2}$ then
$W^{*}_{\mathrm{stat}}(\Pi_{1})\le
\operatorname{poly}\bigl(W^{*}_{\mathrm{stat}}(\Pi_{2})\bigr)$. Consequently,
if $W^{*}_{\mathrm{stat}}(\Pi_{1})=2^{\Omega(n)}$ then
$W^{*}_{\mathrm{stat}}(\Pi_{2})=2^{\Omega(n)}$ as well, with the constant in
the exponent divided by the degree of the polynomial.
\end{theorem}

\begin{proof}
Let $A^{*}\in\mathcal{A}_{\mathrm{stat}}$ attain
$W^{*}_{\mathrm{stat}}(\Pi_{2})$ at a scale $S$. The composite
$\gamma\circ A^{*}\circ\alpha$ succeeds on $\Pi_{1}$ at $\beta(S)$, and its
work is that of $A^{*}$ plus the cost of $\alpha$ and $\gamma$, both polynomial
and neither growing with $T$.

The composite is again in $\mathcal{A}_{\mathrm{stat}}$, and that is the only
property of the family the argument uses. Its access to the data at each step is
$A^{*}$'s minibatch estimate taken on $\alpha$-images. And $\alpha$ is fixed
before training and carries no trained state, so a statistic of $\alpha(x)$ is a
statistic of $x$. The number of statistics is the parameter count at $\beta(S)$,
which is $\operatorname{poly}(P)$. The range bound holds because $A^{*}$
respects it on every instance of $\Pi_{2}$ and $\alpha$ outputs instances of
$\Pi_{2}$; no property of the particular $\alpha$ is needed.

Since $\beta$ is coordinatewise polynomial, the critical work of the composite
is polynomial in $W(A^{*},\Pi_{2})$, and $W^{*}_{\mathrm{stat}}(\Pi_{1})$ is at
most that. If $W^{*}_{\mathrm{stat}}(\Pi_{1})\ge2^{cn}$ and
$W^{*}_{\mathrm{stat}}(\Pi_{1})\le
\bigl(W^{*}_{\mathrm{stat}}(\Pi_{2})\bigr)^{k}$, then
$W^{*}_{\mathrm{stat}}(\Pi_{2})\ge2^{cn/k}$.
\end{proof}

The direction is the useful one. A lower bound proved once, on a task chosen for
being tractable to analyze, propagates to every task the analyzable one reduces
to. This is what a single bound in Theorem~\ref{thm:sqbound} is for, and it lets
that bound close a gap the paper has so far left open.

\begin{corollary}[The class contains a member with an NP-hard core and exponential critical
work]
\label{cor:hardmember}
Let $\Pi^{\mathrm{XF}}_{n}$ be exact-fit training of the transformer of
Theorem~\ref{thm:npc} over labeled datasets of dimension $n$. Then
$\Pi^{\mathrm{XF}}_{n}$ has an NP-hard core, and for rules in
$\mathcal{A}_{\mathrm{stat}}$ its intrinsic critical work is
$W^{*}_{\mathrm{stat}}(\Pi^{\mathrm{XF}}_{n})=2^{\Omega(n)}$.
\end{corollary}

\begin{proof}
The core is NP-hard by Theorem~\ref{thm:npc}, which is stated over exactly this
family of datasets. For the bound, reduce parity to it. Given a parity instance on $\{0,1\}^{n}$, let $\alpha$ produce the labeled
dataset of that instance under the parameter-free patch embedding of
Supplementary Section~S2. It is computable in time linear in the instance and
uses no trained state. Let $\beta$ be the identity, and let $\gamma$ read the
sign of the $[\textsc{cls}]$ logit. A rule
succeeding on $\Pi^{\mathrm{XF}}_{n}$ at scale $S$ then classifies the parity
correctly at scale $S$, so $\Pi_{n}\le_{\mathrm{SP}}\Pi^{\mathrm{XF}}_{n}$ with
polynomial degree one. Theorem~\ref{thm:sqbound} gives
$W^{*}_{\mathrm{stat}}(\Pi_{n})=\Omega(2^{n})$, and
Theorem~\ref{thm:transfer} carries it across.
\end{proof}

Corollary~\ref{cor:hardmember} supplies what the discussion of
Theorem~\ref{thm:sqbound} said was missing. It gives a task that is NP-hard at
its core and provably exponential in critical work. The lower bound is then a
statement about a \SuperP{} member, not about a neighboring object. Two limits stay. The bound holds only against $\mathcal{A}_{\mathrm{stat}}$,
and parity remains easy for algorithms outside that family. So what is
established is that \emph{local gradient training of a transformer} on this
family is exponentially expensive. It is not that the family is hard for every
method.

The class has no top, and the reason is the reason the class exists. A
reducibility notion usually comes with a hardest problem, the way \textsc{Sat} is
hardest for \class{NP}. \SuperP{} has none. What follows proves that, and then
shows that the top comes back as soon as the scale is bounded by hand. The two
statements together say where the class should be worked with.

Start with what a trained model is. Fix the randomness and the whole computation
is deterministic and short, so it is a circuit.

\begin{lemma}[Whatever a \SuperP{} process learns, a circuit of the same size can compute]
\label{lem:sim}
Let $(\Pi,A,S)\in\SuperP$ have threshold $\varepsilon$, critical scale
$\Scrit=(\Pcrit,\Tcrit)$, and $C_{\mathrm{step}}=O(PB)$. Then some Boolean
circuit of size $O(\Pcrit\Tcrit\log(\Pcrit\Tcrit))$ computes a map $\hat p$ with
$\dist(\hat p,p_{\mathrm{target}})\le\varepsilon$.
\end{lemma}

\begin{proof}
Condition~(iii) gives $\mathbb{E}_{r}[\dist]\le\varepsilon$ at $\Scrit$, the
expectation over the internal randomness $r$. A nonnegative quantity cannot
exceed its mean everywhere, so some $r^{*}$ achieves $\dist\le\varepsilon$. Fix
it. What remains is the generator, then $\Tcrit/B$ applications of $A$, then the
read-out, all deterministic, in total time $O(\Pcrit\Tcrit)$. A deterministic
computation of length $t$ is simulated by a circuit of size $O(t\log t)$.
\end{proof}

The circuit is small in the scale and can be enormous in the input. That is why
\SuperP{} escapes \class{P/poly} rather than sitting inside it, and it gives the
quantity to stratify by. Write $\SuperP[f]$ for the members whose critical
compute at instance size $n$ is at most $f(n)$. Every member lies in some level,
so $\SuperP$ is the union of its levels.

Fix any bound you like. Some member of the class needs more than that, at
inputs of a fixed size.

\begin{theorem}[\SuperP{} is an unbounded class]
\label{thm:hier}
For every non-decreasing $g:\mathbb{N}\to\mathbb{N}$ there is a member
$\Pi'$ of \SuperP{}, under the hypotheses of Theorem~\ref{thm:member} for
exact-fit tasks, with $W^{*}_{\mathrm{stat}}(\Pi')(n)\ge2^{g(n)}$ for all $n$.
Equivalently, no level contains the class.
\end{theorem}

\begin{proof}
Let the instance of size $n$ be $1^{n}$ and the task be exact-fit training on
data of dimension $c^{-1}g(n)$, with $c$ the constant in
Corollary~\ref{cor:hardmember}. Membership holds at each dimension by
Theorem~\ref{thm:member}. The critical work is then
$2^{\Omega(c^{-1}g(n))}\ge2^{g(n)}$ by Corollary~\ref{cor:hardmember}.
\end{proof}

The shape of that is familiar from somewhere much simpler. Write out
$e^{x}=1+x+x^{2}/2+x^{3}/6+\cdots$ and stop wherever you like. What you have is
a polynomial. Stop later and you have a longer one. Every place you can stop
gives a polynomial, and none of them is the last. The sum is not a polynomial
at all.

The class is put together the same way. Each level $\SuperP[f]$ is a place to
stop. Every member sits in one of them, because every member has some critical
work. What Theorem~\ref{thm:hier} says is that the levels keep going, so the
union of all of them is not itself a level. Composing cheap steps is the same
move as adding another term: each one is bounded, and nothing bounds all of
them at once.

So there is no single hardest task in the class.

\begin{corollary}[No task is hardest in \SuperP{}]
\label{cor:nocomplete}
No task is \SuperP-complete under $\le_{\mathrm{SP}}$.
\end{corollary}

\begin{proof}
Suppose $\Pi^{*}$ were. First, $W^{*}_{\mathrm{stat}}(\Pi^{*})$ is finite at
each size. A non-empty success region would only give this for $W^{*}$, so we
argue it for the smaller family directly. An instance of $\Pi^{*}$ at size $n$ is a finite labeled dataset, and we write
$d(n)$ for the dimension of the vectors in it, so the instance lies in
$[-1,1]^{d(n)}$. It is finite because the instance is. Memorization succeeds on
it at scale $2^{O(d(n))}$ with distance zero, below any positive threshold. A
memorizing rule lies in $\mathcal{A}_{\mathrm{stat}}$: reading a coordinate is a
statistic of range at most $1$ because the data lies in $[-1,1]^{d}$, there are
at most $P$ of them, and the rule is applied uniformly at every step. Hence
$W^{*}_{\mathrm{stat}}(\Pi^{*})(n)\le2^{O(d(n))}<\infty$. Let $\hat g(m)$ be
the largest value it takes up to $m$, which is non-decreasing by construction. Apply Theorem~\ref{thm:hier} with
$g(n)=n\lceil\log_{2}\hat g(n^{n})\rceil+n$ to get $\Pi'$. A reduction of
$\Pi'$ to $\Pi^{*}$ comes with fixed maps, so one constant $c$ bounds both the
instance blow-up and the degree, and Theorem~\ref{thm:transfer} then forces
$W^{*}_{\mathrm{stat}}(\Pi')(n)\le(\hat g(n^{c}))^{c}$. Both bounds are now
over the same family, which is what makes them comparable. For $n\ge c$ that
quantity is at most
$(\hat g(n^{n}))^{n}=2^{n\log_{2}\hat g(n^{n})}\le2^{g(n)-n}$, which is smaller
than $2^{g(n)}\le W^{*}_{\mathrm{stat}}(\Pi')(n)$. So no such reduction
exists.
\end{proof}

Ask for the hardest exam. If an exam may have any number of questions, there is no hardest one. Whatever
exam is nominated, an exam with more questions is harder, and no single exam
stands for all of them. Fix the number of questions at ten, and a hardest
ten-question exam exists at once.

\class{NP} is the fixed-length case. A witness cannot be longer than a
polynomial in the instance, so what a problem can demand at size $n$ has a
ceiling, and \textsc{Sat} reaches it. That ceiling is why one problem can stand
for the whole class. \SuperP{} is the other case, and for the reason the class
was built. Program size is declared separately from the input, so at any fixed
input size a member may demand as much work as one likes. There is no ceiling,
so nothing reaches it. Fixing the input dimension is fixing the number of
questions, and the hardest task returns immediately.

\begin{figure}[htbp]
\centering
\includegraphics[width=\textwidth]{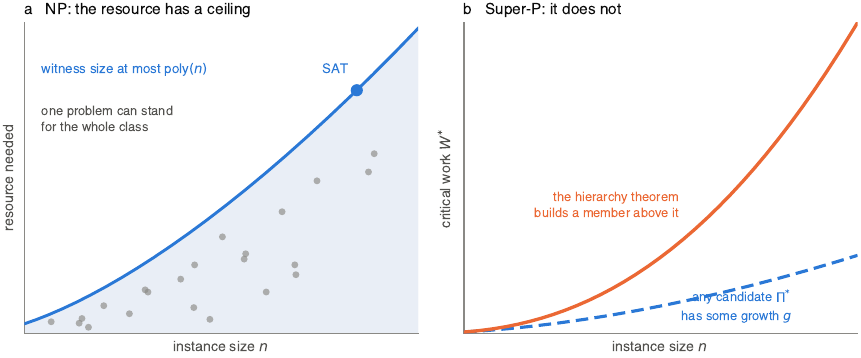}
\caption{\textbf{Why one problem can stand for \class{NP} and none can stand for
\SuperP.} (\textbf{a})~In \class{NP} the witness is bounded by the instance, so
the resource a problem can demand at size $n$ has a ceiling. \textsc{Sat} reaches
it, and everything else reduces to \textsc{Sat}. (\textbf{b})~Here the second
resource is not bounded by the first. Whatever candidate $\Pi^{*}$ is offered, it
has some growth $g$, and Theorem~\ref{thm:hier} constructs a member whose
critical work outgrows every polynomial composition of $g$. That member cannot
reduce to $\Pi^{*}$, so $\Pi^{*}$ is not complete. The argument needs no
candidate to be examined, only that it have finite critical work at each size.}
\label{fig:notop}
\end{figure}

Figure~\ref{fig:notop} puts the two situations side by side.

The restriction to $\mathcal{A}_{\mathrm{stat}}$ is load-bearing and cannot be
removed by rewriting. Theorem~\ref{thm:hier} lower-bounds
$W^{*}_{\mathrm{stat}}$, and it must: Theorem~\ref{thm:sqbound} is the only
unconditional lower bound in this paper, and it is a statistical-query bound. A
rule outside the family, with exact rather than sampled access to the gradient,
is not covered. Parity is the standard warning here, since it is hard for
statistical queries and easy for a solver that sees exact gradients. The restriction sits inside the proof and not in the
conclusion. Completeness quantifies over reductions and names no hardness
measure, so refuting it needs only one measure on which the contradiction
closes, and $W^{*}_{\mathrm{stat}}$ is that measure.

Read the restricted result as a consequence of the definition rather than a
defect in it. In
\class{NP} a witness is bounded by its instance, so one problem can absorb the
class. Here the scale is declared independently of the instance, which is the
whole content of Definition~\ref{def:sitm}, so nothing at fixed instance size
bounds the work. An independent resource forces a hierarchy, and a hierarchy has
no top. The classical analogue is not \class{NP} and \textsc{Sat} but the
decidable sets and the time hierarchy: no hardest decidable set, a hardest
problem at every level. A version of \SuperP{} with a complete problem would be one in which the scale
was a function of the input. That is the setting the class was built to leave.

Bound the resource by hand and the top returns. Write $\SuperP\langle d\rangle$
for the members whose data lies in $[-1,1]^{d}$. Every such member has critical
compute at most $2^{O(d)}$, since memorization supplies that much.

Fix the input dimension, and one task becomes hardest among everything that
fits inside it. That task is training a transformer.

\begin{theorem}[Training a transformer is \SuperP$\langle d\rangle$-complete
at every dimension $d$]
\label{thm:complete}
Fix a dimension $d$, and let $\Pi^{\mathrm{XF}}_{d}$ be exact-fit training of
the transformer of Theorem~\ref{thm:npc} on labeled datasets in $[-1,1]^{d}$.
Then $\Pi^{\mathrm{XF}}_{d}$ is $\SuperP\langle d\rangle$-complete under
$\le_{\mathrm{SP}}$ in the sense of Definition~\ref{def:complete}. That is:
\begin{enumerate}\itemsep2pt
\item[(a)] \emph{membership}. $\Pi^{\mathrm{XF}}_{d}$ is the objective of a
      member of $\SuperP\langle d\rangle$;
\item[(b)] \emph{hardness}. $\Pi\le_{\mathrm{SP}}\Pi^{\mathrm{XF}}_{d}$ for
      every $(\Pi,A,S)\in\SuperP\langle d\rangle$.
\end{enumerate}
In words: at input dimension $d$, training a transformer to fit its data is the
hardest task in the class. Whatever any \SuperP{} process achieves on
$d$-dimensional data, transformer training on $d$-dimensional data is at least as
hard.
\end{theorem}

\begin{proof}
Membership is Theorem~\ref{thm:member}. For hardness take $\alpha$ to be the
patch embedding of Supplementary Section~S2, $\beta$ the identity, and $\gamma$
the sign of the $[\textsc{cls}]$ logit, none of which mentions a rule. A scale in
$\mathcal{S}(A,\Pi^{\mathrm{XF}}_{d})$ is one from which $A$ fits every
dimension-$d$ dataset onward, and $\alpha$ of any member is such a dataset. The
problem asks for exact fit, so the distance achieved is zero, which is below any
positive threshold the member may carry.
\end{proof}

\begin{figure}[htbp]
\centering
\includegraphics[width=\textwidth]{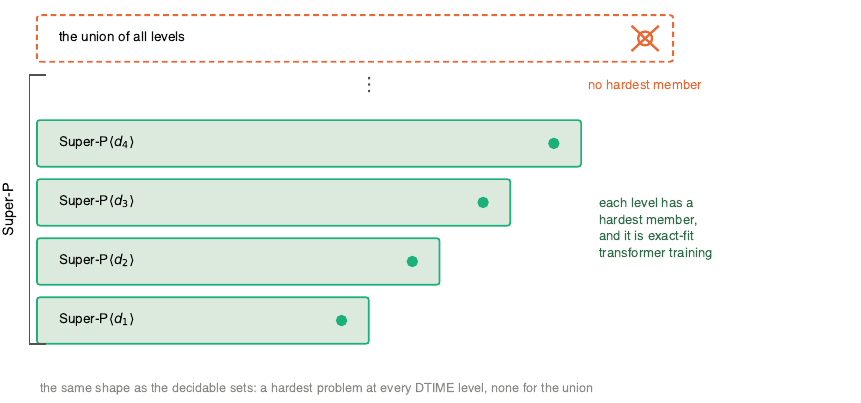}
\caption{\textbf{Bound the resource by hand and a hardest member returns.}
Restricting the input dimension gives $\SuperP\langle d\rangle$, and each such
level has a top: exact-fit training of a transformer at that dimension
(Theorem~\ref{thm:complete}). What has no top is the union, and that is
Corollary~\ref{cor:nocomplete}. The shape is the one the decidable sets already
have. Every \class{DTIME} level has a hardest problem. The union of all of them does
not, and for the same reason: the resource is not bounded by the input.}
\label{fig:levels}
\end{figure}

Figure~\ref{fig:levels} shows the two statements together. Each level
$\SuperP\langle d\rangle$ has a top, and the union of the levels does not.

The second theorem is cheap and the first is not, and the contrast is the
content. That proof is short because the class is defined over a common
presentation: every member is a learning process over labeled data, so a
universal member costs almost nothing to build. Nothing here corresponds to the work in Cook's
theorem, where the common presentation had to be constructed. The pair should
therefore be read in one direction. Theorem~\ref{thm:hier} and
Corollary~\ref{cor:nocomplete} carry the difficulty; Theorem~\ref{thm:complete}
costs little to prove and says the most. It names the hardest task in the class
at every dimension, and the name is training a transformer. Its one
real dependence is that a success region attached to a problem quantifies over
that problem's instances, which is how Definition~\ref{def:cost} reads it.

What it buys is a sentence the paper has been circling. Fitting a transformer to
data is not one \SuperP{} member among many. At a fixed input dimension it is the
hardest one, and every training process at that dimension is an instance of it.

One difficulty remains open. The reduction composes only as well as its polynomials. Long chains degrade
the exponent, and we have no way yet to stop them.

\section{Class separation and boundaries}
\label{sec:separation}

Comparing a class of processes with a class of languages needs a bridge. Write
$\ell(w;x)$ for the objective of $\Pi$ evaluated at weights $w$ on instance $x$,
the same per-example loss the update rule descends, and fix a threshold
$\lambda$ on it. The induced language of a scaled task collects the instances
that some weight setting brings under that threshold,
\begin{equation}
L_{\Pi,\lambda}\;=\;\bigl\{\,x \;\mid\; \exists\,w:\;\ell(w;x)\le\lambda \,\bigr\},
\label{eq:induced}
\end{equation}
and we write $\mathrm{Lang}(\SuperP)=\{L_{\Pi,\lambda}:(\Pi,A,S)\in\SuperP\}$.
Only $L$ carrying a subscript is a language; $\ell$ is always the loss.

Neither class sits inside the other.

\begin{theorem}[\SuperP{} is not inside \class{P}, and neither \class{P} nor \class{NP} is
inside \SuperP{}]
\label{thm:p}
Assume \class{P}$\neq$\class{NP}. Then
\begin{equation}
\mathrm{Lang}(\SuperP)\not\subseteq\class{P},
\qquad
\class{P}\not\subseteq\mathrm{Lang}(\SuperP),
\qquad
\class{NP}\not\subseteq\mathrm{Lang}(\SuperP).
\end{equation}
\end{theorem}

\begin{proof}
\emph{First.} Let $(\Pi,A,S)\in\SuperP$. By condition~(i), $\Pi$ is NP-hard,
so $L_{\Pi,\lambda}$ is NP-hard under Karp reductions. If
$\mathrm{Lang}(\SuperP)\subseteq\class{P}$ then $L_{\Pi,\lambda}\in\class{P}$
and \class{P}$=$\class{NP}.

\emph{Second.} Condition~(i) puts every member of $\mathrm{Lang}(\SuperP)$
among the NP-hard languages. Take \textsc{Circuit-Value} and suppose some
$(\Pi,A,S)\in\SuperP$ had $L_{\Pi,\lambda}=\textsc{Circuit-Value}$. Then
\textsc{Circuit-Value} is NP-hard; but it lies in \class{P}, giving
\class{P}$=$\class{NP}. So $\textsc{Circuit-Value}\in\class{P}$ is induced by
no \SuperP{} process.

\emph{Third.} $\class{P}\subseteq\class{NP}$, so
$\textsc{Circuit-Value}\in\class{NP}$ as well, and the same witness serves.
\end{proof}

The third statement costs nothing beyond the second, and it needs separating
because it is the containment people expect to be hard. It is not: condition~(i)
confines $\mathrm{Lang}(\SuperP)$ to NP-hard languages, and \class{NP} contains
languages that are not NP-hard unless the hierarchy collapses, so \class{NP}
cannot sit inside. The direction that remains open is the other one, whether
$\mathrm{Lang}(\SuperP)$ escapes \class{NP}, and that is
Conjecture~\ref{conj:spnotnp}.

The second half runs through condition~(i) rather than condition~(iii), and that
is deliberate. Observing that one fixed-size evaluator decides
\textsc{Circuit-Value} at every scale would rule out that particular procedure,
not every procedure, and \SuperP{} is a class of procedures. The two halves say the same thing from opposite sides. Membership in \class{P}
asserts that some efficient procedure exists, and says nothing about how
behavior varies with program size. Membership in \SuperP{} asserts that a
named procedure varies with program size discontinuously. Neither implies the other, so
$\class{P}\parallel\SuperP$.

\subsection{What remains open about \class{NP}}
Theorem~\ref{thm:p} settles $\class{NP}\not\subseteq\mathrm{Lang}(\SuperP)$.
The reverse containment is a different matter, and so is the process-level
question, which the following separates from the language-level one.

\begin{proposition}[Being in \class{NP} does not make a process a \SuperP{} process]
\label{prop:npnotsp}
Membership of a language in \class{NP} does not make any process a \SuperP{}
process. \textsc{Sat} has a decision procedure satisfying conditions~(i)
and~(ii) and violating condition~(iii).
\end{proposition}

\begin{proof}
\textsc{Sat} is NP-hard, so condition~(i) holds. The fixed-size exhaustive
decision procedure has per-step cost trivially polynomial in $(P,B)$, giving
condition~(ii), and is correct at every scale, so no $\Scrit$ has failing scales
below it and condition~(iii) fails.
\end{proof}

We claim the language-level statement and not the process-level one, which is
stronger and which we cannot establish. Ruling \textsc{Sat} out of \SuperP{}
would mean showing that \emph{no} process for it satisfies condition~(iii). We expect the opposite. A scale-indexed
local-search solver, given more variables and restarts as scale grows, may
well fail below a budget and succeed above one. That would make it a \SuperP{}
process for an \class{NP}-complete language. That would be an
interesting member rather than a contradiction. What the proposition establishes
is the asymmetry that matters here, that a language cannot inherit \SuperP{}
membership from its complexity class.

We think checking whether a trained process is good enough is harder than
anything in \class{NP}. We cannot prove it.

\begin{conjecture}[\SuperP{} is not contained in \class{NP}]
\label{conj:spnotnp}
Let $p_{\mathrm{target}}$ be presented in a representation for which the exact
divergence $\dist(\hat p_{S},p_{\mathrm{target}})$ is $\#\class{P}$-hard to
evaluate. Then the adequacy language
\begin{equation}
L_{\mathrm{EA}}
=\Bigl\{(x,\lambda)\;\Bigm|\;
   \exists\,S\ge\Scrit:\;
   \dist\bigl(\hat p_{S}(x),\,p_{\mathrm{target}}\bigr)\le\lambda \Bigr\}
\label{eq:EA}
\end{equation}
lies in \SuperP{} but not in \class{NP}, unless the polynomial hierarchy
collapses to its second level.
\end{conjecture}

Certifying that a trained model meets a target quality means evaluating its
expected divergence from the target, and that expectation runs over
exponentially many output sequences. Granting the $\#\class{P}$-hardness
premise, the collapse follows: $L_{\mathrm{EA}}\in\class{NP}$ would give
$\#\class{P}\subseteq\mathrm{FP}^{\class{NP}}$, hence
$\class{P}^{\#\class{P}}\subseteq\class{P}^{\class{NP}}$, and Toda's
theorem\cite{toda1991pp} then puts
$\class{PH}\subseteq\class{P}^{\class{NP}}\subseteq\Sigma_{2}^{p}$.

Two things are missing, and we name them rather than gloss them. The conjecture
quantifies over a representation of $p_{\mathrm{target}}$ that we do not fix,
and for some representations the divergence is easy. And we give no reduction:
the $\#\class{P}$-hardness of exact divergence evaluation is plausible by
analogy with permanent computation\cite{valiant1979complexity}, but an analogy
is not a proof. Until both gaps close this is a conjecture.

\subsection{The nearest relatives, and what separates \SuperP{} from each}

A second resource alongside the input is not new, and a reader who works in
complexity will have three candidates in mind before reaching this paragraph.
Each differs in a way that matters, and the differences are about who chooses
the resource rather than about how large it is.

\paragraph*{Parameterized complexity.} This is the closest relative and the one
whose absence would be most conspicuous. A parameterized problem carries a
second number $k$ alongside the instance. It is fixed-parameter tractable when
it is solvable in $f(k)\cdot n^{O(1)}$, which keeps the growth in $k$ away from
the growth in $n$\cite{downey2013fundamentals}. The shape is the same
as ours: two resources, only one of them the input length.

The difference is who supplies the second one. In a parameterized problem $k$
arrives with the instance. It is the treewidth of the given graph, the size of
the vertex cover asked for, the number of clauses to delete. The algorithm reads
it and must be efficient at whatever value it finds. In \SuperP{} the second
resource is declared by the algorithm. Nothing in the instance says how many
parameters to train, and the question the class is built around is exactly how
many are enough. So the two ask opposite questions of the same
plane. Parameterized complexity asks what can be done at a $k$ one is handed;
\SuperP{} asks which $P$ one should hand oneself.

That difference has a structural consequence, which is
Theorem~\ref{thm:hier}. Because $k$ is bounded by the instance, a parameterized
problem at instance size $n$ can demand only what an instance of that size can
carry. Because $P$ is not, a \SuperP{} member at fixed instance size can demand
without bound, and the class has no hardest problem. A parameterized class does
not behave that way, and \class{W}[1]-complete problems exist.

\paragraph*{Advice, and non-uniform circuits.} Here the second resource also
grows, but as a function of $n$: a \class{P/poly} machine gets $\operatorname{poly}(n)$
bits of advice at length $n$, and the advice is chosen by an oracle rather than
computed\cite{karp1982turing}. This is the obvious worry about \SuperP{}, that
it restates polynomial-size circuit families under another name. Two things set that apart. The generator of Definition~\ref{def:sitm} is
uniform, so nothing is handed to the machine that a
program of its own could not write; that is Proposition~\ref{prop:ppoly}. And the size is free of $n$ instead of tied to
it, which is why the containment fails in both directions and not one.

\paragraph*{Average-case and distributional complexity.} \SuperP{} makes a
statement about expected distance over a distribution of instances and over the
algorithm's own randomness, which is the setting distributional complexity was
built for\cite{levin1986average}. What that literature holds fixed is the
machine, and what it varies is the distribution; the hard instances are rare
rather than absent. Here the distribution is fixed and the machine grows. A
result on either side says nothing about the other, and the concessions of
Corollary~\ref{cor:solve} are what keep the two apart. We do not claim that hard
instances are rare, only that a large enough process gets close enough on the
ones drawn.

\paragraph*{The statistical mechanics of learning.} This is the oldest of the
five and the one whose tools we borrow. Gardner computed the storage capacity of
a perceptron in 1988\cite{gardner1988space}. Seung, Sompolinsky and Tishby
wrote learning curves with discontinuous jumps at a critical number of
examples\cite{seung1992statistical}, and a textbook followed\cite{engel2001statistical}.
Zdeborov\'{a} and Krzakala map inference problems into easy, hard and impossible
phases\cite{zdeborova2016statistical}. Order parameters, susceptibilities and
critical capacities are all theirs, and $\chi$ is theirs.

Two things separate that work from this. What varies there is the number of
examples, at an architecture held fixed; what varies here is the size of the
program, at a task held fixed. And the statements there are about a
thermodynamic limit, usually for a model chosen because it can be solved in
closed form. Definition~\ref{def:superp} asks for something weaker and finite: a
scale with failure below it and success above it, on a model nobody can solve in
closed form. We take the statistic and not the limit, and
Definition~\ref{def:chi} says so.

\paragraph*{Computational-statistical gaps.} Here too a problem becomes
tractable once a resource crosses a value, and the resource is usually the
number of samples or the strength of a signal. Sparse principal component
detection is the standard case\cite{berthet2013complexity}, low-degree
predictions are the standard tool\cite{kunisky2019notes}, and the closest work
to ours asks how many steps stochastic gradient descent needs before a sparse
function becomes learnable\cite{abbe2022merged}. The gap between what is
statistically possible and what is computationally reachable is exactly the kind
of threshold condition~(iii) describes.

The difference is again which resource moves. Those thresholds sit on the data
axis and are crossed by collecting more of it. Ours sits on the program axis and
is crossed by declaring a larger machine, which no instance asks for. The two
would coincide only in a setting where the size of the model was a function of
the sample, and the class was built to leave that setting.

\paragraph*{What none of the five has.} A critical scale. In all five the resource is a knob whose effect is
monotone and gradual, and the theory is about the exponent relating cost to
it. Condition~(iii) asks for something none of
them asks for, which is a value below which the process fails outright. That is
the condition our measurements test, and it is the one that makes the class an
empirical object rather than only a formal one.

\begin{proposition}[The machine is uniform, and \SuperP{} is incomparable with \class{P/poly}]
\label{prop:ppoly}
The scale-indexed Turing machine of Definition~\ref{def:sitm} is uniform, and
\SuperP{} is neither contained in nor contains \class{P/poly}.
\end{proposition}

Three things separate them. There is no advice. In \class{P/poly} an unconstrained oracle may pick a
different circuit for each input length, and only existence is claimed. Here
$G$ is one polynomial-time algorithm and $A$ one fixed rule. The machine at
size $P$ is grown from data, not selected by a designer. The index differs: \class{P/poly} is indexed by input length,
the SITM by scale, which does not depend on the input at all. And
\class{P/poly} is existential where \SuperP{} is dynamical, which is the main
point. \class{P/poly} says a good circuit exists; condition~(iii) says a
specific fixed procedure reaches the target from random initialization once
scale crosses $\Scrit$ and fails below it. No existential class can express
failure below a threshold, because a small circuit that fails does not stop a
good one from existing.

What is settled is the relation to \class{P} in both directions,
$\class{NP}\not\subseteq\mathrm{Lang}(\SuperP)$, and the distinction from
non-uniform computation. What remains open is whether
$\mathrm{Lang}(\SuperP)$ escapes \class{NP}, which is
Conjecture~\ref{conj:spnotnp} (Fig.~\ref{fig:landscape}).

\section{Super-P is a practical route to NP-hard problems}
\label{sec:practical}

Membership in \SuperP{} is a recipe rather than a diagnosis. Because the class
sorts algorithms, membership certifies that a particular cheap rule, run past a
particular scale, answers a provably hard question reliably.

\begin{corollary}[Above the critical scale, an NP-hard objective is solved well enough]
\label{cor:solve}
Let $(\Pi,A,S)\in\SuperP$ with threshold $\varepsilon$ and critical scale
$\Scrit$. Then for every $S=(P,T)\ge\Scrit$ the NP-hard objective $\Pi$ admits a
solution $w$ with
$\mathbb{E}[\dist(\hat p_{S},p_{\mathrm{target}})]\le\varepsilon$. It is
produced by the fixed rule $A$ in total time $O(P\,T)$, with every elementary
step polynomial. NP-hardness of $\Pi$ therefore does not rule out solving it
reliably and well enough.
\end{corollary}

\begin{figure}[htbp]
\centering
\includegraphics[width=\textwidth]{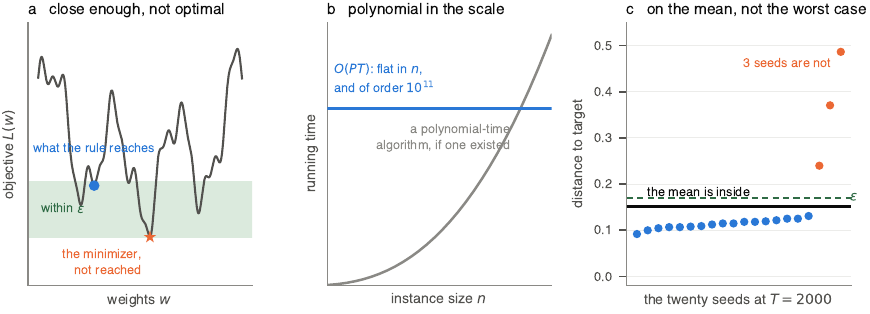}
\caption{\textbf{What Corollary~\ref{cor:solve} delivers, and the three things
it withholds.} Each panel is one concession that keeps the statement short of
\class{P}$=$\class{NP}.
(\textbf{a})~Closeness, not optimality. The rule lands inside a band of width
$\varepsilon$ and never certifies the minimizer.
(\textbf{b})~The time $O(PT)$ is flat in $n$, which sounds stronger than it is:
the scale is not a function of $n$, and the constant is of order $10^{11}$.
(\textbf{c})~The guarantee is on the mean over seeds. Twenty runs at $T=2000$,
sorted by distance: the mean sits inside $\varepsilon$ while three seeds do
not.}
\label{fig:solvable}
\end{figure}

Figure~\ref{fig:solvable} sets out the three concessions that keep this short of
\class{P}$=$\class{NP}. Closeness, not optimality. Polynomial in the scale, not in the input. And an
average over seeds, not a worst case.

The corollary follows at once from Definition~\ref{def:superp}. Its interest lies
in what it does not say. It does not claim \class{P}$=$\class{NP}, for three
reasons, and each marks a real boundary.

The guarantee is closeness to a target, not exact optimality. A \SuperP{} process
never certifies that it found the minimizer. It certifies only that it came close
enough.

The runtime $O(PT)$ is polynomial in the \emph{scale}, and $\Scrit$ obeys no
polynomial bound in the instance description. For language modeling it is a
constant of order $10^{11}$ or larger. Discarding constants is exactly why the
regime was invisible.

The guarantee is distributional over the randomness of the algorithm, not
worst-case over inputs.

What survives those three concessions still governs modern computing. An NP-hard objective, attacked by a rule with no combinatorial
cleverness at all, yields reliably once scale crosses a threshold. This is the
sense in which \SuperP{} solves NP-hard problems. It is also the sense in which
practitioners have been solving them for a decade without a theory that could say
so.

\subsection{Why anyone can afford to run one}
The word doing the work in that sentence is \emph{reliably}, and it needs
separating from the rest. Above the critical scale the outcome stops depending
on where the run started. Below it, two seeds of the same configuration can
land in different places. That difference is what decides whether training is
an engineering step or a gamble.

A process whose outcome still depended on the seed would have to be run many
times and the best run kept. The cost would be the cost of an ensemble, and
nobody would commit tens of millions of dollars to a single draw from it. Above
$\Scrit$ nobody has to. One run is the deliverable, and the seed is a detail of
the log. That is the practical content of the collapse reported in
Section~\ref{sec:variance}, and it is the reason a training run can be budgeted
in advance rather than repeated until it works.

It also turns a large spread from a nuisance into a reading. Runs that disagree
are not telling you the experiment is unreliable. They are telling you the
budget is near the boundary. A team that sees its seeds separating is being
shown where it stands on the $T$ axis, and the answer is: not far enough.

None of this is asked for by Definition~\ref{def:superp}, which mentions no
second moment. It is measured, and that is why it can be reported as a finding
and not as a restatement.

Whether the rule reaches beyond neural networks is a question the class
poses rather than answers, and we return to it below.

\section{The defining condition, measured on four members}
\label{sec:variance}

Membership is cheap, and it is meant to be. Conditions~(i) and~(ii) are settled by Theorem~\ref{thm:npc} and by inspecting
the update rule. Condition~(iii) asks only for a threshold in the mean. Any
process that improves with scale satisfies that, for some choice of
$\varepsilon$. That is the same bargain
\class{NP} makes. Exhibiting a witness is easy; the content lies in the hardness
results and in the reductions, not in the membership test. A class whose
membership were hard to establish would not cover a field.

So the sweeps below are not a test of membership. They measure \emph{where inside the class} a process sits. What is its
critical scale, how sharply does it cross, and how is the outcome distributed
across seeds near the crossing? One of those measurements is also evidence, and this is the place to mark
which. The definition says nothing about the second moment. Whatever the spread
across seeds turns out to do is therefore independent of what was assumed, while
the location of the threshold is not.

We swept the scale axis directly. Three transformers of different size and design
were fine-tuned on SST-2\cite{socher2013recursive,wang2019glue}. DistilBERT-base
has $P=66$\,M parameters in 6 layers, distilled from
BERT\cite{sanh2019distilbert}. DeBERTa-v3-base has $P=184$\,M parameters in 12
layers, with disentangled content and relative-position
attention\cite{he2021deberta}. Phi-4-mini-flash-reasoning has $P=3.8$\,B
parameters in a hybrid state-space and sliding-window-attention decoder with
gated memory units\cite{abdin2024phi}.
Only the cumulative number of instance-level updates $T$ was varied, on a
logarithmic grid. DistilBERT has eighteen budgets from $96$ to $10^{5}$,
DeBERTa-v3 thirteen from $1.2\times10^{3}$ to $10^{4}$, and Phi-4 thirteen
from $5\times10^{2}$ to $8\times10^{5}$. Twenty seeds at every budget for
the encoders and five for Phi-4, with one exception recorded in the
Methods. Architecture, optimizer, learning rate, batch size and data
distribution were fixed. $T$ is therefore the sole degree of freedom, and any
transition must be attributed to scale.

The decisive measurement is the second moment, not the first. A sharply rising
mean is weak evidence on its own, for two reasons that apply to every such curve
in this literature. Accuracy on a binary task has a hard floor at chance, so a
model that knows nothing sits exactly at $0.5$ and any departure looks abrupt.
And fine-tuning starts from a checkpoint that already carries the competence, so
a fast rise is expected rather than surprising.

Neither mechanism produces a \emph{peak} in the spread across seeds at one
particular scale. A floor compresses spread wherever the mean is extreme, at
both ends alike, and cannot create an interior maximum. A competent
initialization shifts the whole curve without generating one either. Neither explanation reaches the spread across seeds. That is why we treat the
spread as the primary result.

Three features had to appear together. A flat stretch at low budget where the
mean never reaches the target. A budget where accuracy climbs fastest, meaning
$\partial\,\mathrm{acc}/\partial\log_{10}T$ is largest. Above all, a spread across
seeds that rises to a maximum somewhere in the climb and then collapses.

\begin{figure}[htbp]
\centering
\includegraphics[width=\textwidth]{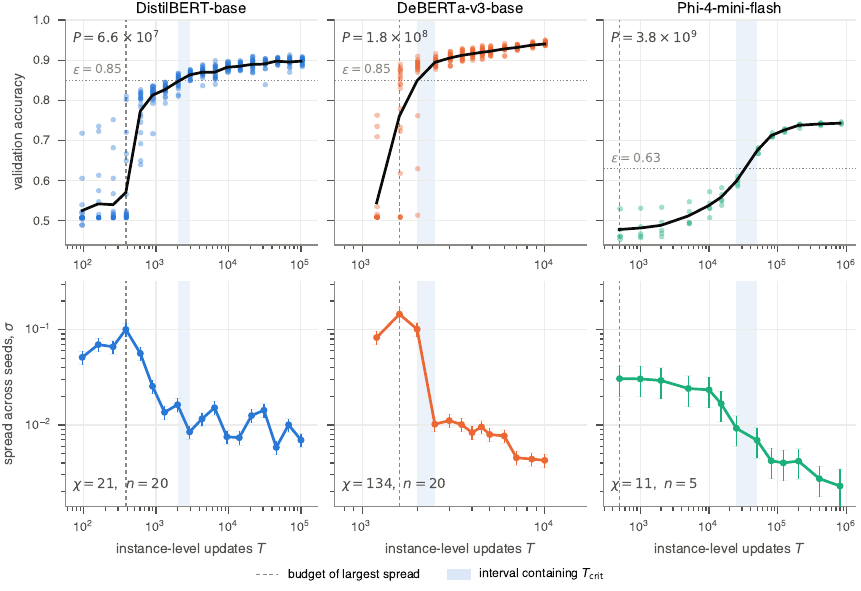}
\caption{\textbf{The scale sweeps.} SST-2 development accuracy against
instance-level updates $T$, one column per model.
\emph{What is drawn.} Every run, not a mean with an error bar, because the
encoders' runs sit in two groups while the crossing is under way. Black line,
the mean. Dotted line, the threshold $\varepsilon$. Shaded band, the grid
interval containing the crossing. Dashed vertical line, the budget of largest
spread.
\emph{Top row.} The encoders hold at the majority rate and then cross. Phi-4
rises over three decades to $0.743$.
\emph{Bottom row.} The spread across seeds. It collapses in all three by one to
one and a half orders of magnitude, reaching an interior maximum first in the
encoders and not in Phi-4. Twenty seeds per budget for the encoders, five for
Phi-4 except at its largest, which has three.}
\label{fig:sweeps}
\end{figure}

The first two appeared in all six models, and the third in four of them
(Table~\ref{tab:crit}; the three swept in detail are drawn in
Fig.~\ref{fig:sweeps}). Where the maximum sits is what separates them. Four have
one strictly inside the sampled range: $T=384$ for DistilBERT, $T=1600$ for
DeBERTa-v3, $T=500$ for Qwen2.5-0.5B and $T=300$ for Qwen2.5-3B, each resolved
by neighboring budgets. In the remaining two, Qwen2.5-1.5B and Phi-4, the
spread declines from the smallest budget sampled, so if a maximum exists it lies
below the grid. The collapse itself is in all six; it is the interior maximum
that four of them show and two do not. That is a statement about our grids, not
about those models: in both cases the crossing itself is bracketed, and only the
maximum is not.

Read as a success probability, the transition is the same in all of them. For
each budget, count the fraction of seeds that reach the threshold. That fraction
goes from zero to one over a factor of $2.1$ in budget for DeBERTa-v3, $2.4$ for
Qwen2.5-0.5B, $3.3$ for DistilBERT and $4.0$ for both Qwen2.5-1.5B and
Qwen2.5-3B. This reading matters most, because a change of metric cannot touch it. Whether
a given run reached the bar survives any monotone rescaling that carries the bar
along with it. So the curve of success fractions is invariant where a mean is
not.

\begin{figure}[htbp]
\centering
\includegraphics[width=\textwidth]{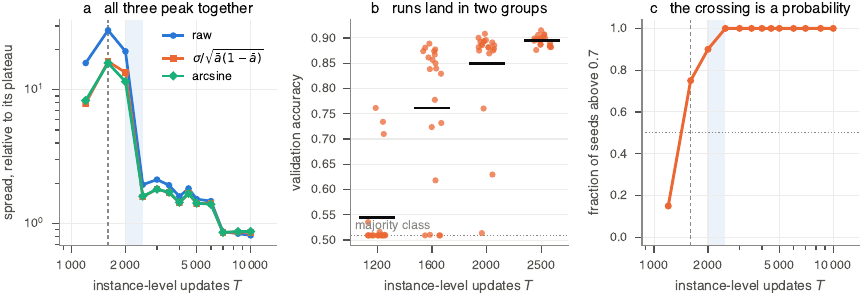}
\caption{\textbf{The DeBERTa crossing, in detail.} 260 runs, twenty seeds at
each of thirteen budgets.
(\textbf{a})~The spread measured three ways, each divided by its own plateau.
Raw standard deviation; divided by $\sqrt{\bar a(1-\bar a)}$; and after the
arcsine transform. The last two remove a peak that a bounded metric would
produce on its own. All three peak at $T=1600$.
(\textbf{b})~Every run at the four budgets spanning the crossing. Two groups,
one at the majority rate of $0.509$ and one near $0.88$; only $11\,\%$ land
between $0.56$ and $0.80$. Bars are means.
(\textbf{c})~The same fact as a probability: the fraction reaching $0.70$ rises
from $0.15$ to $1$ over a factor of two in $T$.}
\label{fig:controls}
\end{figure}

How the mean gets there is not the same in all of them, and the ladder made that
visible. Through the crossing, encoder runs sit in two groups. One is at the
majority-class rate, the other already converged, with few in between. Over the
four budgets spanning the DeBERTa crossing, $11\,\%$ of runs fall in the middle
(Fig.~\ref{fig:controls}b). Phi-4 is at the opposite extreme. At every budget
its five seeds lie within a few thousandths of one another and improve together.
Had it been splitting the way the encoders do, its spread at the midpoint of its
rise would have been near $0.13$. The largest value anywhere on its grid
is $0.031$. The Qwen models are at neither extreme. Across the two budgets
spanning each of their crossings, between $45$ and $60\,\%$ of runs land in the
middle band. That is a broad continuous spread rather than two groups.

Three mechanisms, then, and one outcome. In the encoders the fraction of runs
that have crossed goes from none to all with little time spent between. In
Phi-4 every run improves together. In the Qwen family runs are spread out and
cross at different budgets without clustering at either end. The success
fraction still runs from zero to one over a factor of a few in every case. The
two-group structure is therefore a property of the encoders and not of the
transition, and the critical scale does not depend on which mechanism produces
it. Which of architecture, task difficulty and evaluation protocol selects the
mechanism cannot be settled by six models on one task.

\begin{table}[t]
\centering
\makebox[\textwidth][c]{\begin{minipage}{1.16\textwidth}\centering
\caption{\textbf{Critical scales across six models, three architecture families,
and two tasks.} Every column is recomputed by one script from the deposited
tables.
\emph{How each is defined.} $\Tcrit$: the budget where the mean accuracy crosses
$\varepsilon$, interpolated in $\log T$ between the two bracketing grid points.
Sub-critical and plateau accuracy: the means at the lowest and highest budget.
$\sigma_{\max}$: the largest seed-to-seed standard deviation on the grid.
$\sigma_{\mathrm{super}}$: its mean over the top third. $\chi$: the
susceptibility of Definition~\ref{def:chi}.
\emph{How to read the blocks.} The five rows above the first rule share
$\varepsilon=0.85$ and are directly comparable. The two below it are the same
encoders on a second task. Phi-4 is separated because it never reaches $0.85$ on
SST-2.
\emph{The two marks.} $\dagger$~not a plateau: that mean still rises $2.3$
points per doubling at the last budget. $\ddagger$~five seeds at every budget but
the largest, which has three.}
\label{tab:crit}
\footnotesize
\setlength{\tabcolsep}{3pt}
\begin{tabular}{lrrrrrrrrr}
\toprule
Model & $P$ & $\Tcrit$ & $\varepsilon$ & seeds &
Sub-crit.\ acc. & Plateau acc. &
$\sigma_{\max}\!\to\!\sigma_{\mathrm{super}}$ & $\chi$ & $P\!\cdot\!\Tcrit$ \\
\midrule
DistilBERT-base  & $6.6\times10^{7}$ & $2.2\times10^{3}$ & $0.85$ & $20$ & $0.526$ & $0.898$ & $0.101\to0.010$ & $21$  & $1.4\times10^{11}$ \\
DeBERTa-v3-base  & $1.8\times10^{8}$ & $2.0\times10^{3}$ & $0.85$ & $20$ & $0.545$ & $0.940$ & $0.145\to0.005$ & $134$ & $3.6\times10^{11}$ \\
Qwen2.5-0.5B     & $4.9\times10^{8}$ & $9.3\times10^{2}$ & $0.85$ & $10$ & $0.575$ & $0.929$ & $0.101\to0.007$ & $34$  & $4.6\times10^{11}$ \\
Qwen2.5-1.5B     & $1.5\times10^{9}$ & $4.6\times10^{2}$ & $0.85$ & $9$  & $0.595$ & $0.951$ & $0.079\to0.006$ & $26$  & $7.1\times10^{11}$ \\
Qwen2.5-3B       & $3.1\times10^{9}$ & $4.4\times10^{2}$ & $0.85$ & $10$ & $0.624$ & $0.954$ & $0.117\to0.005$ & $40$  & $1.4\times10^{12}$ \\
\addlinespace
DeBERTa-v3, MNLI & $1.8\times10^{8}$ & $1.5\times10^{4}$ & $0.85$ & $10$ & $0.347$ & $0.903$ & $0.094\to0.0009$ & $182$ & $2.8\times10^{12}$ \\
DistilBERT, MNLI & $6.6\times10^{7}$ & $>5.1\times10^{5}$ & $0.85$ & $10$ & $0.355$ & $0.809^{\dagger}$ & $0.033\to0.0021$ & $21$  & $>3.4\times10^{13}$ \\
\addlinespace
Phi-4-mini-flash & $3.8\times10^{9}$ & $3.3\times10^{4}$ & $0.63$ & $5^{\ddagger}$  & $0.478$ & $0.743$ & $0.031\to0.003$ & $11$  & $1.3\times10^{14}$ \\
\bottomrule
\end{tabular}
\end{minipage}}
\end{table}

Two features of Table~\ref{tab:crit} matter beyond the individual curves.

$\Tcrit$ is not a property of the dataset. With SST-2 held fixed it moves from
$4.4\times10^{2}$ to $3.3\times10^{4}$ across architectures, a range of
seventy-five. More parameters do not simply buy fewer updates either. Within
one family they do, monotonically; across families they need not. The
$3.8$-billion-parameter Phi-4 needs roughly sixteen times \emph{more} than the
$184$-million-parameter DeBERTa, and it is aiming at the lower threshold of the
two.

What these six measurements test first is not the product but the existence of
the crossing. Theorem~\ref{thm:member} says that given a large language model there always
exists a \SuperP{} solution. Under its two hypotheses that carries a critical
scale with it: below it the process fails, above it it succeeds. That is condition~(iii) of
Definition~\ref{def:superp}, the one condition of the three not settled by
inspection, and it is falsifiable. A model that reached the threshold at some
budget but had no budget at which it failed would violate it, and so would one
that never reached the threshold at all.

Six models do not. Across three architecture families and $47\times$ in program
size, every one has a budget below which it fails and above which it succeeds
(Table~\ref{tab:crit}). The seed-to-seed spread also collapses in all six, by
between one and one and a half orders of magnitude. Susceptibilities run from
$11$ to $134$, against the value near $1$ that smooth improvement would give.
That second fact is worth more than the first, because it is not what the
definition asks for. Variance is deliberately absent from
Definition~\ref{def:superp}, so a collapse is evidence rather than bookkeeping,
and nothing in the theory required it to appear six times out of six.

Phi-4 shows the difference between the two. Its threshold was set at $0.63$
after we saw that it never reaches $0.85$. A threshold chosen between a model's
starting accuracy and its plateau was always going to be crossed somewhere. Its
crossing is therefore the weakest of the six as evidence. What was genuinely at risk there is the collapse, which no choice of threshold
controls. Its spread falls from $0.031$ to $0.003$ and its susceptibility is
$11$, an order of magnitude from $1$. On the quantity we did not get to choose, the largest model in the
table behaves like the rest.

What Theorem~\ref{thm:member} does not give is a location. It puts $\Scrit$ at
whatever scale first attains the threshold and says nothing about where that is.
Locating it is measurement, and the ladder is that measurement.

\begin{figure}[htbp]
\centering
\includegraphics[width=\textwidth]{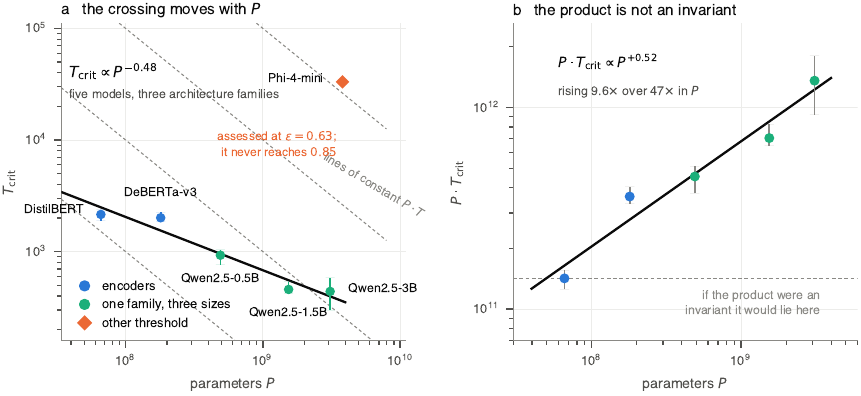}
\caption{\textbf{The critical scale against program size.}
(\textbf{a})~Every model measured, with lines of constant $P\cdot T$ at slope
$-1$. The five assessed against $\varepsilon=0.85$ span $47\times$ in $P$ and
three families; the exponent over them is $-0.48$, and it is descriptive, since
the update rules are not held fixed across it. The measurement is the
within-family exponent, $-0.43$ with a bootstrap interval of $[-0.62,-0.24]$. A
constant product would require $-1$, substitutability $0$. Phi-4 was assessed at
$0.63$ and is not on the same scale. Bars are $95\%$ bootstrap intervals.
(\textbf{b})~The products, rising $9.6$-fold rather than staying flat. Two
limits: every point is a fine-tuning run, and one family on one task cannot
separate architecture from task.}
\label{fig:frontier}
\end{figure}

The product $P\cdot\Tcrit$ is not an invariant, and the ladder shows what it
does instead. Qwen2.5 at $0.5$B, $1.5$B and $3$B, run on the same task under
one protocol against a common $\varepsilon=0.85$, cross at $T=928$, $458$ and
$440$. With the two encoders that gives five models across a $47\times$ range
in $P$ and three architecture families, described by $\Tcrit\propto P^{-0.48}$
(Fig.~\ref{fig:frontier}). That cross-family fit is descriptive rather than a
measurement, because the update rule is not held fixed across it and
DistilBERT's was not recorded. Within the one family, where architecture,
protocol and rule are all held fixed, the exponent is $-0.43$ with a bootstrap
interval of $[-0.62,-0.24]$ over $6000$ resamples of the seeds. A constant
product would require $-1$ and substitutability of parameters for updates would
require $0$. Both lie outside that interval, so the product rises
systematically with program size rather than staying fixed: over the five
comparable models it grows $9.6$-fold.

That exponent does not depend on where the threshold is put. Recomputed at
$\varepsilon=0.78$, $0.80$, $0.82$, $0.85$ and $0.88$ it stays between $-0.43$
and $-0.46$. It steepens beyond $0.88$ for a reason visible in
Table~\ref{tab:crit}. The smallest rung plateaus at $0.929$, so a threshold
approaching that value measures where one model stops improving rather
than how the crossing moves with scale.

Phi-4 is separated in Table~\ref{tab:crit} for the same reason. It never
reaches $0.85$ on this task, so its threshold was set at $0.63$, and its
product sits two orders above the rest. Whether that is the threshold, the
protocol or the model is not something five comparable points and one
incomparable one can settle.

Two cautions weigh against reading the exponent as a law. Every measurement
here is fine-tuning, so a larger model begins closer to the target, and part of
the fall in $\Tcrit$ belongs to its checkpoint rather than to scale. And a
single family on a single task cannot separate what is architectural from what
is the task's. What the theory commits to is weaker than any of this and
survives either way. Theorem~\ref{thm:sqbound} bounds $P\cdot T$ from below
and the batch size cancels inside it, so $P\cdot T$ is the quantity to
measure. A lower bound says nothing about the value of the bounded quantity
being equal across models, and $\Scrit$ is by Definition~\ref{def:superp} a
property of the pair $(\Pi,A)$, not of $\Pi$ alone.

Mapping the shape of the frontier is the main quantitative question the
class opens. The spread leaves it more open than a constant surface would
have.

\subsection{A member that is not a language model}

Everything measured so far is a language model being fine-tuned on a
classification task. If that were the whole of the class, the class would be a
description of one procedure and not a classification of many. This section
reports a member that shares none of it.

It is not a language model. The task is not classification. The training is not
supervised: the rule is policy gradient, so the data it learns from is generated
by the policy being trained. And the objective is not a proxy for anything, since
the exact optimum can be computed and the distance is measured against it.

It is also the first member here whose parts we did not write. The objective is
folding on a lattice, shown NP-complete in
1998\cite{crescenzi1998complexity,berger1998protein}. The rule is the one Kool
and colleagues published in 2019 for vehicle routing\cite{kool2019attention}.
Neither was written with a complexity class in view, and the two had never been
put together. Routing and folding are not the same problem, and nothing
suggested that a rule for one would say anything about the other.

The class is what suggests it. Both are objectives that are NP-hard to optimize
exactly, both are solved by building an answer one decision at a time, and both
admit a rule whose step is cheap. Under Definition~\ref{def:superp} that makes
them the same kind of object, and a rule that drives one can drive the other.

Nothing outside the class licenses that step. Routing and folding sit in
different literatures, and no similarity between a delivery van and a protein
suggests that a method for one transfers to the other. What transfers is the
shape Definition~\ref{def:superp} names: an NP-hard core, a cheap local rule, and
a scale at which the composition starts working. That is what a complexity class is for, and it is the
test \class{NP} passed when \textsc{Sat} turned out to stand for problems nobody
had connected.

One objection has to be met head on. Architectures of this kind already
transfer, and the paper that gave us the rule applies it to several routing
variants. Transfer within routing is routine and we claim nothing by it. What
licenses those transfers is a resemblance anyone can see: they are all vehicles
visiting places.

A delivery route and a protein have no such resemblance. The two sit in
different literatures, and nobody in either had tried the other's method. What
they share is not visible at the surface at all. It is the three conditions. An
objective that is NP-hard to optimize exactly. An answer built one decision at a
time under constraints. A step whose cost is linear in the parameters.
A class is the only thing that makes a property like that visible, because a
class is what a shared property is called once it has been written down.

The second half of the claim is the one that needed the compute. Transfer
literature reports that a method works on a new problem. It does not report a
critical scale, because it has no notion of one. What is new here is not that
the rule folds chains. It is that we can say where it starts to.
This section constructs the pair, measures where it sits, and finds that it has
a critical scale. We wrote neither half, and that is what makes it evidence
about the class rather than about a construction of our own.

\paragraph*{The task.} A protein is a chain, and what folds it is mostly one
thing: some of its residues repel water and end up buried, the rest do not and
end up outside. The HP model keeps that and discards everything
else\cite{dill1985theory}. A chain of residues, each labeled hydrophobic or
polar, is laid on a square lattice as a self-avoiding walk. Its energy counts
the hydrophobic pairs that end up on adjacent lattice sites without being
adjacent along the chain, and folding means maximising that count. Written out, for a self-avoiding walk $\pi$ placing residue $i$ at
$\pi(i)\in\mathbb{Z}^{2}$ and a sequence $s\in\{\mathrm{H},\mathrm{P}\}^{n}$,
\begin{equation}
  E(\pi)\;=\;-\!\!\sum_{j>i+1}
  \bigl[\,s_{i}=s_{j}=\mathrm{H}\,\bigr]\cdot
  \bigl[\,\|\pi(i)-\pi(j)\|_{1}=1\,\bigr].
  \label{eq:hp}
\end{equation}
That is the whole energy. There is no term for bond angles, none for
electrostatics, none for the solvent, and no side chains to have angles.
Folding is maximising a count.

We should say plainly what such a model is and is not for, since the claim it
supports here is easy to inflate. It does not predict structure and was not
built to. Dill introduced it to isolate a single question: how much of folding follows
from hydrophobic collapse alone\cite{dill1985theory}. The answers it has given
are about the folding problem rather than about particular proteins. How
degenerate ground states are. Whether sequences map to structures in a
one-to-many way. What a folding funnel would have to look like. Nothing in the
line of work that predicts real structures uses a lattice, and nothing here
contributes to it.

What the model has, and what real structure does not, is a computable optimum.
Nothing else would put it in this paper. A distance in
Definition~\ref{def:superp} has to be measured against something, and without an
optimum the best available comparison is another predictor, which turns a
measurement into a contest. Real folding offers an NP-hard core and no reachable
optimum; the lattice offers both, at chain lengths where a search terminates.

Three properties make it the right task to put beside the language models.

Finding the best fold is NP-complete, on the square
lattice\cite{crescenzi1998complexity} and on the cubic
one\cite{berger1998protein}. So condition~(i) holds by citation, not by anything we
prove. At the lengths used here the best fold can also be found by
search. So the distance in Definition~\ref{def:superp} is a distance to the
optimum rather than to another predictor. Real protein structure offers the
first property and not the second, which is why structure prediction is a
research problem and not a measurement. And the chain length is set, not inherited, so the input axis
can be moved, which no sweep in this paper has done.

\begin{figure}[htbp]
\centering
\includegraphics[width=\textwidth]{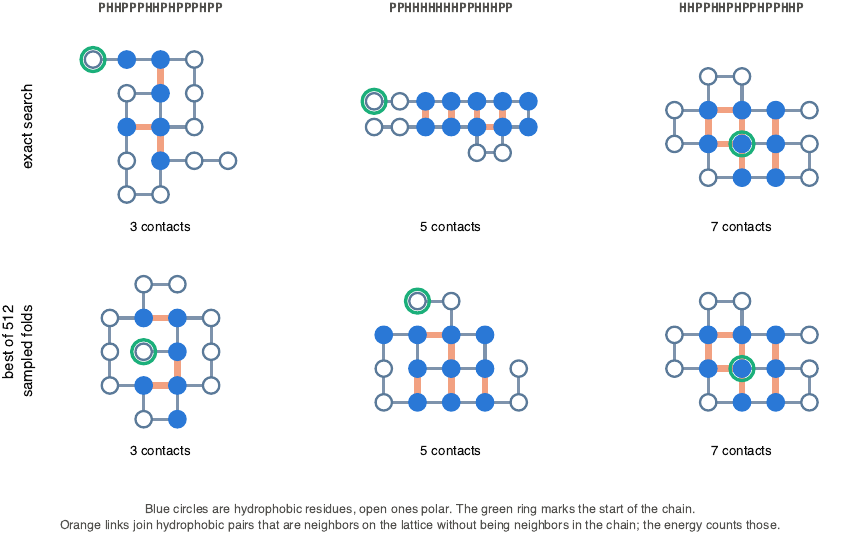}
\caption{\textbf{What the task is.} Three sixteen-residue chains folded on the
square lattice. \emph{Top}, the best fold an exact search finds. \emph{Bottom},
the best of $512$ folds sampled from the trained policy. Blue circles are
hydrophobic residues and open ones polar; the green ring marks the start of the
chain. Orange links join hydrophobic pairs that are neighbors on the lattice
without being neighbors in the chain. The energy counts those, and nothing
else.}
\label{fig:folds}
\end{figure}

Figure~\ref{fig:folds} shows three chains folded both ways. Look at it
before any number about this task, because the numbers are counts of the orange
links and nothing else.

\paragraph*{The reference.} For each of three hundred held-out chains we compute
the maximum number of contacts by branch and bound over self-avoiding walks. The
first residue sits at the origin and the second beside it, which fixes
translation and rotation. The first turn may not go left, which fixes the
reflection. The bound charges two further contacts to each remaining hydrophobic
residue and three to the last, which has no successor to take one of its four
neighbors.

The solver reproduces the published optima for two benchmark sequences, nine
contacts at length twenty and nine at length twenty-four. That check is not
decoration. An earlier version charged two to the last residue as well, which
prunes the true optimum on about one sequence in a hundred. It was caught
only because a trained policy reported more contacts than the solver called
possible.

\paragraph*{The process.} An encoder reads the chain, which is a sequence rather
than a set, so it carries position. A decoder then places one residue at a time,
choosing among the three lattice moves that do not reverse the chain, with
occupied sites masked. A walk that runs into a corner has not placed the rest
of the chain, so it is not a conformation and it scores nothing. Crediting it
with the contacts it had already made would reward trapping early, and a policy
trained against that gets worse the longer it trains.

The decoder is shown, for each candidate move, how far that site is from the
center of the hydrophobic residues already placed. Without it the three moves
available in open space produce identical logits, so the policy has no basis to
choose. We found that by printing the logits rather than by reasoning about
them. The
routing decoder of Kool and colleagues carries the distance from the current city
to each candidate for the same reason.

\paragraph*{The rule and the read-out.} Both are theirs, unchanged\cite{kool2019attention}. A greedy rollout baseline,
replaced only when the trained model beats it on a held-out set under a paired
test. Adam at $10^{-4}$ without decay. No entropy term, no reward shaping,
logits clipped at ten. The read-out is the best of $2048$ sampled folds, which is their sampling
read-out at their order of magnitude. 

\begin{algo}[The lattice member, in full]
\label{alg:hp}
Nothing in the rule is ours. Steps~2 to~7 are Kool et al.\cite{kool2019attention}
unchanged; steps~1 and~8 are the environment and the read-out.
\begin{enumerate}\itemsep3pt
\item[1.] \emph{The instance.} A chain of $16$ residues, each hydrophobic or
      polar, drawn uniformly. The state is a self-avoiding walk on the square
      lattice, extended one residue at a time. The reward is the number of
      hydrophobic pairs adjacent on the lattice and not adjacent in the chain.
      A walk that runs into a corner has not placed the rest of the chain, so it
      scores nothing.
\item[2.] \emph{The encoder.} A three-layer transformer over the chain, model
      dimension $128$, eight heads, feed-forward width $512$; $6.8\times10^{5}$
      parameters in all. The chain is a sequence rather than a set, so it
      carries position.
\item[3.] \emph{The decoder.} At each step it scores the three lattice moves
      that do not reverse the chain, given the partial fold. Occupied sites are
      masked to $-\infty$, so an illegal move has probability zero rather than a
      penalty.
\item[4.] \emph{The logits.} $C\tanh(\cdot)$ with $C=10$, which is their clipping
      and their constant.
\item[5.] \emph{The baseline.} A frozen copy of the model, decoded greedily.
      Every $200$ steps the trained model challenges it on $512$ held-out
      chains, and replaces it only on a one-sided paired $t$-test at
      $\alpha=0.05$. No moving average, no learned critic.
\item[6.] \emph{The gradient.} \textsc{Reinforce} with that baseline, batch
      $512$. No entropy term. No reward shaping. Nothing added to the objective.
\item[7.] \emph{The optimizer.} Adam at $10^{-4}$, constant, no decay.
\item[8.] \emph{The read-out.} The best of $2048$ folds sampled from the trained
      policy, which is their sampling read-out at their order of magnitude. The
      read-out is declared before the sweep and held fixed across it, because
      changing it changes the member.
\end{enumerate}
\end{algo}

We used a rule of our own before this one. It differed in five places at once,
it was unstable, and every instability had to be diagnosed from scratch. A
failure of a cited recipe is a citable fact; a failure of a bespoke one is an
unresolved bug.

\paragraph*{The measurement.} Chains are sixteen residues, the program is
$6.8\times10^{5}$ parameters, the threshold is a five per cent shortfall in
contacts, and every budget is a separate run from random initialisation with
three seeds. Twelve budgets span $3\times10^{3}$ to $5\times10^{7}$.

\emph{It is a member.} There is a scale above which it succeeds, and scales
below at which it fails. Above $10^{7}$ instances the mean gap is $0.048$, then $0.042$, then
$0.022$, each under the threshold and each on three seeds out of three. At
$3\times10^{3}$ it is $0.071$, and over the decade from $7\times10^{5}$ to
$4\times10^{6}$ it is $0.058$ to $0.069$. Condition~(iii) asks for a critical
scale, not for a monotone approach to one, and $\Scrit\approx10^{7}$ satisfies
it. The product $P\cdot\Scrit$ is $6.8\times10^{12}$.

\emph{Its transition is not sharp.} The spread across seeds never rises to a
maximum near the crossing. Its largest value sits at $3\times10^{3}$, the
smallest budget on the grid and three orders below $\Scrit$, and the
susceptibility is $\chi=3.0$. Nothing in Definition~\ref{def:superp} is violated
by that, because variance appears nowhere in it. What it shows is that
membership and sharpness are separate, and that the second is worth measuring
because it is not implied by the first. Across the members reported here $\chi$ now spans from $3.0$ to $182$.

The shape between those two facts is the third thing, and it is
Proposition~\ref{prop:firstcross} with numbers in it. The process crosses the
threshold at $5.4\times10^{3}$, stays below it for two decades, climbs back
above it for one, and settles below again at $10^{7}$. So $T_{1}$ and
$T_{\mathrm{c}}$ differ here by three orders of magnitude, and a grid stopping
one or two decades past the first crossing would have reported $T_{1}$ and seen
nothing else.

\begin{figure}[htbp]
\centering
\includegraphics[width=\textwidth]{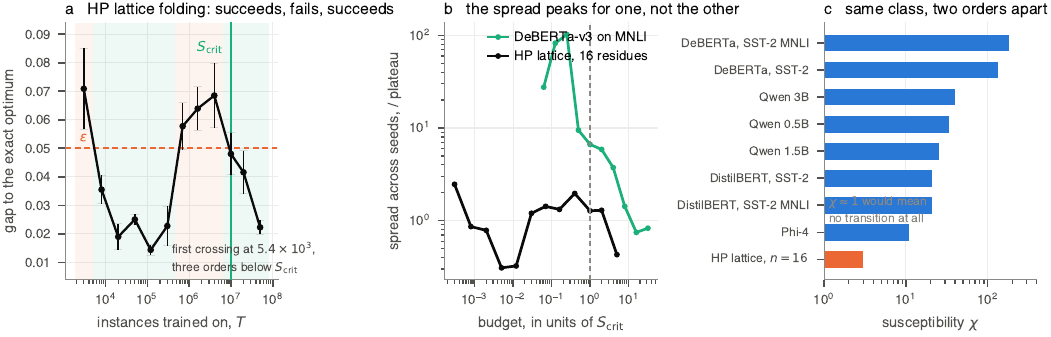}
\caption{\textbf{A member of the class whose transition is smooth.}
(\textbf{a})~Mean gap to the exact optimum against budget, three seeds, with the
grid shaded by whether the mean is under the threshold. The process crosses
early, returns above the threshold over a decade of budget, and settles below it
at $10^{7}$. (\textbf{b})~Spread across seeds against budget in units of each
process's own critical scale. The language model peaks below its crossing and
collapses; this one does neither. (\textbf{c})~Susceptibility across every
process measured here. Membership does not fix it: the class spans two orders of
magnitude on this measure, and the definition constrains none of it.}
\label{fig:hp}
\end{figure}

That is the position our language-model grids are in. None of the eight extends
more than $1.6$ decades past its own first crossing, and the pre-training sweep
reaches only $1.05$. The failing band on the lattice begins $1.94$ decades past
its own. So no sweep in this paper has looked
as far past a crossing as the one place where looking further changed the
answer. None of the seven shows an excursion as far as it goes. That is evidence for
the upward closure Theorem~\ref{thm:member} assumes in (H2), with a stated reach
rather than an unqualified one. Figure~\ref{fig:hp} draws all three facts together: the curve and its two
failing regions, the spread set beside a language model's, and where this member
falls on the susceptibility axis.

\subsection{A critical scale from LLM pretraining}
\label{sec:scratch}

Pre-training a large language model is a \SuperP{} process, and we show it by
pre-training one. Everything measured so far starts from a checkpoint, which is
someone else's training run. This one starts from noise. The object is an
encoder of $25.3$ million parameters and the objective is masked language
modeling, so what is being trained is a language model and not an adapter on
top of one.

The three conditions are met by that object. Condition~(i) holds by
Theorem~\ref{thm:npc}, which is proved for a transformer trained to fit its
data. Condition~(ii) holds by the cost of one step, which is $O(PB)$.
Condition~(iii) is the measurement below.

Separating the checkpoint from the program size is the second thing it buys.
Every other sweep starts from weights that already carry much of the competence
being measured, and a larger checkpoint carries more of it. So part of the fall
in $\Tcrit$ across the ladder belongs to pre-training rather than to $P$.
Nothing in the analysis removes that confound; only training from noise does.

A DeBERTa-style encoder of $25.3$ million parameters was pre-trained on
WikiText-103 from random initialisation, at ten budgets from $10^{4}$ to
$3\times10^{6}$ instance updates, with a seed ensemble at every budget. The
read-out is BLiMP: $6{,}700$ minimal pairs over all $67$ syntactic paradigms,
scored by pseudo-log-likelihood. Chance is $0.5000$ and an untrained model
scores $0.5207$, the two points of difference being the length preference that
summing over positions carries.

\begin{figure}[htbp]
\centering
\includegraphics[width=\textwidth]{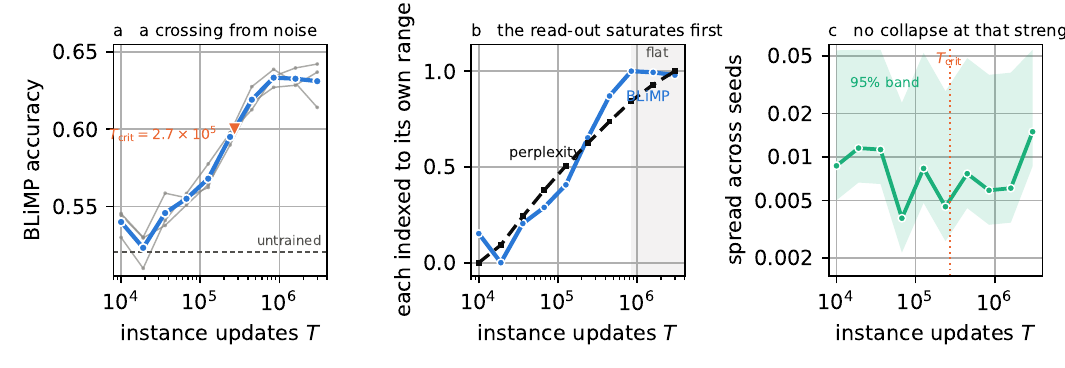}
\caption{\textbf{A critical scale from LLM pretraining.}
A $25.3$M-parameter encoder pre-trained on WikiText-103 from random weights,
ten budgets, three complete seeds at each.
(\textbf{a})~Grey lines are individual seeds and the heavy line is the mean.
The dashed line is an untrained model, which sits at $0.5207$ rather than at
chance because summing log-probabilities over positions slightly favours the
shorter sentence of a pair. The crossing at $\varepsilon=0.60$ is
$\Tcrit=2.7\times10^{5}$.
(\textbf{b})~Both measures indexed to their own range, on one axis. The
read-out flattens from $8\times10^{5}$ while perplexity halves again. This
locates where the read-out stops responding; it is not evidence about metric
artefacts, for which see the text.
(\textbf{c})~The spread, with the interval three seeds actually support. The
band is consistent with a constant spread and excludes the collapse the six
fine-tuning sweeps show, whose ratio across the crossing runs from $3.4$ to
$11$. What it cannot separate is a weak collapse from none.}
\label{fig:pretrain}
\end{figure}

The mean crosses. It runs from $0.5233$ to $0.6334$, so any threshold in that
band has scales below at which the process fails and scales above at which it
succeeds. At $\varepsilon=0.60$ the crossing sits at
$\Tcrit=2.7\times10^{5}$, with a bootstrap interval of
$[2.5,3.0]\times10^{5}$, and $P\cdot\Tcrit=6.9\times10^{12}$.
Figure~\ref{fig:pretrain}a shows the curves. Condition~(iii) is met off the
fine-tuning slice, which is what the run was for.

The crossing is smooth. Susceptibility is $\chi=3.6$, against $11$ to $182$ for
the six fine-tuned models and $3.0$ for the lattice member. Pre-training from noise lands beside the lattice member
and not beside the language models,
and the lattice member is a member. Sharpness and membership stay separate
properties.

The collapse does not happen here, and that is a measurement rather than a
null result. Pooled below the crossing the spread is $0.0085$ and above it
$0.0094$, a ratio of $0.91$ with a bootstrap interval of $[0.46,2.31]$. In the
six fine-tuning sweeps the same ratio runs from $3.4$ to $11$, and the whole of
that range lies outside this interval. Were the true ratio $3.4$, the weakest
of the six, a value at or below $0.91$ would arise three times in a hundred
thousand. A ratio of $2$ is excluded at $p=0.008$.

What three seeds cannot separate is a weak collapse from none at all: ratios
between $1$ and about $2.3$ remain consistent with the data, and
Figure~\ref{fig:pretrain}c draws that band. The reading is therefore precise
about which claim fails. The spread collapses across the crossing in every
fine-tuning sweep and it does not do so here, at anything like the same
strength.

One artefact has to be ruled out, because it would produce this result without
the underlying spread changing. BLiMP is scored on $6{,}700$ pairs, whose
binomial error at $p=0.6$ is $0.006$, and that is the size of the spreads being
compared. It does not inflate them. Every seed is scored on the same pairs. So
the sampling error of the evaluation set is a common offset to all of them, and
it enters the mean rather than the variance across seeds.

One further observation. The read-out stops responding at
$8\times10^{5}$ while the loss keeps falling: BLiMP is flat from $0.6334$ to
$0.6311$ over the last half-decade while perplexity halves again from $46.6$ to
$23.0$ (Figure~\ref{fig:pretrain}b). We draw no conclusion about metric
artefacts from that. A monotone map that saturates produces the same picture,
and a decline of $0.002$ against a spread of $0.006$ refutes nothing. What it
does mean is practical: a sweep that stops when its read-out plateaus will
report a critical scale for the read-out and not for the model.

\subsection{A second task, with the floor moved}

Every sweep to this point is on one task, and the task is binary, so guessing
scores about a half, and this is the first limitation the paper names. It is
also what the strongest objection to the variance profile rests on. A metric
bounded below by chance and above by one will show a spread that swells while
its mean crosses the range, whatever the process underneath is doing. Two
rescalings test that (Fig.~\ref{fig:controls}), but both act on the same binary
data.

Moving the floor tests it directly. MNLI\cite{williams2018broad} asks whether a
premise entails, contradicts, or is neutral toward a hypothesis. It has three classes, not two. Its majority rate is
$0.3333$ against $0.5088$. And it needs composition, not lexical sentiment. We ran the DeBERTa-v3
protocol on it unchanged: same optimizer, same learning rate, same batch, same
sequence length, ten budgets from $10^{3}$ to $5\times10^{5}$, ten seeds each.
We then ran DistilBERT under that same protocol, on that same grid, so the
second task carries two models rather than one.

The transition survives the move, and sharpens.

The mean climbs from $0.347$, a point above chance, to a plateau of $0.903$.
The spread across seeds rises to $0.094$ at $T=4\times10^{3}$ and falls to
$0.0009$, a factor of $102$, against $28$ for the same model on SST-2. The
susceptibility is $\chi=182$, the largest of any sweep here and above the $134$
that model gives on the binary task. The maximum of the spread again sits below
the crossing, at $4\times10^{3}$ against a critical scale of $1.5\times10^{4}$.
None of that is what a bounded metric does when a mean sweeps across it; a
floor seventeen points lower would flatten the effect rather than enlarge it.

Two further things come with the second task. The conclusion does not depend on
where the threshold is put. At $\varepsilon=0.80$, $0.85$ and $0.88$ the
critical scale is bracketed, the success region stays closed above it, and the
spread peaks below it in every case. And because the model and the rule are held
fixed while only the task changes, this is the one measurement here that
isolates the task's contribution. $\Tcrit$ moves from $2.0\times10^{3}$ to
$1.5\times10^{4}$, a factor of $7.6$, which is what
Definition~\ref{def:superp} means by saying a critical scale belongs to the pair
$(\Pi,A)$ and not to $\Pi$ alone.

\begin{figure}[htbp]
\centering
\includegraphics[width=\textwidth]{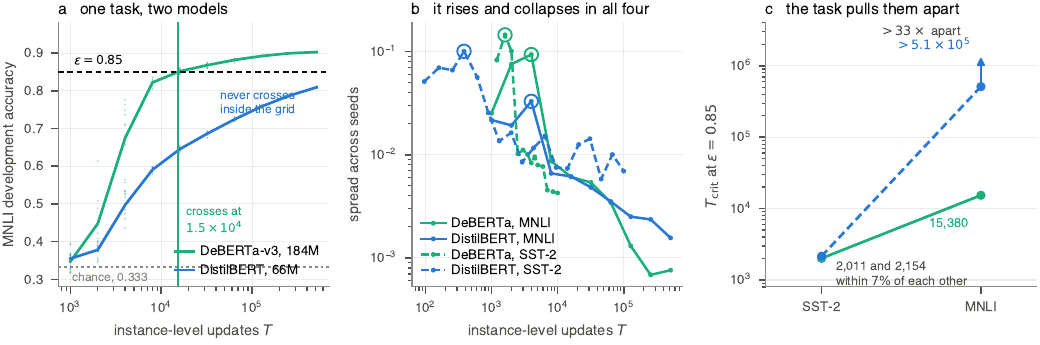}
\caption{\textbf{Two models, two tasks, one rule.}
(\textbf{a})~Every MNLI run of both encoders. DeBERTa-v3 crosses
$\varepsilon=0.85$ at $1.5\times10^{4}$. DistilBERT never crosses it, and its
mean is still rising at the last budget, so its critical scale here is a lower
bound.
(\textbf{b})~The spread across seeds in all four cells. It rises to an interior
maximum and collapses in every one: $102\times$ and $15\times$ on MNLI,
$28\times$ and $11\times$ on SST-2. Circles mark the maxima. Both MNLI maxima
fall at $4\times10^{3}$, below every crossing.
(\textbf{c})~Where the crossing sits. Within seven per cent of each other on
SST-2 across a $2.8\times$ difference in size; at least $33\times$ apart on
MNLI. The arrow marks a bound, not a value.}
\label{fig:mnli}
\end{figure}

\emph{The second model separates from the first.} On SST-2 the two encoders sit
almost on top of each other, at $2.0\times10^{3}$ and $2.2\times10^{3}$, a
difference of seven per cent across a $2.8\times$ difference in program size. A
critical scale that behaved that way would look like a property of the task. On
MNLI it does not. DeBERTa crosses $\varepsilon=0.85$ at $1.5\times10^{4}$.
DistilBERT does not cross it anywhere on the grid, so its critical scale at that
threshold is a lower bound, above $5.1\times10^{5}$. The separation is therefore
at least $33\times$ where the easier task showed seven per cent
(Fig.~\ref{fig:mnli}). Two models that a binary task cannot tell apart are told
apart by a harder one, under one rule and one grid.

We state the limit of that comparison rather than leave it to be found.
DistilBERT's mean is still climbing $2.3$ points per doubling at the last
budget, so $0.809$ is where our grid stops and not where the model stops.
Extrapolating the last four points puts a crossing near $10^{6}$, roughly twice
the largest budget we ran. So the honest form is a bound and not a value:
DistilBERT needs more than $5.1\times10^{5}$ instances, and how much more is not
something this grid answers.

What was not chosen is the collapse, and it survives the move. DistilBERT's
spread falls from $0.033$ to $0.0021$, a factor of $15$, with $\chi=21$. Its
maximum sits at $T=4\times10^{3}$, the same budget as DeBERTa's on the same
task, and below every crossing either model has. So both models show the
profile, at susceptibilities an order of magnitude apart. Sharpness is a
property of the pair, as the lattice member also showed, and it is not fixed by
the task any more than the critical scale is.

We return to the variance profile, which carries the weight of the empirical
claim. Emergent abilities have been argued to be artifacts of
discontinuous evaluation metrics: a nonlinear metric applied to a smoothly
improving model can manufacture an apparent
jump\cite{schaeffer2023mirage}. That argument concerns the first moment. It does
not reach the bottom row of Fig.~\ref{fig:sweeps}, and Fig.~\ref{fig:controls} tests the
second-moment version of the objection directly. A monotone reparametrization of the metric acts
identically on every seed at every scale. It cannot create a peak in the spread across seeds at one scale, followed by a
collapse. 

A peak in the spread at the boundary is the signature this statistic was built
to read elsewhere\cite{stanley1971introduction}. We claim the signature, not the
limiting statement that goes with it. Definition~\ref{def:chi} sets out the
difference. The peak sits just below the budget at
which the mean crosses threshold rather than at it, which is the ordering both
encoders show. 

Near the critical point the
system is maximally sensitive to microscopic perturbation, here the random seed.
On either side it is not. Far below threshold the runs agree, because none of
them has found anything. Near it they disagree most, because the same rule sends
nearby initializations to different outcomes. Above it they agree again, because
the outcome no longer depends on where it started. Definition~\ref{def:superp}
contains no clause about variance, which is why this can be reported as a finding
rather than as a check.

\FloatBarrier
\section{The same shape at foundation-model scale}
\label{sec:foundation}

The sweeps above run four orders of magnitude below the models the class
is about. No laboratory can sweep seeds at frontier scale. Published emergence
data can be read for one thing the small sweeps cannot show, however, and it
costs nothing to extract.

Wei et al.\ tabulate, for each of two dozen abilities, the training compute and
parameter count at which it appears\cite{wei2022emergent}. Training tokens are
not listed, but for a transformer the compute is $\approx 6PT$, so
$T\approx C/(6P)$ recovers them. The reconstruction can be checked against models whose token counts are
public. It gives $298$B for Gopher, published as $300$B, and $1.19$T for
Chinchilla, published as $1.4$T\cite{hoffmann2022training}. The second is $15\%$ low, which is the
accuracy the $6PT$ approximation affords.

One pair in that table stands out. Gopher and Chinchilla cross the MMLU emergence threshold at the same training
compute, $5.0\times10^{23}$ FLOPs. Their shapes differ fourfold in parameters,
$280$B against $70$B, and fourfold the other way in tokens, $298$B against
$1.19$T. Emergence tracked the
compute and not the parameter count.

The reading has to be stated carefully, because part of it is definitional.
Recovering $T$ from $C$ and $P$ forces $P\cdot T=C/6$. So the product being
equal across the pair carries no information. The reconstruction put it there. What is not definitional is that two models this far apart in
shape crossed the same threshold at the same total compute. Parameters and updates were substitutable at four to one. That is the
behavior Definition~\ref{def:cost} assumes when it reduces a two-dimensional
scale to a product, and Theorem~\ref{thm:sqbound} arrives at from an unrelated
direction.

\begin{figure}[t]
\centering
\includegraphics[width=0.68\textwidth]{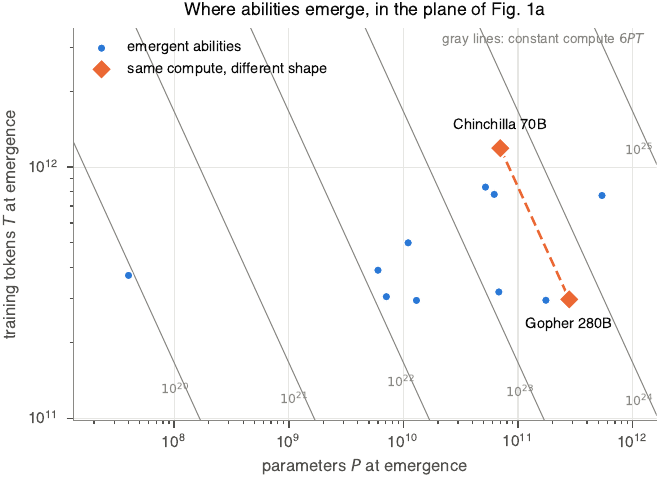}
\caption{\textbf{Where abilities emerge, on the axes of
Fig.~\ref{fig:concept}.}
\emph{What is plotted.} Each point is an ability from Table~1 of Wei et
al.\cite{wei2022emergent}, at the parameter count reported for its emergence and
the token count recovered as $T=C/(6P)$. Gray lines are constant compute.
\emph{The pair.} Gopher and Chinchilla (diamonds, joined) cross the MMLU
threshold at the same $5.0\times10^{23}$ FLOPs while differing fourfold in
parameters and fourfold the other way in tokens.
\emph{What it does and does not show.} The reconstruction reproduces both
published token counts. But $T$ was recovered from $C$ and $P$, so the constancy
of $P\cdot T$ here carries no information. What the pair shows is one threshold
crossed at one compute by two very different shapes.}
\label{fig:foundation}
\end{figure}

Three limits keep this suggestive rather than conclusive. The two entries are
MMLU on $26$ and on $30$ topics, so the tasks are close but not identical. The
``emergent scale'' of that table is where the original authors judged an ability
to appear, not a measured $\Tcrit$ with an error bar. And it is one pair: the
other rows sit at distinct compute budgets and give no second comparison at
fixed $C$. What the pair establishes is narrower. The substitutability the product
$P\cdot T$ assumes is visible at $10^{23}$ FLOPs, where we can run nothing, and it points
the same way as the sweeps we can run (Fig.~\ref{fig:foundation}).

Seed-to-seed spread is the quantity this source cannot supply. Nobody trains a
largest model twice, so $\sigma$ and $\chi$ have no published counterpart at
this scale and are unlikely to acquire one. The division is structural rather
than accidental: large budgets reveal the shape of the critical frontier, and
only small ones can reveal its second moment.

\section{Why many cheap steps tame a hard objective}
\label{sec:cheapsteps}

Scale buys approximation order, not exactness. Nothing in \SuperP{} suggests that
NP-hard problems admit polynomial-time exact algorithms.

However large the scale, the process never leaves polynomial time per step.

\begin{proposition}[No scale, however large, takes the process out of polynomial time]
\label{prop:closure}
Let $(\Pi,A,S)\in\SuperP$. For every scale $S=(P,T)$ the total running time is
$O(P\,T)$, a polynomial in the scale parameters, however large $\Scrit$ may be.
Raising the scale raises the degree of the approximation the composed updates
realize, but no scale takes the process out of polynomial time per step.
\end{proposition}

\begin{proof}
Condition~(ii) gives $C_{\mathrm{step}}=\operatorname{poly}(P,B)$ for a single
call to $A$, and the rule is fixed, so its cost does not grow with the number of
calls. The computation at scale $S$ makes $T/B$ such calls, giving
$O(P\,T)$ in total. This is polynomial in $(P,T)$ for every $(P,T)$, and nothing
in Definition~\ref{def:superp} lets the per-step cost depend on $\Scrit$.
\end{proof}

Proposition~\ref{prop:closure} is what distinguishes \SuperP{} from an
exponential-time method wearing a different label, and it is the reason the
class carries \class{P} in its name. The cost is polynomial in the scale at
every scale. What grows without bound is the scale itself, not the degree of
difficulty of any single step.

Composing cheap maps raises the order of the approximation they realize, and
that is what scale buys. Each update is a polynomial-time map costing $O(PB)$,
and training composes $T/B$ of them. The partial sum $\sum_{k=0}^{n}x^{k}/k!$ approaches $e^{x}$ as $n$ grows, and
raising $S=(P,T)$ works the same way: the composed updates capture richer
interactions among features. Below $\Scrit$ the effective order is too low, and
the composition stalls in the flat, high-variance regime we observe. At and above
$\Scrit$ the same cheap rule reaches solutions that are good and stable. The
objective stays NP-hard. What changes is that a self-organizing process, given
enough parameters and enough updates, reaches a good enough solution with
probability approaching one.

The mechanism is familiar outside computer science, which is why the phenomenon
should not surprise anyone once it can be stated. Colonies of \emph{Vibrio
fischeri} accumulate a signaling molecule as their population grows and switch
luminescence genes on together once its concentration crosses a
threshold\cite{nealson1970cellular,waters2005quorum}. Random $k$-SAT shows a
sharp satisfiability threshold in clause density, with computational cost peaking
at the
transition\cite{cheeseman1991really,kirkpatrick1994critical,monasson1999determining}.
Associative memories recover stored patterns only above a critical
capacity\cite{hopfield1982neural}. In each case simple local rules applied at
sufficient scale produce order that no participant computes and that no amount
of local cleverness produces below threshold. Anderson's formulation, more is
different\cite{anderson1972more}, is as much a statement about computation as
about condensed matter.

Ant colony optimization is the closest of these to a second member of the class,
and shows what would be needed to claim one. It attacks routing problems that are NP-hard in general. Its local rule costs
only the edges each ant touches. Past a critical colony size the colony is
reported to lock onto a stable route\cite{dorigo1996ant}. Conditions~(i)
and~(ii) hold, and condition~(iii) is plausible. It is not established. No colony-size sweep has located a threshold below
which the colony fails and above which it succeeds. Calling ant colony
optimization a \SuperP{} process would assert exactly the untested part. The class instead makes a prediction outside its home ground. Sweeping colony size should reproduce what we report for transformers: a peak
in run-to-run spread at the critical size, then a collapse. Confirming or refuting that would show whether \SuperP{} names a
general mechanism or redescribes deep learning.

\section{Designing an efficient Super-P method}
\label{sec:design}

The definitions above were assembled to describe training. They also constrain
how training should be designed, and they do so more sharply than the informal
advice they replace. Five such constraints follow from results already stated.
They are implications of the results above rather than tested advice, and we
mark where each has been tested and where it has not.

\subsection{Spend on the product, not on either factor}
The lower bound of Theorem~\ref{thm:sqbound} falls on $P\cdot T$, and batch size
cancels inside it. A design that doubles parameters while halving tokens moves
along a line the bound does not distinguish. This is the compute-optimal allocation Hoffmann et al.\ arrived at
empirically\cite{hoffmann2022training}. The lower bound says why it should hold.
The problem is indexed by the product. So dividing a budget between its
factors is a question of fitting the hardware, not of reaching the threshold
sooner. The Gopher and Chinchilla pair of
Fig.~\ref{fig:foundation} is the observation, and the bound is the reason.

\subsection{Judge a costlier rule by whether it pays for its degree}
Definition~\ref{def:work} separates the step degree $\kappa$ from the critical
scale. The two trade against each other. A preconditioned or second-order rule raises $\kappa$ from $1$ to $2$ or $3$. It
adds a factor of $P^{\kappa-1}$ to every step. It is worth adopting only if it
lowers $\Tcrit$ by more than that. That is a
criterion a sweep can settle, and it is stricter than comparing convergence
curves, which do not price the step. Nothing in this paper tests it: our rules all have $\kappa=1$, so the comparison is available but unexercised.

\subsection{Do not tune the schedule against the bound}
Within the statistical family, no batch ramp, warm-up or decay evades $P\cdot
T\ge c\,2^{n}$. All of them trade steps against precision per step, and the
bound is blind to that trade. Effort spent on scheduling is
therefore effort spent inside a region whose floor is fixed. Improving on the floor means leaving the family. Rules that read individual
examples rather than minibatch statistics fall outside
$\mathcal{A}_{\mathrm{stat}}$, and the theorem does not bind them. Whether any such rule is practical is open, and the
theorem is what makes it the right place to look.

\subsection{Measure susceptibility before planning a budget around a crossing}
Definition~\ref{def:chi} costs one seed ensemble. If $\chi$ is large the
crossing is sharp, and a budget is better planned around it than around a fixed
epoch count. If $\chi=O(1)$ the spread never peaks, there is no sharp point to
aim at, and the extra compute buys the gradual improvement a scaling law already
predicts. What a small $\chi$ does not license is the conclusion that no
critical scale exists. Definition~\ref{def:superp} does not mention variance,
and the HP member measured above has $\chi=3.0$ and a critical scale all the
same. On the language-model sweeps $\chi$ runs from $11$ to $182$ and every
crossing is sharp. On HP it is $3.0$, and the process still fails below $10^{7}$ and succeeds
above it. Susceptibility says how sharp a transition is,
not whether there is one.

\subsection{Say which criterion is being optimized}
Theorem~\ref{thm:twocrit} shows that cheapest-to-train and most-reproducible
need not be the same rule. A team that reports a single best optimizer has
chosen between $C$ and $\sigma$ without saying so. Where the two orders agree, the choice is free. Where they cross, the frontier
is real, and choosing is a policy decision: does training cost matter more, or
predictability once trained? Lemma~\ref{lem:rho} adds that the search is finite either way. A program of
successive improvements has an end. Knowing the floor is worth more than
another increment.

None of this tells anyone what optimizer to build. What it does is price the
alternatives in one unit, and name the quantity each candidate has to beat. That
is what a complexity measure is for.

\subsection{The five, checked against a member}
\label{sec:fivechecked}

The five above are implications, and implications are cheap until something is
held up to them. The lattice member of Section~\ref{sec:variance} is the case we
have. It was not designed with these constraints in hand: it is Kool et
al.\cite{kool2019attention} unchanged, chosen because a cited recipe that fails
is a citable fact. So holding it up to the five is a check and not a
demonstration, and it comes out mixed, which is the useful outcome.

\begin{figure}[htbp]
\centering
\includegraphics[width=\textwidth]{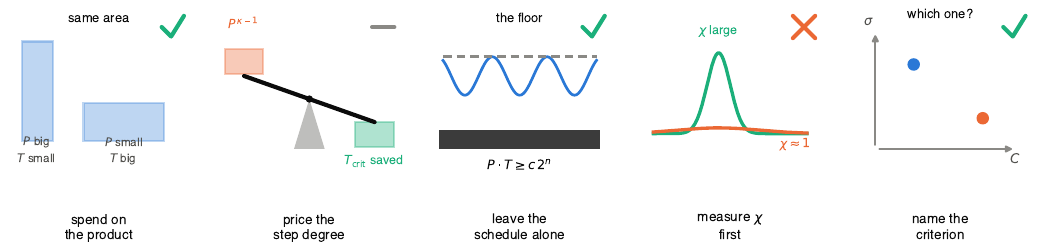}
\caption{\textbf{The five constraints, held up to a member.} The lattice member
was not designed against them; it is a cited recipe used unchanged. So this is a
check and not a demonstration, and it comes out mixed. The one it failed is the
one that cost compute: the grid was placed by guessing, and four decades of
budget were needed to find that the process crosses at $8\times10^{3}$, fails
again from $7\times10^{5}$, and settles only above $10^{7}$.}
\label{fig:design}
\end{figure}

\emph{Spend on the product.} Passed, but not by design. The sweep varies $T$ at
one $P$, so the product moves along one axis only. What the constraint asks for
is a sweep over both, and Figure~\ref{fig:design} shows the corner it would have
been looking for.

\emph{Judge a costlier rule by its degree.} Untested. Adam has $\kappa=1$, so
the trade the constraint prices never arises. A second-order rule on this task
would be the first case where it does.

\emph{Do not tune the schedule against the bound.} Passed, and this one was
followed. The rule carries a constant learning rate, no warm-up and no decay,
because that is what the cited recipe carries. Every schedule we tried before
adopting it moved the failure band without removing it, which is what a bound
blind to scheduling predicts.

\emph{Measure susceptibility first.} Failed, and it cost us. We placed the grid
by guessing, found a crossing at $8\times10^{3}$, and only a grid four decades
wide showed that the process fails again from $7\times10^{5}$ and settles only
above $10^{7}$. Reading $\chi$ first would not have found the excursion, but
$\chi=3.0$ would have said the crossing is not sharp and the grid should be wide.

\emph{Say which criterion is optimized.} Passed by declaration. We report the
gap and the spread separately and never combine them, so no reader has to guess
which one a single number came from.

Three passed, one untested, one failed (Fig.~\ref{fig:design}). The one that failed is the one that cost compute. It is also the one a reader
can act on without any of the theory. Sweep wider than the first crossing,
because the first crossing is only a lower bound
(Proposition~\ref{prop:firstcross}).

\section{Members that already exist, and how to design a new one}
\label{sec:members}

Two things belong together here and have been kept apart. The class holds
methods nobody wrote for it, and it says how to build one on purpose. The first
is what makes it a class rather than a description of our own constructions. The
second is what makes it useful to somebody who has a hard objective and a
budget.

\subsection{The methods being classified were not built for the class}

A complexity class earns its keep by saying what already-existing things are.
\textsc{Sat} was not invented so that \class{NP} would have a complete problem;
it was there, and the class explained it. The same relation holds here, and it
is worth stating plainly because a class that only holds its author's
own constructions holds nothing.

Learned solvers for routing have been built since
2016\cite{bello2017neural,kool2019attention}. An encoder reads the instance, a decoder emits
the answer one step at a time, and policy gradient trains both on the objective
itself. Nobody who built them had this class in mind. They are \SuperP{} processes all the same. Condition~(i) holds
because the objective is NP-hard, and holds by citation rather than by anything
we prove. Condition~(ii) holds because a gradient step touches each parameter
once per instance in the batch. Condition~(iii) is the empirical one, and it is
what a sweep decides.

What the class contributes to those methods is not an algorithm. It is a set of
quantities they are not currently reported in. A paper on a learned solver
reports the gap it reaches and the time one instance takes. It does not report where the critical scale sits, or how sharp the crossing is.
It does not report how either moves with the size of the model. And it does not
report the instance count above which training is the cheaper way to answer. Those are the four things the measure asks for, and they
are answerable with the sweeps such a paper already runs, one seed at a time.

\subsection{Membership can turn on the read-out, and one rule can serve two tasks}

Definition~\ref{def:sitm} gives the machine three parts, and the third is the
read-out $R$. Changing it changes the member. By how much is easy to
underestimate, and the lattice member supplies the control that makes the point
without changing anything else.

The same trained policy is a member under one read-out and not under another.
Take the policy of Algorithm~\ref{alg:hp} and read it two ways. Best of $2048$
sampled folds is the member reported in Section~\ref{sec:variance}. One greedy
fold per instance is the same weights, the same task, the same rule, the same
seeds, and only the map from the final state to an answer differs.

\begin{figure}[htbp]
\centering
\includegraphics[width=\textwidth]{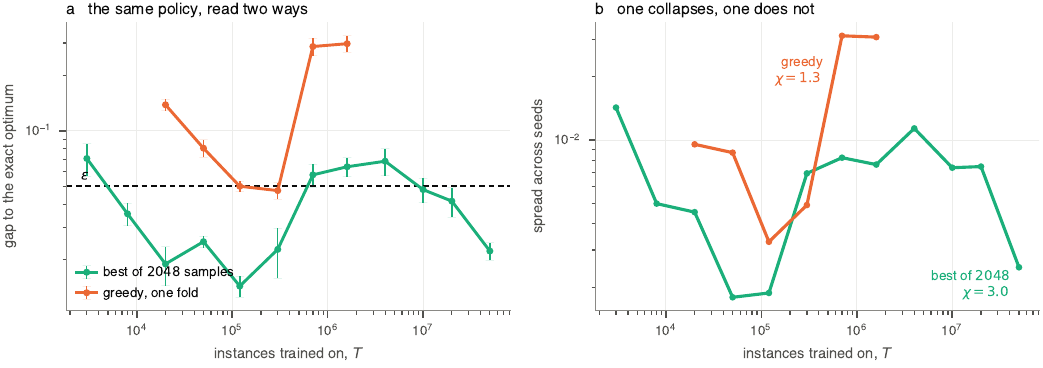}
\caption{\textbf{One task, one rule, one trained policy, two read-outs.}
(\textbf{a})~Mean gap to the exact optimum, three to five seeds per budget. Best
of $2048$ sampled folds crosses and settles below $\varepsilon$. One greedy fold
touches the threshold once and then rises to $0.29$, so no critical scale exists
for it on this grid.
(\textbf{b})~The spread across seeds. It falls by more than an order of
magnitude under sampling and ends where it began under greedy decoding. The
first is a member of the class. The second has the same NP-hard core and the same
cheap step, and is not.}
\label{fig:readout}
\end{figure}

Read greedily, the process has no critical scale on the grid
(Fig.~\ref{fig:readout}). Its gap reaches $0.048$ at $3\times10^{5}$ instances
and then rises to $0.29$ and stays there, so the success region is not upward
closed and no $\Scrit$ exists at $\varepsilon=0.05$. Conditions~(i) and~(ii) are
untouched: the core is the same NP-complete problem and the step still costs
$O(PB)$. Condition~(iii) is what fails.

The spread fails with it, and that is the part worth having. Across the grid the
seed-to-seed spread of the greedy read-out ends where it started, $0.031$ against
a largest value of $0.031$, a ratio of one. Its susceptibility is $\chi=1.3$.
The same policy read as the best of $2048$ gives $3.0$, and the language models
give $11$ to $182$. Definition~\ref{def:chi} calls $\chi=O(1)$ the flat regime,
and this is what one looks like when the mean has an NP-hard problem underneath
it and still nothing to cross.

So the read-out has to be named. It is declared alongside $\varepsilon$ and held
fixed across a sweep, exactly as the update rule is, because a sweep whose
read-out changes partway measures two members and reports one number. Every
sweep here declares one and holds it, and the Methods say which.

Nothing in Definition~\ref{def:superp} prefers one read-out to the other, and
sampling $K$ times costs $K$ forward passes, so condition~(ii) is intact either
way. What the pair shows is that membership is a property of the triple
$(\Pi,A,S)$ with $R$ inside the machine, and not of the objective and the
optimizer alone.

\subsection{Designing one on purpose: where to train a solver}

The five constraints above are stated in general terms. Applied to one task
they become a procedure, and the procedure differs from what is usually done at
every step where the class has something to say. We write it out for the
traveling salesman problem. That task has two properties the rest of
this paper's measurements lack. The optimum is computable, so the distance is a
real distance. And the input size is a knob rather than an inheritance.

\begin{algo}[\SuperP-TSP-solver]
\label{alg:tsp}
Given a distribution over instances, a tolerance $\varepsilon$ on the
optimality gap, a ladder of program sizes and a grid of budgets:
\begin{enumerate}\itemsep3pt
\item[1.] \emph{Reference.} Solve a held-out sample exactly. This makes $\dist$
      a distance to the optimum rather than to another heuristic.
\item[2.] \emph{Map the boundary.} For each $P$ in the ladder, sweep $T$ with a
      seed ensemble and locate $\Tcrit(P)$, the least budget at which the mean
      gap crosses $\varepsilon$.
\item[3.] \emph{Choose the corner.} Take the $(P^{*},T^{*})$ minimising
      $P\cdot\Tcrit(P)$. By Definition~\ref{def:cost} that product is the
      measure, and by Theorem~\ref{thm:optexists}b the boundary has finitely
      many incomparable corners, so the minimum is over a finite set.
\item[4.] \emph{Fix the step degree.} Keep $\kappa=1$ unless a rule with
      $\kappa=2$ lowers $\Tcrit$ by more than a factor of $P$
      (Definition~\ref{def:work}).
\item[5.] \emph{Fix the batch size by memory.} $B$ cancels in
      Theorem~\ref{thm:sqbound}, so it does not enter the measure.
\item[6.] \emph{Confirm there is a boundary.} Compute $\chi$
      (Definition~\ref{def:chi}). A value near $1$ means the gap merely improves
      smoothly, and steps 2 and 3 have nothing to locate.
\item[7.] \emph{Train once at $(P^{*},T^{*})$.}
\item[8.] \emph{Report the break-even count.} By Corollary~\ref{cor:solve} the
      training cost is paid once and each later instance costs one forward
      pass. Write $t_{\mathrm{train}}$ for the wall-clock cost of the single
      run at $(P^{*},T^{*})$, $t_{\mathrm{solver}}$ for the cost of the
      classical solver on one instance, and $t_{\mathrm{forward}}$ for the cost
      of one forward pass through the trained network. Then the number of
      instances at which the two approaches cost the same is
      \begin{equation}
        N^{*}\;=\;\frac{t_{\mathrm{train}}}
                       {t_{\mathrm{solver}}-t_{\mathrm{forward}}},
        \label{eq:breakeven}
      \end{equation}
      below which the classical solver is cheaper and above which the learned
      one is.
\end{enumerate}
\end{algo}

Nothing in the network or the loss is new. Both have been standard since
learned solvers for routing appeared, and this procedure does not improve on the
tours they produce. What is chosen rather than inherited is the operating point.
Common practice fixes a width by convention and trains to convergence, which
lands somewhere on the boundary of the success region but has no reason to land
at its cheapest corner. Step~3 says which corner that is, and the answer can be
a much smaller model than convention would take.

Step~8 is the other difference and it is the one a practitioner would use
first. A learned solver is an amortised one. It is worse than an exact solver on
a single instance and better beyond a count, and that count is a property of the
pair (task, rule) that follows from Corollary~\ref{cor:solve}. The literature on
learned solvers reports the gap and the inference time. It does not report
$N^{*}$, and without $N^{*}$ the gap and the inference time do not answer the
question anyone actually has.

Two limits belong with this. Algorithm~\ref{alg:tsp} is derived from the
results above and has not been tested. The sweep it calls for in step~2
is written and has not been run, so no operating point and no $N^{*}$ are
reported here. And the natural instance family is the wrong one to draw a
complexity-theoretic conclusion from. Euclidean instances have a
polynomial-time approximation scheme\cite{arora1998polynomial}, and uniform ones
have a polynomial algorithm whose expected performance is asymptotically
optimal\cite{karp1977probabilistic}, so the approximation problem they pose is
already in \class{P}. Condition~(i) is satisfied by the exact problem, which is
not the problem being solved. Distances drawn without the triangle inequality
have no such scheme, and that is the family to read step~6 on.

\section{Discussion}
\label{sec:discussion}

The complexity of large language model training is not just unknown. Classical theory
cannot state it at all. That theory indexes cost by input length and holds the
program fixed. Training does the opposite. Adding program size as a
resource makes the missing statement expressible. The resulting class is provably incomparable
with \class{P} (Theorem~\ref{thm:p}) and with non-uniform computation
(Proposition~\ref{prop:ppoly}), and \class{NP} is provably not contained in it
(Theorem~\ref{thm:p}); the converse remains open. Its NP-hard core holds for the
transformer itself (Theorem~\ref{thm:npc}). Six models span three architecture
families and a $58\times$ range in parameter count. In all of them the spread
across seeds collapses by between one and one and a half orders of magnitude as
scale passes the threshold. In four of the six it reaches an interior maximum
first.

The class has no hardest problem, and that is the most informative thing we can
say about its shape. Completeness works when one resource is bounded by the
instance: \class{NP} has the witness, and \textsc{Sat} can stand for the whole
class. \SuperP{} has two, and the second is by construction not bounded by the
first. Theorem~\ref{thm:hier} turns that into a hierarchy, and
Corollary~\ref{cor:nocomplete} into the absence of a top. The classical analogue
is not \class{NP} and \textsc{Sat} but the decidable sets and the time
hierarchy: no hardest decidable set, a hardest problem at every level. A version
of \SuperP{} with a complete problem would be one in which the scale was a
function of the input, which is the setting the class was built to leave.

The practical reading is that the object to work with is a level rather than the
class. Bound the input dimension and the top returns at once, and
Theorem~\ref{thm:complete} identifies it: exact-fit training of a transformer.
That proof is short, because every member is a learning process over labeled
data and so a universal one costs little to build. The contrast is what carries
the content, not either half.

\SuperP{} explains existing empirical work on scale rather than competing with
it. Scaling laws describe how mean loss falls smoothly with
compute\cite{kaplan2020scaling,hoffmann2022training}. Catalogs of emergent
abilities describe discontinuities in benchmark
performance\cite{wei2022emergent}. Grokking describes generalization arriving
long after training loss saturates\cite{power2022grokking}. \SuperP{} supplies the object these are measurements of. It also points at a
quantity none of them reports: the spread across seeds, which should collapse
once scale passes the threshold. That is a claim about the second moment, so
the metric-artifact critique does not reach it\cite{schaeffer2023mirage}. The
fine-tuning sweeps are consistent with it in all six models
(Table~\ref{tab:crit}). The pre-training sweep is not
(Section~\ref{sec:scratch}), which bounds how far the reading travels.
Where the maximum sits relative to the crossing is a separate question, and the
four that have one inside the grid put it just below.

Several limits bound these claims, and they define the agenda. Our sweeps vary
$T$ at fixed $P$ per model, and they use fine-tuning rather than pre-training, so
they map a one-dimensional cut through a two-dimensional frontier. $\Tcrit$
estimates are known only to the width of the interval that brackets them, a
factor of $2.5$ on the grid used here. The
success threshold $\varepsilon$ is specified by the task rather than derived.
Testing condition~(iii) at frontier pre-training scale needs a compute budget
beyond any single laboratory. Our theorems are conditional in the usual way, on
\class{P}$\neq$\class{NP} and on the non-collapse of the polynomial hierarchy.
Theorem~\ref{thm:npc} concerns exact fitting with bounded integer weights, which
is a faithful but partial model of what gradient descent does.

Three questions follow. The one we regard as central comes first, and at length.

\begin{openproblem}[Locating the intrinsic critical scale]
\label{op:opt}
Theorem~\ref{thm:optexists} shows that the optimum $C^{*}(\Pi)$ over the
region of Eq.~\eqref{eq:sstar} is attained. Can it be computed, approximated,
or bounded below?
\end{openproblem}

$S_{\mathrm{crit}}(A,\Pi)$ is the cost of one training algorithm.
$C^{*}(\Pi)$ is a property of the task and architecture alone, with the
algorithm quantified away. Optimizer research already produces upper
bounds on it, though it reports them as faster convergence rather than as a
lower critical scale. Lower bounds would be theorems of a kind that does not yet
exist: no local rule crosses threshold below scale $X$. Restricting
$\mathcal{A}$ is what keeps the question from collapsing, since arbitrary
polynomial-time rules would let the infimum be achieved by whatever heuristic
works best.

One route to lower bounds has a name, and
Proposition~\ref{prop:noprecision} says what it costs. Gradient methods at
bounded precision are \emph{not} captured by the statistical query
model\cite{kearns1994cryptographic}. Two bits are enough for a rule to read its
batch off the gradient and solve parity outright. What buys an unconditional
bound is a limit on the state a rule carries, not on the precision it computes
to\cite{raz2019parity}. So a bound of this kind is free for small models and
must be assumed for large ones, with no appeal to
\class{P}$\neq$\class{NP} either way.

\subsection{How much of this is about transformers}
Theorem~\ref{thm:npc} is proved for a transformer, and it is fair to ask whether
the phenomenon belongs to that architecture. Three parts of the answer point the
same way.

Nothing in Definition~\ref{def:superp} mentions an architecture. The three
conditions concern the objective, the cost of one step, and whether a critical
scale exists. An architecture enters only when a particular member is exhibited.

The hardness does not live in the attention. In the reduction behind
Theorem~\ref{thm:npc} every attention matrix is frozen to a constant and the
$[\textsc{cls}]$ query is set to zero. The attention therefore contributes
nothing the learner can use. The difficulty is carried entirely by fitting the
feed-forward block. That block is a two-layer network with a rectified
nonlinearity, and fitting one is NP-complete by a result that long predates
transformers\cite{blum1992training}. We proved the theorem for the transformer
itself rather than for that block alone so that no reader has to accept a proxy,
not because attention is where the difficulty sits. Any architecture containing
such a block inherits condition~(i) by the same argument, and most current ones
do. Condition~(ii) holds for any architecture whose gradient step touches each
parameter once per example, which is the same set.

Condition~(iii) is empirical, and one of the six models measured is already not
a pure transformer. Phi-4-mini-flash-reasoning is a hybrid whose blocks are
state-space rather than attention layers, with sliding-window attention used
sparingly. It has a critical scale, its spread collapses above it, and its
susceptibility is $11$. Whatever the transition is, it is not confined to
stacked attention.

What we have not tested is an architecture with no attention anywhere, and one
whose step cost is not $O(PB)$. The second would fall outside the definition
rather than falsify it, since condition~(ii) is what the definition asks. The
first is a measurement nobody has made and it is the one that would settle the
question.

\subsection{A member from biology, with a computable optimum}
The language-model sweeps are all classification. That is a narrow base for a
class meant to cover training in general, and the reason is not principle but
arithmetic. Condition~(iii) is about the spread of outcomes, so it needs an
ensemble of seeds at every budget, and it needs a distance that can be
computed. Most interesting objectives supply neither.

One does, and it is the member reported above. In the HP lattice model a chain of residues, each of them either
hydrophobic or polar, is folded onto a square grid without crossing itself. The
energy counts hydrophobic pairs that end up next to each other on the grid
without being next to each other in the chain. That is hydrophobic collapse
written down in the smallest form that keeps it.

Three things make it the right member to add. Finding the best fold is
NP-complete on the square
lattice\cite{crescenzi1998complexity} and on the cubic
one\cite{berger1998protein}, so condition~(i) holds for the exact problem and no
polynomial method stands behind whatever a network learns. The best fold can be
found by search at the lengths used here, so the distance is a distance to
the optimum rather than to another predictor. And the chain length is set rather
than inherited, so it can move the input axis that every other measurement in
this paper holds fixed.

Real protein structure has neither of the last two. It has no computable
optimum, which is why predicting it is a research problem rather than a
measurement. The lattice model keeps the hardness and returns the optimum, which
is the trade this experiment needs.

What that sweep returned is the subsection above. It locates a critical scale on
sixteen-residue chains. It also finds a crossing far smoother than any of the
language models'. That is why it is reported as a member whose transition is
not sharp, rather than as a second copy of the same curve. What it does not
report is anything about \class{P} and \class{NP}. A network that folds random
chains to within a few per cent of the best possible is subject to the same
three concessions as everything else in Corollary~\ref{cor:solve}. How the
critical scale moves with chain length is the part still unmeasured, and it is
the one that would move the input axis every other sweep here holds fixed.

\subsection{Where susceptibility should be measured next}
Susceptibility is defined against the spread and needs no pass mark
(Definition~\ref{def:chi}), so it can be computed wherever a budget is swept
with an ensemble of seeds. The domain where that is worth doing first is
reinforcement learning, because that is where the spread is largest and where
it has no account.

The problem there is old. One codebase, one set of hyper-parameters, ten seeds:
some runs solve the task, some never leave the floor, some learn and then
collapse. Standard practice reports a mean and a standard deviation over five
seeds, or reports the best run. Both are the wrong summary when the outcomes
come in two groups, because the mean then names a value no single run achieved.
That is the same shape the encoders show here, where $11\,\%$ of runs fall
between the two groups during the crossing.

The class reads that spread as a position rather than as noise. In all six
fine-tuned models the spread collapses above the critical scale, and in four of
them it rises to a maximum below it. The one pre-training sweep we ran does not
show the collapse, so what follows is advice about fine-tuning until someone
extends it. So a large spread means the budget is near the
boundary, not that the experiment is unreliable. If that carries across, $\chi$ answers a question
reinforcement learning currently settles by intuition: whether a task needs
exploration or only optimization. A task whose reward signals progress at every
step should improve gradually and give $\chi$ near $1$. A task that signals
nothing until the goal is reached should give a large one, because a run either
finds the goal within its budget or does not.

The test is sharp and can fail. Run one environment under two reward
functions, so that the reward is the only thing that differs, and compare the
two values of $\chi$. We have written that sweep and not run it, so this is a
prediction and not a result.

The lattice member is a reinforcement learning process, which is easy to miss
and worth saying plainly. Kool's rule is policy gradient with a greedy rollout baseline, and folding on a
lattice is NP-complete by citation. Conditions~(i), (ii) and~(iii) are therefore
all met by a process trained the way reinforcement learning trains. Reinforcement learning is
not outside the class waiting to be admitted. One member of it is already in.

What a control-task sweep would add is different, and it is still worth running.
Optimal control of a low-dimensional continuous system is not NP-hard, so
condition~(i) fails and no such sweep can establish membership. That is the
point of running it. Do the critical scale and the collapse of spread belong to
training against a hard objective? Or do they appear wherever a budget has to
cross a threshold before anything works at all? The lattice member says the profile appears when the core is hard. A control
task would say whether the core has to be.

Between those two sit the reinforcement learning problems that are hard by
construction, and they are where the class has the most to say. Portfolio
selection under a cardinality constraint is NP-hard, and so is index tracking
under one. Retrosynthesis planning and de novo molecular
design are searches over combinatorial spaces with the same property. The second
of those is the closest of all of them to what we already measured. A de novo
design agent is handed a target property and emits a molecular graph one atom or
one fragment at a time, scored at the end by a property model. That is the same three parts the lattice member has. An encoder over the
instance. A decoder that commits one decision at a time under a validity mask.
And policy gradient on the objective itself. Folding a chain onto a lattice and building a molecule under valence constraints
are the same shape of problem. A rule written for one has already been shown
here to drive the other.

Conditions~(i) and~(ii) hold for all of them, by citation and by inspection.

Condition~(iii) is untested in every case, and calling any of them a \SuperP{}
process would assert exactly the untested part. What the class supplies instead
is what to measure and what a measurement would settle: sweep the budget with a
seed ensemble, compute $\chi$, and report where the spread peaks. A large $\chi$
would say the run has a boundary and the budget should be planned around it. A
$\chi$ near one would say the compute buys gradual improvement and there is no
threshold to find. Either answer is worth having, and neither needs agreement about what counts as
success.

The class says three things about such a run,
because reinforcement learning currently settles all three by intuition.

\emph{When a run may be stopped.} Practice fixes an epoch count or watches a
curve flatten. Definition~\ref{def:chi} asks a prior question: does this run have
a boundary at all? A large $\chi$ says the budget should be planned around the
crossing. A $\chi$ near one says it should not, because there is nothing to
cross and the compute buys the gradual improvement a scaling law already
predicts. One seed ensemble answers it, and no pass mark has to be agreed first.

\emph{What a large spread means.} Ten seeds under one configuration, some
solving the task and some never leaving the floor, is the oldest complaint in
the field. Reporting the mean over five seeds, or the best run, is the wrong
summary of a bimodal outcome: the mean names a value no run achieved. Read
through the class, that spread is a position rather than a defect. It says the
budget sits near the boundary, and Section~\ref{sec:variance} is what licenses
reading it that way.

\emph{Why the first success is not the answer.} This is the one a practitioner
would pay for, and it is the one the lattice member measured rather than
assumed. That process crosses its threshold at $8\times10^{3}$ instances,
then fails again across the whole decade from $7\times10^{5}$ to
$4\times10^{6}$, and only settles above $10^{7}$. A run stopped at its first
success would have been stopped three orders of magnitude early, and a longer
run would have looked like a regression rather than a passage.
Proposition~\ref{prop:firstcross} is the general statement, and it costs nothing
to act on: keep sweeping past the first crossing, because no grid certifies what
it did not reach.

\begin{openproblem}[Universality]
Given an architecture and a task, does a \SuperP{} process always exist?
\end{openproblem}

The answer depends entirely on whether $\Scrit$ is required to be reachable.
Left unbounded, existence is close to vacuous: enough parameters can memorize
any finite domain, so a finite critical scale almost always exists and the
statement excludes nothing. Required to be feasible, existence fails, and
cryptographically hard learning problems are the witnesses. The content of the
question is therefore not existence but magnitude, which returns it to
Open~Problem~\ref{op:opt}.

\begin{openproblem}[Prediction]
Can $\Scrit$ be predicted from architecture and data statistics before training
starts, rather than measured after?
\end{openproblem}

Prediction has the most immediate consequences. A theory that predicts where the frontier
lies would turn the largest capital expenditures in computing from empirical
gambles into engineering calculations. It would also let a new ability be anticipated before it appears
instead of found afterwards. That
is a question of safety as much as of economics. One broader point, offered as a position and not as a result. If the
resource that governs modern learning is the size of the program rather than
the size of the input, then the questions worth asking change. Not which
algorithm is cleverer, but how far scale has to reach, and what it costs to
get there.

\section{Methods}
\label{sec:methods}

What follows is the protocol, in enough detail to be repeated. Every number in the paper comes from the run
tables released with it. The order here is the order a reader would need to
rebuild a sweep. The data, then the models and why the ladder stops where it
does. Then the scale variable, the training rule and the seeds. Then the metric,
and how a critical scale is located from the result.

\subsection{Dataset}
The six language-model sweeps use the Stanford Sentiment Treebank binary task
(SST-2)\cite{socher2013recursive} as distributed in the GLUE
benchmark\cite{wang2019glue}. It contains $67{,}349$ labeled training sentences
of mean length about $19$ tokens, with a held-out development set. SST-2 suits a
scale sweep for three reasons. Its sentences are short, so a grid of a dozen or
more budgets with a seed ensemble at each is affordable. The task is binary, so
chance ($50\%$) and target performance are unambiguous. It is distributed with
byte-level reproducibility. The two further members reported here do not use it:
the second task is MNLI\cite{williams2018broad}, run under the DeBERTa-v3
protocol unchanged, and the lattice member generates its own sequences.

\subsection{Models}
Six models, three architecture families, spanning $58\times$ in parameter count.
Each is there to close one way the result could be an accident, and
Table~\ref{tab:models} says which way.

\begin{table}[htbp]
\centering
\caption{\textbf{The six models, and what each one is in the table for.}
Parameter counts are trainable weights. Every sweep uses a sequence length of
$128$, so no model's native context window enters any claim. A transition common
to all six is unlikely to be an artifact of one design.}
\label{tab:models}
\footnotesize
\setlength{\tabcolsep}{4pt}
\renewcommand{\arraystretch}{1.15}
\begin{tabular}{@{}p{2.9cm}l p{3.3cm} p{5.0cm}@{}}
\toprule
Model & $P$ & Architecture & What it closes off \\
\midrule
DistilBERT-base-uncased\cite{sanh2019distilbert}
  & $66$\,M
  & 6-layer encoder
  & Cheap enough for twenty seeds at every budget. Condition~(iii) is about the
    distribution of outcomes, so the ensemble is the measurement rather than a
    refinement \\
\addlinespace
DeBERTa-v3-base\cite{he2021deberta}
  & $184$\,M
  & 12-layer encoder, disentangled content and relative-position attention
  & The same, at three times the size and under a different attention \\
\addlinespace
Qwen2.5 at $0.5$B, $1.5$B and $3$B\cite{qwen2025}
  & $0.49$, $1.54$,\newline $3.09$\,B
  & dense decoders sharing one architecture, one tokenizer and one pre-training
    corpus
  & The ladder. Moving between the rungs moves $P$ and nothing else. Without a
    set like this the critical scale can be measured but never seen to move \\
\addlinespace
Phi-4-mini-flash-reasoning\cite{abdin2024phi}
  & $3.8$\,B
  & hybrid decoder: state-space blocks, sliding-window attention, gated memory
    units
  & The least like the others. Largest, neither an encoder nor a dense decoder,
    and the one that fails to reach the threshold the rest are measured at \\
\bottomrule
\end{tabular}
\end{table}

\subsection{Why the ladder stops at $3.8$ billion}
The obvious question about Table~\ref{tab:models} is why it ends where it does,
and the answer is not the price of the compute.

A single run at a larger size is affordable. What condition~(iii) needs is not a
run but the distribution of outcomes, which is a seed ensemble at every budget,
and that is a hundred or more runs per model. That multiplies the cost, but it
is still only a multiplier.

The wall is the optimizer. Full-parameter fp32 AdamW carries sixteen bytes per
parameter: the weights, the gradients, and both moments. At $3.09$ billion that
is $46$\,GiB before activations, which is why the largest Qwen2.5 rung needs an
$80$\,GB card. At $7$ billion it is $104$\,GiB, at $13$ billion $194$\,GiB, and
at $70$ billion just over a terabyte. Past about five billion parameters the
optimizer state no longer fits on one device, and the run has to be sharded
across several.

That is where the measurement would stop meaning what it means here. Sharding changes the rule. The update is no longer one AdamW step on one
device. It is a partitioned approximation to it, with its own communication
schedule and its own numerics. A critical scale is a property of the pair $(\Pi,A)$, so a ladder
whose rungs are trained by different rules measures nothing. We refused eight-bit AdamW on the $3$B rung for exactly this reason, and the
same refusal sets the ceiling. At $3.8$ billion we run out of models we can
train under the rule the smaller ones were trained under.

Going higher is not a matter of a bigger budget. It needs either a device that
holds a terabyte of optimizer state, or a separate study whose subject is what
sharding does to a critical scale. The second is worth doing and is not this
paper.

\subsection{Why fine-tuning}
Every run in Table~\ref{tab:crit} is fine-tuning, and the reason is arithmetic
rather than principle. Section~\ref{sec:scratch} adds one run that is not.
The theory does not distinguish the two. Both are processes $(\Pi,A,S)$ with an
NP-hard core and a step cost of $O(PB)$, and Theorem~\ref{thm:member} is stated
for either. But testing condition~(iii) needs the outcome distribution at every
budget on a grid, which is a hundred or more independent runs per model, and at
pre-training scale that is not a matter of patience. No laboratory can sweep
seeds at the frontier.

What that costs is stated rather than hidden. A model fine-tuned from a
checkpoint begins closer to the target than one starting from noise, and a
larger checkpoint begins closer still. So part of the fall in $\Tcrit$ across the
ladder belongs to pre-training and not to $P$. The critical scales reported here
are fine-tuning critical scales. Whether the exponent survives at pre-training
scale is the experiment we would run with a frontier budget, and it is the first
limitation the Discussion names.

\subsection{Scale variable}
Only the cumulative number of instance-level updates is varied. A run stops at a
set number of optimizer steps, so $T=N_{\mathrm{steps}}\times B$ exactly.
How many times the training set is traversed follows from that choice, and is
not itself set. Across the grid it runs from a small fraction of one pass to
about twenty-one. The full training set is used at every budget, so the data
distribution is identical throughout and only the amount of training changes.
Each model has its own grid, and each is logarithmic. DistilBERT runs eighteen
budgets from $96$ to $10^{5}$, DeBERTa-v3 thirteen from $1.2\times10^{3}$ to
$10^{4}$, and Phi-4 thirteen from $5\times10^{2}$ to $8\times10^{5}$. The three Qwen2.5 rungs share one grid of eleven budgets from
$2\times10^{2}$ to $2\times10^{4}$. Their curves are therefore read off the same
abscissae, and comparing rungs involves no interpolation between different
grids.
Every grid places at least three budgets below its transition and three above
it.

Neighboring budgets differ by a factor between $1.4$ and $2.5$. So $\Tcrit$ is
known only to the width of the interval that brackets it. For DeBERTa-v3 that
interval is $[2.0,2.5]\times10^{3}$, and for Phi-4 it is
$[2.5,5.0]\times10^{4}$. The sub-critical points establish the low plateau
and the super-critical points establish the high one. The points between resolve
both the steepest part of the rise and the maximum of the spread.

\subsection{Training protocol}
All runs use full-parameter fine-tuning. Every weight is updated by
back-propagation in every run, including embeddings, transformer blocks and the
classifier head. This preserves the non-convex NP-hard search space of
Eq.~\eqref{eq:core} and the $C_{\mathrm{step}}=O(PB)$ step cost assumed in
Eq.~\eqref{eq:update}. Parameter-efficient adaptation would violate the latter
and is not used.

Within a sweep every hyper-parameter is held fixed across budgets and seeds, so
$T$ is the only thing that varies. Between sweeps they differ, and the values
are these. DeBERTa-v3: AdamW\cite{loshchilov2019adamw}, learning rate
$2\times10^{-5}$, batch $32$, no warm-up, linear decay to zero over the step
count that realizes each budget, sequence length $128$, weights and arithmetic in
fp32. Phi-4: learning rate $3\times10^{-5}$, batch $1$ with gradient accumulation
$32$, fp16. Training length is set by the step count alone.

The three Qwen2.5 rungs are run under one protocol. That is the condition that
makes the ladder a measurement rather than a collection. AdamW with weights,
gradients and both moments in fp32. Learning rate $2\times10^{-5}$, effective
batch $32$, no warm-up. Linear decay to zero over the step count realizing each
budget. Sequence length $128$. Only the micro-batch differs between rungs, $16$
at $0.5$B, $8$ at $1.5$B and $4$ at $3$B, with gradient accumulation restoring
the effective batch; the micro-batch affects activation memory and not $T$.
Gradient checkpointing is on at every rung. The $3$B rung needs about $46$\,GiB
for weights, gradients and moments before activations, which is why fp32 there
requires an $80$\,GB or larger card. The eight-bit variant of AdamW would fit a
smaller one and was not used. $\Tcrit$ is a property of the pair $(\Pi,A)$, so a
ladder whose rungs use different rules measures nothing.

Two consequences of that follow, and both matter for reading Table~\ref{tab:crit}.
A critical scale is a property of the pair $(\Pi,A)$ and not of $\Pi$ alone, so
three sweeps under three protocols give three critical scales that are not
directly comparable. And the earlier DeBERTa-v3 sweep reported in the v1
preprint is not reproduced here: its hyper-parameters were not recorded, and the
learning rate stated in that version does not produce its curve. The sweep above
replaces it rather than extending it, and the two are not pooled.

\subsection{Seeds and statistics}
Seed count is what limits every statement about spread, so it is set by where
the budget sits on the curve. The encoder sweeps use twenty independent seeds at every budget, the Qwen2.5
rungs ten, nine and ten, and Phi-4 five, varying classifier-head
initialization, data shuffling and dropout. 

Phi-4 carries five at every budget
except its largest, $8\times10^{5}$, which has three: a single run of that model
costs about $1500$ GPU-hours, and the last two were not affordable. Its crossing
sits at $3.3\times10^{4}$, well below that budget, so the short row is on the
plateau and not on the transition. The $1.5$B rung has nine rather than
ten because one seed did not complete; no budget on that rung is missing a
different seed from any other, so its curve is internally balanced. 

Reported points are means across seeds, with error
bars of $\pm1$ standard deviation. A standard deviation
estimated from $n$ seeds carries a relative error near $1/\sqrt{2(n-1)}$. That
is $35\%$ at five seeds and $10\%$ at fifty. The ensemble estimates
$\operatorname{Var}_{\mathrm{seeds}}[\mathrm{Perf}(A,S)]$, whose peak locates
the transition independently of the mean curve. It is a descriptive statistic
here, not a quantity Definition~\ref{def:superp} constrains.

\subsection{Metric and thresholds}
Performance is dev-set accuracy, so the distance in Definition~\ref{def:superp}
is $\dist(\hat p_{S},p_{\mathrm{target}})=1-\mathrm{accuracy}$. The success
threshold is $\varepsilon=0.85$ for the two encoders and all three Qwen2.5
rungs, that is $\dist\le0.15$, and $\varepsilon=0.63$ for
Phi-4-mini-flash-reasoning, which never reaches $0.85$ on this task under this
protocol. A spread below $2\times10^{-3}$ is reported as the super-critical
plateau, but that number describes the data and is not a threshold the
definition imposes.

\subsection{Locating the critical scale}
$\Tcrit$ is the budget at which the mean accuracy crosses $\varepsilon$. Let
$T_{j-1}$ and $T_{j}$ be the two adjacent grid points bracketing the crossing,
with means $\bar a_{j-1}<\varepsilon\le\bar a_{j}$. We interpolate linearly in
$\log_{10}T$,
\begin{equation}
  \log_{10}\Tcrit \;=\; \log_{10}T_{j-1}
  \;+\;\frac{\varepsilon-\bar a_{j-1}}{\bar a_{j}-\bar a_{j-1}}
       \bigl(\log_{10}T_{j}-\log_{10}T_{j-1}\bigr),
  \label{eq:interp}
\end{equation}
and apply the same rule to every row of Table~\ref{tab:crit}. The earlier
practice of reporting the bracketing interval, or the grid point of steepest
finite-difference rise, is not used. It quantizes $\Tcrit$ to the grid, and with
neighboring budgets a factor of $1.4$ to $2.5$ apart that quantization is larger
than the seed noise. Interpolation assumes only that the mean is monotone and
locally close to linear in $\log T$ between two adjacent points, which is what
the sweeps show wherever they bracket a crossing.

Uncertainty in $\Tcrit$ comes from the seeds, so we resample them. For each
model we draw, independently at every budget, a bootstrap sample of its seeds
with replacement, recompute the means, and re-apply Eq.~\eqref{eq:interp}. Six
thousand resamples give the percentile intervals in Table~\ref{tab:crit} and the
error bars of Fig.~\ref{fig:frontier}. The exponent relating $\Tcrit$ to $P$ is
refitted inside each resample, so its interval carries the correlation between
rungs rather than treating them as independent. Resamples in which some rung
fails to cross are discarded, and none occurred at $\varepsilon=0.85$.

The exponent is quoted only for thresholds well below every plateau in the
comparison, for the reason given with the result. It is checked at
$\varepsilon=0.78$, $0.80$, $0.82$, $0.85$ and $0.88$, and the within-family
value stays between $-0.43$ and $-0.46$ across all five.

Susceptibility is computed as in Definition~\ref{def:chi}. Take the largest
absolute finite-difference derivative of the seed standard deviation with
respect to $\log_{10}T$. Divide it by the mean standard deviation over the top
third of the grid.

\subsection{The floor a critical scale is measured against}
On a classification task the floor is chance, and chance has a property that
makes it the right one: no budget improves it. A model that guesses is at
$0.5088$ on SST-2 whether it has been trained for a hundred updates or a
million, so a threshold placed above it measures something the budget bought.

On an optimization task that property fails. Random search improves steadily
with the number of samples, so a floor drawn from a single random answer is not
a floor at all. We measured it on the two optimization tasks in the deposited
code. Folding random sixteen-residue sequences on the lattice, the best of
$1024$ uniformly random folds reaches a contact gap of $0.108$, and takes under
a second for three hundred instances. On twenty-city tours the same procedure
reaches a gap of $0.83$ at $4096$ samples and never comes within five per cent.

So the floor binds where the space is small enough for sampling to compete, and
is a formality where it is not. Which of the two holds cannot be guessed from
the task. Both must be reported. A gap of two per cent means nothing until
a reader knows what costs nothing. We found that out the hard way. A policy
we had trained on the lattice looked reasonable at a gap of $0.29$, and it was
worse than half a second of random sampling.

\subsection{The read-out is part of the member, not a detail of reporting}
Definition~\ref{def:sitm} gives the machine three parts, and the third is the
read-out $R$. Changing it changes the member, and by how much is easy to
underestimate.

The same trained lattice policy, read out greedily as one fold per instance,
plateaus at a contact gap of $0.29$ and never reaches five per cent at any
budget we ran. Read out as the best of sixty-four sampled folds it reaches
$0.031$, and at $1024$ samples $0.0008$. Whether a critical scale exists at a
stated threshold therefore depends on the read-out, and not only on the task and
the rule. Sampling $K$ times costs $K$ forward passes, which leaves
condition~(ii) intact.

The consequence for protocol is that $R$ has to be declared alongside
$\varepsilon$ and held fixed across a sweep, exactly as the update rule is. A
sweep whose read-out changes partway measures two members and reports one
number. Every sweep here declares one and holds it. The classification sweeps
take the argmax of the logits once. The lattice sweep takes the best of $2048$
sampled folds, at every budget without exception. The two are different
read-outs and therefore different members, which is why they are stated rather
than left to be inferred.

\subsection{Data and code availability}
SST-2 and MNLI are publicly available through the GLUE benchmark. The run tables behind every measurement are released with this paper
(Section~\ref{sec:datacode}). One row per training run, $1313$ rows in all.
With them go the script that recomputes every column of Table~\ref{tab:crit},
and the scripts that draw every figure drawn from data. A reader can check any number in the paper
against the runs it came from.

The training scripts are not deposited and are available from the corresponding
author on reasonable request. What is deposited verifies the claims; it does not
retrain the models. No checkpoints were kept: each run was evaluated once and
the weights discarded, which is why the tables carry accuracies and not models.

Three things are named there rather than supplied. The DistilBERT sweep predates
the protocol recorded here and its table carries accuracies without
hyper-parameters. The DeBERTa-v3 sweep of the v1 preprint is included and marked
as superseded. We could not recover its settings, and the learning rate stated
in that version does not reproduce its curve. It is deposited for checking
rather than for use. And no pre-training sweep exists, so every critical scale
reported is a fine-tuning one.


\section{Competing interests}
\label{sec:competing}
The authors declare no competing interests.

\section{Additional information}
\label{sec:additional}
Supplementary Information accompanies this paper. Section~S2 gives the proof of
Theorem~\ref{thm:npc}, the NP-completeness of \textsc{X-Former-Cons}.

\section{Data and code}
\label{sec:datacode}
The run tables behind every measurement, and the scripts that turn them into
Table~\ref{tab:crit} and into every figure drawn from data, are at
\url{https://anonymous.4open.science/r/Super-P-623D}

\bibliographystyle{unsrt}
\bibliography{reference}

\end{document}